\PassOptionsToPackage{disable}{todonotes} %

\documentclass[11pt,authoryear]{elsarticle}

\usepackage[T1]{fontenc}
\usepackage[utf8]{inputenc} %
\usepackage{lmodern}
\usepackage{microtype}

\usepackage{graphicx} %
\usepackage{amsmath,amssymb,amsfonts,accents}%
\usepackage{amsthm}%
\usepackage{mathrsfs}%
\usepackage{todonotes}
\usepackage{hyperref}
\usepackage{etoolbox}
\usepackage{mathtools}
\usepackage{xspace}
\usepackage{comment}
\usepackage{csquotes}
\usepackage{etoolbox}
\usepackage{array}
\usepackage{arydshln}
\usepackage{enumitem}
\usepackage{makecell}
\usepackage{algorithm}
\usepackage{algpseudocode}
\usepackage{booktabs}

\usepackage{tikz}
\usepackage{subcaption}
\usepackage{float,flafter}

\DeclarePairedDelimiter\abs{\lvert}{\rvert}

\makeatletter
\providecommand{\cupdot}{\mathbin{\mathpalette\cupdot@{}}}
\newcommand{\cupdot@}[2]{\ooalign{\hfil$\m@th#1\cdot$\hfil\cr$\m@th#1\cup$\cr}}
\makeatother

\newcommand{\ettt}{\textsc{TT-ET}\xspace}
\newcommand{\et}{\textsc{ET}\xspace}
\renewcommand{\tt}{\textsc{TT}\xspace}

\newcommand{\bss}{\textsc{BSS}\xspace}

\newcommand{\NP}{\mathcal{NP}}

\newcommand{\stwo}{\Sigma_2^p}

\newcommand{\Oh}{\mathcal{O}}
\newcommand{\mc}{\mathcal}

\newcommand{\wrt}{w.r.t.}

\newcommand{\defeq}{:=}

\newcommand{\imax}{i_{\max}}
\newcommand{\imin}{i_{\min}}

\newcommand{\Gi}{P(i)}

\newcommand{\ch}[2][inline]{}
\newcommand{\jv}[2][inline]{}
\newcommand{\df}[2][inline]{}
\newcommand{\zh}[2][inline]{}
\newcommand{\all}[2][inline]{}

\newtheorem{thm}{Theorem}
\newtheorem{lem}{Lemma}
\newtheorem{cor}{Corollary}
\newtheorem{definition}{Definition}

\newtheorem{obs}{Observation}

\NewDocumentCommand{\caseref}{ s m }{%
  \IfBooleanTF{#1}%
    {Case~\ref*{#2}}%
    {\hyperref[#2]{Case~\ref*{#2}}}%
}

\newlist{casesenv}{enumerate}{1}
\setlist[casesenv,1]{%
  label=,
  ref=\arabic*,
  leftmargin=0pt,
  itemindent=0pt,
  labelwidth=0pt,
  labelsep=0pt,
  listparindent=0pt,
  parsep=0pt,
  itemsep=\medskipamount
}

\NewDocumentCommand{\case}{ o }{%
  \item%
  \IfNoValueTF{#1}%
    {\underline{Case \thecasesenvi}.}%
    {\underline{Case \thecasesenvi: #1}.}%
  \quad%
}

\newlist{subcasesenv}{enumerate}{1}
\setlist[subcasesenv,1]{%
  label=,
  ref=\thecasesenvi.\arabic*,
  leftmargin=0.75em,
  itemindent=0pt,
  labelwidth=0pt,
  labelsep=0pt,
  listparindent=0pt,
  parsep=0pt,
  itemsep=\smallskipamount
}

\newsavebox{\subcasebox}
\NewDocumentCommand{\subcase}{ o }{%
  \item%
  \sbox{\subcasebox}{%
    \IfNoValueTF{#1}%
      {\underline{Case \thecasesenvi.\arabic{subcasesenvi}}.\quad}%
      {\underline{Case \thecasesenvi.\arabic{subcasesenvi}: #1}.\quad}%
  }%
  \usebox{\subcasebox}%
  \hangindent=\wd\subcasebox%
  \hangafter=1%
}

\newenvironment{compactcasesenv}{%
  \begin{casesenv}%
  \setlength{\intextsep}{8pt plus 2pt minus 2pt}%
}{%
  \end{casesenv}%
}

\newenvironment{compactschedulefigures}{%
  \setlength{\intextsep}{8pt plus 2pt minus 2pt}%
  \setlength{\textfloatsep}{10pt plus 2pt minus 2pt}%
  \setlength{\floatsep}{8pt plus 2pt minus 2pt}%
}{}

\usetikzlibrary{arrows.meta}
\usetikzlibrary{patterns}

\definecolor{TTblue}{RGB}{45,100,160}
\definecolor{ETorange}{RGB}{220,140,40}

\newenvironment{etttschedule}[1]
{%
    \begin{tikzpicture}[
        x=0.8cm,
        y=1cm
    ]

    \def\ettttmax{#1}

    \draw[
        line width=1pt
    ]
        (0,0) -- (\ettttmax,0);

    \node[
        anchor=east,
        font=\small
    ]
        at (0,0) {$m$};

    \foreach \t in {0,...,\ettttmax} {

        \draw[
            line width=0.5pt
        ]
            (\t,-0.02) -- (\t,-0.12);

        \node[
            font=\scriptsize,
            anchor=north
        ]
            at (\t,-0.12)
            {\t};
    }

}
{%
    \end{tikzpicture}
}

\newcommand{\TTjob}[3]{%
    \draw[
        draw=TTblue!80!black,
        fill=TTblue!15,
        pattern=crosshatch,
        pattern color=TTblue!45,
        line width=0.6pt
    ]
        (#1,0)
        rectangle ++(#2,0.7);

    \node[
        font=\small
    ]
        at ({#1 + #2/2},0.35)
        {#3};
}

\newcommand{\ETjob}[3]{%
    \draw[
        draw=ETorange!80!black,
        fill=ETorange!20,
        pattern=dots,
        pattern color=ETorange!50,
        line width=0.6pt
    ]
        (#1,0)
        rectangle ++(#2,0.7);

    \node[
        font=\small
    ]
        at ({#1 + #2/2},0.35)
        {#3};
}

\newcommand{\release}[2]{%
    \draw[
        dashed,
        gray!70,
        line width=0.5pt
    ]
        (#1,0) -- (#1,0.95);

    \node[
        font=\scriptsize,
        inner sep=1.5pt,
        anchor=south
    ]
        at (#1,0.95)
        {#2};
}

\newcommand{\deadline}[2]{%
    \draw[
        densely dotted,
        gray!70,
        line width=0.5pt
    ]
        (#1,0) -- (#1,1.35);

    \node[
        font=\scriptsize,
        inner sep=1.5pt,
        anchor=south
    ]
        at (#1,1.5)
        {#2};
}

\newcommand{\completion}[2]{%
    \draw[
        gray!70,
        line width=0.5pt
    ]
        (#1,-0.12) -- (#1,-0.65);

    \node[
        font=\scriptsize,
        inner sep=1.5pt,
        anchor=north
    ]
        at (#1,-0.85)
        {#2};
}

\newcommand{\WrappedRowSep}{2.65}
\newcommand{\WrappedJobHeight}{0.44}
\newcommand{\WrappedETBottom}{0}
\newcommand{\WrappedTopBottom}{0.62}
\newcommand{\WrappedReleaseHeight}{1.15}
\newcommand{\WrappedDeadlineHeight}{1.50}
\newcommand{\WrappedCompletionDepth}{0.48}

\makeatletter
\newcommand{\WrappedSetupLeft}[1]{%
  \pgfmathtruncatemacro{\WrappedRowTmp}{min(\WrappedLastRow,max(0,floor((#1)/\WrappedUnits)))}%
  \pgfmathsetmacro{\WrappedXTmp}{(#1)-\WrappedRowTmp*\WrappedUnits}%
  \pgfmathsetmacro{\WrappedYTmp}{-\WrappedRowTmp*\WrappedRowSep}%
}
\newcommand{\WrappedSetupRight}[1]{%
  \pgfmathtruncatemacro{\WrappedRowTmp}{min(\WrappedLastRow,max(0,ceil((#1)/\WrappedUnits)-1))}%
  \pgfmathsetmacro{\WrappedXTmp}{(#1)-\WrappedRowTmp*\WrappedUnits}%
  \pgfmathsetmacro{\WrappedYTmp}{-\WrappedRowTmp*\WrappedRowSep}%
}

\newenvironment{etttschedulewrapped}[2]{%
  \begin{tikzpicture}[x=0.8cm,y=1cm,>=Stealth]
  \pgfmathsetmacro{\WrappedTmax}{#1}
  \pgfmathsetmacro{\WrappedUnits}{#2}
  \pgfmathtruncatemacro{\WrappedLastRow}{max(0,ceil(\WrappedTmax/\WrappedUnits)-1)}
  \tikzset{
    ettt wrapped TT/.style={draw=TTblue!80!black,
      fill=TTblue!15,pattern=crosshatch,
      pattern color=TTblue!45,line width=0.6pt},
    ettt wrapped ET/.style={draw=ETorange!80!black,
      fill=ETorange!20,pattern=dots,
      pattern color=ETorange!50,line width=0.6pt}}
  \pgfmathsetmacro{\EW@bottom}{-\WrappedLastRow*\WrappedRowSep-\WrappedCompletionDepth-0.30}
  \node[anchor=east,font=\normalsize,inner sep=1pt,inner xsep=0.3333em]
    at (0,{(\WrappedDeadlineHeight+0.30+\EW@bottom)/2}) {$m$};
  \foreach \EW@row in {0,...,\WrappedLastRow}{%
    \pgfmathsetmacro{\EW@y}{-\EW@row*\WrappedRowSep}
    \pgfmathsetmacro{\EW@start}{\EW@row*\WrappedUnits}
    \pgfmathsetmacro{\EW@end}{min(\WrappedTmax,(\EW@row+1)*\WrappedUnits)}
    \draw[line width=0.9pt] (0,\EW@y)--(\WrappedUnits,\EW@y);
    \pgfmathtruncatemacro{\EW@firsttick}{ceil(\EW@start)}
    \pgfmathtruncatemacro{\EW@lasttick}{floor(\EW@end)}
    \ifnum\EW@firsttick>\EW@lasttick\else
      \foreach \EW@tick in {\EW@firsttick,...,\EW@lasttick}{%
        \draw[line width=0.4pt] ({\EW@tick-\EW@start},\EW@y)
          --({\EW@tick-\EW@start},{\EW@y-0.10});
        \node[font=\scriptsize,anchor=north,inner sep=1pt]
          at ({\EW@tick-\EW@start},{\EW@y-0.10}) {\EW@tick};
      }
    \fi
    \ifnum\EW@row>0
      \draw[->,gray!70] (-0.8,\EW@y)--(-0.15,\EW@y);
    \fi
    \ifnum\EW@row<\WrappedLastRow
      \draw[->,gray!70] ({\WrappedUnits+0.15},\EW@y)
        --({\WrappedUnits+0.8},\EW@y);
    \fi
  }
}{\end{tikzpicture}}

\newcommand{\EW@boxes}[4]{%
  \pgfmathtruncatemacro{\EW@first}{floor((#1)/\WrappedUnits)}%
  \pgfmathtruncatemacro{\EW@last}{max(0,ceil(((#1)+(#2))/\WrappedUnits)-1)}%
  \foreach \EW@row in {\EW@first,...,\EW@last}{%
    \pgfmathsetmacro{\EW@a}{max(#1,\EW@row*\WrappedUnits)}%
    \pgfmathsetmacro{\EW@b}{min((#1)+(#2),(\EW@row+1)*\WrappedUnits)}%
    \pgfmathsetmacro{\EW@y}{-\EW@row*\WrappedRowSep+(#3)}%
    \draw[#4] ({\EW@a-\EW@row*\WrappedUnits},\EW@y)
      rectangle ({\EW@b-\EW@row*\WrappedUnits},{\EW@y+\WrappedJobHeight});
  }%
}

\newcommand{\EW@label}[4]{%
  \pgfmathtruncatemacro{\EW@first}{floor((#1)/\WrappedUnits)}%
  \pgfmathtruncatemacro{\EW@last}{max(0,ceil(((#1)+(#2))/\WrappedUnits)-1)}%
  \def\EW@bestwidth{-1}%
  \edef\EW@scan{\EW@first}%
  \loop
    \pgfmathsetmacro{\EW@a}{max(#1,\EW@scan*\WrappedUnits)}%
    \pgfmathsetmacro{\EW@b}{min((#1)+(#2),(\EW@scan+1)*\WrappedUnits)}%
    \pgfmathsetmacro{\EW@width}{\EW@b-\EW@a}%
    \ifdim\EW@width pt>\EW@bestwidth pt
      \let\EW@bestwidth\EW@width
      \pgfmathsetmacro{\EW@labelx}{(\EW@a+\EW@b)/2-\EW@scan*\WrappedUnits}%
      \pgfmathsetmacro{\EW@labely}{-\EW@scan*\WrappedRowSep+(#3)+\WrappedJobHeight/2}%
    \fi
    \pgfmathtruncatemacro{\EW@scan}{\EW@scan+1}%
  \ifnum\EW@scan<\numexpr\EW@last+1\relax
  \repeat
  \node[font=\small,inner sep=0.5pt] at (\EW@labelx,\EW@labely) {#4};%
}

\newcommand{\TTjobWrapped}[4][\WrappedETBottom]{%
  \EW@boxes{#2}{#3}{#1}{ettt wrapped TT}%
  \EW@label{#2}{#3}{#1}{#4}%
}
\newcommand{\ETjobWrapped}[4][\WrappedETBottom]{%
  \EW@boxes{#2}{#3}{#1}{ettt wrapped ET}%
  \EW@label{#2}{#3}{#1}{#4}%
}
\newcommand{\TTjobRaisedWrapped}[3]{%
  \TTjobWrapped[\WrappedTopBottom]{#1}{#2}{#3}}
\newcommand{\ETjobRaisedWrapped}[3]{%
  \ETjobWrapped[\WrappedTopBottom]{#1}{#2}{#3}}

\newcommand{\ETjobPuncertainWrapped}[5][\WrappedETBottom]{%
  \EW@boxes{#2}{#4}{#1}{ettt wrapped ET}%
  \pgfmathsetmacro{\EW@tail}{(#4)-(#3)}%
  \ifdim\EW@tail pt>0pt
    \EW@boxes{(#2)+(#3)}{\EW@tail}{#1}{draw=ETorange!80!black,
      fill=ETorange!8,densely dashed,line width=0.6pt}%
  \fi
  \WrappedSetupRight{(#2)+(#3)}%
  \draw[densely dashed,ETorange!80!black,line width=0.7pt]
    (\WrappedXTmp,{\WrappedYTmp+(#1)})
    --(\WrappedXTmp,{\WrappedYTmp+(#1)+\WrappedJobHeight});
  \EW@label{#2}{#4}{#1}{#5}%
}

\newcommand{\releaseWrapped}[3][]{%
  \WrappedSetupLeft{#2}%
  \draw[dashed,gray!70,line width=0.5pt]
    (\WrappedXTmp,\WrappedYTmp)--(\WrappedXTmp,{\WrappedYTmp+\WrappedReleaseHeight-0.03});
  \node[font=\scriptsize,anchor=south,inner sep=1pt,#1]
    at (\WrappedXTmp,{\WrappedYTmp+\WrappedReleaseHeight}) {#3};
}
\newcommand{\deadlineWrapped}[3][]{%
  \WrappedSetupRight{#2}%
  \draw[densely dotted,gray!70,line width=0.5pt]
    (\WrappedXTmp,\WrappedYTmp)--(\WrappedXTmp,{\WrappedYTmp+\WrappedDeadlineHeight-0.03});
  \node[font=\scriptsize,anchor=south,inner sep=1pt,#1]
    at (\WrappedXTmp,{\WrappedYTmp+\WrappedDeadlineHeight}) {#3};
}
\newcommand{\completionWrapped}[3][]{%
  \WrappedSetupRight{#2}%
  \draw[gray!70,line width=0.5pt]
    (\WrappedXTmp,{\WrappedYTmp-0.32})--(\WrappedXTmp,{\WrappedYTmp-\WrappedCompletionDepth+0.03});
  \node[font=\scriptsize,anchor=north,inner sep=1pt,#1]
    at (\WrappedXTmp,{\WrappedYTmp-\WrappedCompletionDepth}) {#3};
}

\newcommand{\completionRangeWrapped}[4][]{%
  \pgfmathsetmacro{\EW@range}{(#3)-(#2)}%
  \ifdim\EW@range pt=0pt
    \completionWrapped[#1]{#2}{#4}%
  \else
    \WrappedSetupRight{#2}\let\EW@first\WrappedRowTmp
    \WrappedSetupRight{#3}\let\EW@last\WrappedRowTmp
    \foreach \EW@row in {\EW@first,...,\EW@last}{%
      \pgfmathsetmacro{\EW@a}{max(#2,\EW@row*\WrappedUnits)-\EW@row*\WrappedUnits}%
      \pgfmathsetmacro{\EW@b}{min(#3,(\EW@row+1)*\WrappedUnits)-\EW@row*\WrappedUnits}%
      \pgfmathsetmacro{\EW@y}{-\EW@row*\WrappedRowSep}%
      \draw[gray!70,line width=0.5pt] (\EW@a,{\EW@y-0.34})
        --(\EW@a,{\EW@y-\WrappedCompletionDepth+0.03})--(\EW@b,{\EW@y-\WrappedCompletionDepth+0.03})--(\EW@b,{\EW@y-0.34});
      \ifdim\EW@b pt>\EW@a pt
        \node[font=\scriptsize,anchor=north,inner sep=1pt,#1]
          at ({(\EW@a+\EW@b)/2},{\EW@y-\WrappedCompletionDepth}) {#4};
      \fi
    }%
  \fi
}

\newcommand{\lateDeadlinesWrapped}[1]{%
  \pgfmathsetmacro{\EW@y}{-\WrappedLastRow*\WrappedRowSep}%
  \pgfmathsetmacro{\EW@endx}{\WrappedTmax-\WrappedLastRow*\WrappedUnits}%
  \pgfmathsetmacro{\EW@latex}{max(\WrappedUnits-1,\EW@endx+3)}%
  \pgfmathsetmacro{\EW@axisend}{max(\WrappedUnits,\EW@latex+1)}%
  \pgfmathsetmacro{\EW@labely}{%
    \EW@y+\WrappedReleaseHeight}%
  \draw[line width=0.9pt]
    (\EW@endx,\EW@y)--(\EW@axisend,\EW@y);
  \node[fill=white,inner sep=2pt,font=\large]
    at ({(\EW@endx+\EW@latex)/2},\EW@y) {$\cdots$};
  \draw[line width=0.5pt]
    (\EW@latex,\EW@y)--(\EW@latex,{\EW@y-0.10});
  \draw[densely dotted,gray!70,line width=0.5pt]
    (\EW@latex,\EW@y)--(\EW@latex,{\EW@labely-0.03});
  \node[font=\scriptsize,anchor=south east,inner sep=0pt,fill=white]
    at (\EW@axisend,\EW@labely) {\mbox{#1}};
}
\makeatother

\providecommand{\ETTTscale}{0.75}

\usepackage{newtxtext}
\usepackage{newtxmath}
\newcommand{\fixedettt}{\textsc{Fixed}-\ettt}
\newcommand{\ETs}{\ensuremath{\mathcal{ET}}}
\newcommand{\TTs}{\ensuremath{\mathcal{TT}}}

  \makeatletter
  \def\ps@pprintTitle{\let\@oddhead\@empty\let\@evenhead\@empty
    \def\@oddfoot{\reset@font\hfil\thepage\hfil}\let\@evenfoot\@oddfoot}
  \makeatother

\begin{document}

\begin{frontmatter}

\title{TT-ET: Complexity of jointly scheduling time-triggered and event-triggered jobs on a single resource}

\author[inst1]{David Fischer\corref{cor1}}
\ead{david.fischer@cvut.cz}

\author[inst2]{Claire Hanen}
\ead{claire.hanen@lip6.fr}

\author[inst1]{Zdeněk Hanzálek}
\ead{zdenek.hanzalek@cvut.cz}

\cortext[cor1]{Corresponding author}

\address[inst1]{Czech Institute of Informatics, Robotics and Cybernetics (CIIRC), Czech
Technical University in Prague, Prague, Czech Republic}
\address[inst2]{Laboratoire d'Informatique de Paris 6 (LIP6), Sorbonne Université, Paris, France}

\begin{abstract}
Many real-time systems share a single resource between time-triggered (TT) and event-triggered (ET) jobs.
Both types of jobs have fixed deadlines.
Time-triggered jobs also have fixed release and processing times, and their start times are fixed prior to runtime by an offline schedule.
In contrast, event-triggered jobs have uncertain release and processing times within a jitter range, and their start times are only determined at runtime by a given online scheduling policy.
In this work, we study the computational complexity for the problem of deciding whether there exists a schedule of the time-triggered jobs such that, in every possible realization of the uncertainties of the event-triggered jobs, all jobs meet their deadlines.
We do this for three types of priority-based online scheduling policies: preemptive, rigid, and list scheduling policies.
For preemptive and rigid policies, we prove that the problem is strongly $\NP$-complete, and that a given schedule of the time-triggered jobs can be verified in polynomial time.
For list scheduling policies, such as earliest-deadline-first list scheduling, we show that the problem is $\stwo$-complete; this holds already when only release times or only processing times are uncertain.
Our results show that the type of the scheduling policy, rather than the uncertainty itself, determines the difficulty of the problem, and that list scheduling policies require solution approaches beyond those for $\NP$-complete problems.
\end{abstract}

\begin{keyword}
Scheduling \sep
Schedulability Analysis \sep
Complexity theory \sep
Combinatorial optimization
\end{keyword}

\end{frontmatter}

\section{Introduction}
\label{sec:introduction}

\subsection{Motivation}
\label{sec:motivation}

Resource sharing, which frequently arises in many applications, may be handled by different approaches. On railways, each track segment holds at most one train at a time, and an algorithm precomputes which train uses which segment and when~\citep{Lamorgese_ad355365-855f-3507-86a0-8df909670970}; such a system is called \emph{time-triggered} (TT). At unsignalized intersections, in contrast, no schedule exists: a policy such as priority to the right resolves conflicts online in response to events, and the worst-case response time of a car can be analyzed~\citep{Reddy10443586}; such a system is called \emph{event-triggered} (ET).

Typically, we assume a system is either ET or TT, but many applications require both approaches. For example, a maintenance technician executes tasks, each characterized by its own time window and processing time. The objective is to complete all tasks on time. The technician announces his weekly schedule with fixed-date TT tasks~\citep{LENSTRA1977343}. Yet he is willing to take on new ET tasks~\citep{Nasri17} that occur during the week and handle them using the Earliest Deadline First policy. When he fills Monday to Wednesday with TT tasks, then the response time for an ET task released on Monday is at least three days. When he fills Monday, Wednesday, and Friday with TT tasks, the reaction time for ET tasks improves, but he is not able to service a two-day ET task. Therefore, given certain characteristics of ET tasks, the technician needs to synthesize the TT schedule with a certain degree of sparsity (or porosity), such that the analysis of ET tasks yields a positive result, if possible.

Prominent examples of TT-ET systems are real-time communication protocols used in cars, airplanes, robots, complex production machines, and digital audio transmission~\citep{WANG2025108292}. Some of them strictly divide TT and ET traffic into time intervals. For example, FlexRay~\citep{Dvorak8526329} uses a static segment for TT messages and a dynamic segment for ET messages. Profinet IO IRT (Isochronous Real-Time)~\citep{Hanzalek5499439} has a dedicated Class 3 time interval for TT messages. On the other hand, other protocols, such as TT Ethernet~\citep{Hanzalekicores22} or TSN~\citep{Vlk9157984}, allow interleaving of TT and ET messages, but to our knowledge, no approach enables combined TT synthesis and ET analysis.
\subsection{Problem definition}
\label{sec:problem_definition}
In this paper, we consider disjoint, finite sets  $\ETs$ (\emph{event-triggered}) and  $\TTs$ (\emph{time-triggered} ) of jobs to be scheduled on a single machine. Job  $j\in\TTs$   has fixed parameters, release time $r_j$, deadline $d_j$ and processing time $p_j$, with $r_j\geq 0$ and $p_j>0$.
The start times of $\tt$ jobs are chosen before execution.

Event-triggered jobs are scheduled at runtime by a given scheduling policy, without colliding with scheduled $\tt$ jobs, based on a given priority order.  Each $\et$ job $j$ has a \emph{priority} $\pi_j$, with smaller values indicating higher priority.
Each $j\in\ETs$ has a non-negative \emph{release interval} $[\underline{r_j},\overline{r_j}]$ (the \emph{release jitter}), a positive \emph{processing-time interval} $[\underline{p_j},\overline{p_j}]$ (the \emph{processing-time jitter}), and an \emph{absolute deadline} $d_j$.
If $\underline{r_j}$ and $\overline{r_j}$ ($\underline{p_j}$ and $\overline{p_j}$) coincide, we may simply write $r_j$ ($p_j$).
A \emph{scenario} $\omega$ is an assignment of release times $r_j^{\omega}$ and processing times $p_j^{\omega}$ to jobs $j\in\ETs$, with $r_j^{\omega} \in [\underline{r_j},\overline{r_j}]$ and $p_j^{\omega} \in [\underline{p_j},\overline{p_j}]$. We denote the set of all possible scenarios (every combination of $r_j^{\omega}$ and $p_j^{\omega}$ for all $j \in \ETs$) by $\Omega(\mc I)$.

 We study different policies based on fixed priorities, which are the most used in applications, namely rigid policy (R), list policy (L), and preemptive policy (P). For rigid and list policies, we also distinguish clairvoyant and non-clairvoyant variants, depending on whether an $\et$ job's actual processing time is known at its release (\autoref{sec:prelim}). In a rigid policy,  $\et$ jobs are always scheduled in the order of their priorities. In a list policy, if the machine is available at time $t$, an eligible $\et$ job is scheduled at $t$ (if any), using priorities to break ties between eligible jobs. In a preemptive policy, a $\tt$ job, or an $\et$ job $i$ may interrupt the execution of an $\et$ job $j$ if $\pi_i<\pi_j$, which is then resumed later.

The problem studied in this paper, denoted by $\ettt_X$, is whether there exists a feasible schedule of $\tt$ jobs on a single machine so that for any scenario of $\Omega(\mc I)$, all $\et$ jobs meet their deadlines when scheduled by the given policy $\Pi$ of type $X\in\{R, L, P\}$ on the same machine. For an unspecified policy, the problem is denoted by $\ettt$. We also denote by $\fixedettt_X$ the problem that decides, for a given fixed schedule of the $\tt$ jobs, whether policy $\Pi$ guarantees $\et$ jobs to meet their deadlines, for all scenarios.

The problem $\ettt$ is strongly related both to robust scheduling, where a schedule or policy must meet the requirements in all scenarios, and to bilevel scheduling, where two actors decide separately.
However, in contrast to both, the policy handling the uncertainty is given in $\ettt$.
To the best of our knowledge, the $\ettt$ problem has not yet been studied from a theoretical point of view, despite its practical relevance. However, some related algorithmic and experimental papers are discussed in Section~\ref{sec:related-work}. As a first step, we therefore undertake a complexity analysis.

\subsection{Our Contributions}
\label{sec:contributions}
We give an overview of our contributions in Table~\ref{tab:ettt_results_overview_complexity}.
Note that $\ettt$ is already strongly $\NP$-hard in the case of $\ETs = \emptyset$, as this problem is synonymous with deciding if the maximum lateness is zero for a given set of $\tt$ jobs on a single processor, which is well-known to be strongly $\NP$-hard~\citep{GJ79}.
Roughly speaking, the class $\stwo$ contains all problems that ask whether there exists some object $x$ such that, for all objects $y$, some easy-to-check property of $x$ and $y$ holds~\citep{GW25}. From this informal definition, $\ettt$ can be naturally cast as a $\stwo$ problem, which raises the natural question whether the problem is $\stwo$-complete. We answer this question for the different policies and for several types of jitter affecting the $\et$ jobs: jitter on processing times only, on release times only, or on both.

\begin{table}[ht!]
    \centering
    \small
    \newcommand{\tabres}[2]{\makecell[t]{#1\\[-1pt]{\footnotesize #2}}}
    \ADLinactivate
    \begin{tabular}{@{}l|c|c|c|c@{}}
        \hline
        & \multicolumn{4}{c}{jitter of the $\et$ jobs}\\
        \cline{2-5}
        Problem & none & release only & processing only & both\\
        \hline
        $\ettt$
        & \tabres{s.\ $\NP$-c.}{\shortstack{Lem.~\ref{lem:ettt_fixed_r_and_p_in_NP}\\\citep{GJ79}}}
        & \tabres{$\stwo$-c.}{\shortstack{Lem.~\ref{lem:ettt_in_stwo}\\Thm.~\ref{thm:ettt_stwo_complete_fixed_p}}}
        & \tabres{$\stwo$-c.}{\shortstack{Lem.~\ref{lem:ettt_in_stwo}\\Thm.~\ref{thm:ettt_stwo_complete_fixed_r}}}
        & \tabres{$\stwo$-c.}{\shortstack{Lem.~\ref{lem:ettt_in_stwo}\\Thms.~\ref{thm:ettt_stwo_complete_fixed_p},~\ref{thm:ettt_stwo_complete_fixed_r}}}\\
        \hline
        $\ettt_L$
        & \tabres{s.\ $\NP$-c.}{\shortstack{Lem.~\ref{lem:ettt_fixed_r_and_p_in_NP}\\\citep{GJ79}}}
        & \tabres{$\stwo$-c.}{Thm.~\ref{thm:ettt_stwo_complete_fixed_p}}
        & \tabres{$\stwo$-c.}{Thm.~\ref{thm:ettt_stwo_complete_fixed_r}}
        & \tabres{$\stwo$-c.}{Thms.~\ref{thm:ettt_stwo_complete_fixed_p},~\ref{thm:ettt_stwo_complete_fixed_r}}\\
        \hline
        $\ettt_R$
        & \multicolumn{4}{c}{\tabres{strongly $\NP$-complete}{Thm.~\ref{thm:NPrigid}}}\\
        \hline
        $\fixedettt_R$
        & \multicolumn{4}{c}{\tabres{Polynomial}{Thm.~\ref{thm:fixedTT_rigid}}}\\
        \hline
        $\ettt_P$
        & \multicolumn{4}{c}{\tabres{strongly $\NP$-complete}{Thm.~\ref{thm:Npcomplete_preemptive}}}\\
        \hline
         $\fixedettt_P$
        & \multicolumn{4}{c}{\tabres{Polynomial}{Lem.~\ref{lem:ettt_pmtn_fixed_reduction}, Thm.~\ref{thm:et_preempt}}}\\
        \hline
    \end{tabular}
    \caption{Complexity by policy type and jitter of the $\et$ jobs. $\ettt_X$, $X\in\{L,R,P\}$, restricts $\ettt$ to input policies of type $X$; the concrete policy remains part of the input in every row. \emph{Release only} means $\underline{p_j}=\overline{p_j}$ and \emph{processing only} means $\underline{r_j}=\overline{r_j}$ for all $j\in\ETs$.
    ``s.\ $\NP$-c.''\ and ``$\stwo$-c.''\ abbreviate strongly $\NP$-complete and $\stwo$-complete. All results hold for both clairvoyant and non-clairvoyant information models.}
    \label{tab:ettt_results_overview_complexity}
\end{table}

Section~\ref{sec:prelim}  discusses related work and presents, with more accurate definitions and notations,  the $\ettt$ problem. It establishes its $\NP$ membership when there is no jitter for the $\et$ jobs. Section~\ref{sec:preempt} then studies the complexity of $\ettt$ with preemptive policies. In Section~\ref{sec:rigid} we prove our results on rigid policies, while the $\stwo$-completeness of list policies is proved in Section~\ref{sec:list}. Conclusion and future work are discussed in Section~\ref{sec:conclusion}.

\section{Preliminaries}
\label{sec:prelim}
 \subsection{Related Work}
\label{sec:related-work}

The combination of an offline time-triggered schedule with runtime scheduling of event-triggered work has been studied in several real-time models.
Closely related to the formulation considered here, \citet{Jaros22} studies the synthesis of TT start times in the presence of fixed-priority ET jobs with release jitter and execution-time variation.
\citet{Halaska} considers dedicated resources and precedence constraints.
These algorithmic studies motivate the complexity question addressed in this paper: whether a single TT schedule can guarantee that a specified ET scheduling policy meets all deadlines for every admissible scenario.

Some approaches directly address the verification question arising in $\ettt$ when $\TTs=\emptyset$, for the scheduling policies they support. E.g. \citet{Nasri17}, \citet{VJH24} and \citet{RGNN23} propose exact exponential algorithms for  list policies.
Competitive online scheduling \citep{BaruahEtAl92,CPKS14}, robust single-machine scheduling \citep{UEB14,LMB13}, and priority assignment \citep{DB07,Subramani07} evaluate or design runtime decisions, whereas in the problem $\ettt$, the policy is given.

Most algorithmic work on combined TT/ET systems considers recurrent (periodic or sporadic) tasks \citep{PEP02,Real19,FCB24,FC26}, or slot shifting, where the static schedule may adapt at runtime \citep{Fohler95,AIF25,IF09}; in $\ettt$, jobs are not recurrent and the $\tt$ start times are fixed across scenarios. For recurrent tasks, preemptive uniprocessor feasibility is strongly $\mathrm{co}\NP$-complete for asynchronous periodic \citep{BRH90} and for constrained-deadline sporadic tasks \citep{EY15}; this hardness stems from the compact \enquote{high-multiplicity} representation of recurrent tasks, whereas for the explicitly given finite job sets of $\ettt$, verification under preemptive policies is polynomial (\autoref{thm:et_preempt}).

Strong controllability of disjunctive temporal networks with uncertainty \citep{BW19} and interdiction and min-max regret versions of many $\NP$-complete problems \citep{GW25} are $\stwo$-complete and share the structure of $\ettt$, an existential choice followed by universal quantification over scenarios. Neither applies here: our $\et$ start times are produced by a given policy rather than fixed in advance or chosen by an optimizing player, and the complexity of $\ettt$ depends on that policy (\autoref{tab:ettt_results_overview_complexity}), which no result based only on the problem structure can capture.

\subsection{Definitions and properties}
\begin{figure}[ht]
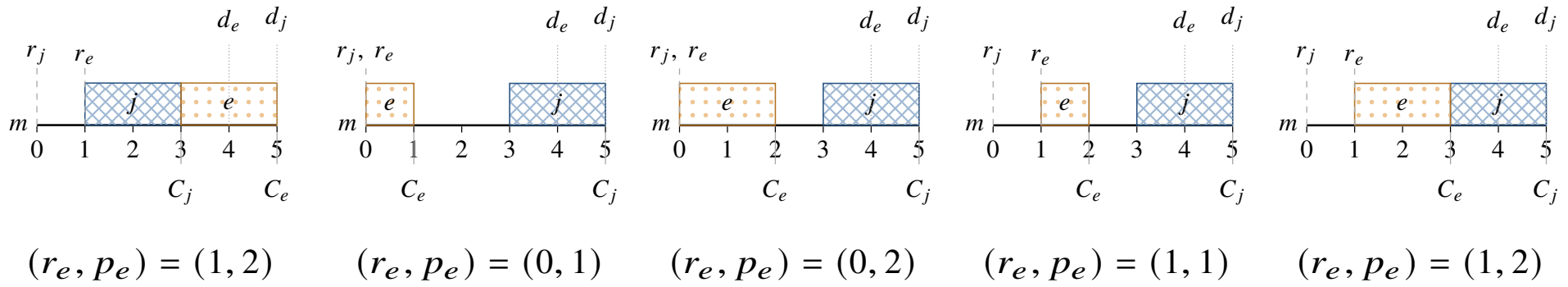

    \centering
    \captionsetup{skip=3pt}

    \begin{subfigure}[t]{0.19\textwidth}
        \centering

                \begin{minipage}[t]{\linewidth}
            \centering
            \resizebox{\linewidth}{!}{%
                \let\scriptsize\large
                \let\small\large
                \begin{etttschedule}{5}

                    \TTjob{1}{2}{$j$}

                    \ETjob{3}{2}{$e$}

                    \release{0}{$r_j$}
                    \release{1}{$r_e$}

                    \deadline{4}{$d_e$}
                    \deadline{5}{$d_j$}

                    \completion{3}{$C_j$}
                    \completion{5}{$C_e$}

                \end{etttschedule}%
            }

            \vspace{0.05cm}

            {\scriptsize $(r_e,p_e)=(1,2)$}
        \end{minipage}

        \caption{Non-feasible $\tt$ schedule.}
        \label{fig:ettt_example_nonfeasible}
    \end{subfigure}\hfill%
    \begin{subfigure}[t]{0.79\textwidth}
        \centering

        \begin{minipage}[t]{0.24\linewidth}
            \centering
            \resizebox{\linewidth}{!}{%
                \let\scriptsize\large
                \let\small\large
                \begin{etttschedule}{5}

                    \TTjob{3}{2}{$j$}
                    \ETjob{0}{1}{$e$}

                    \release{0}{$r_j,\ r_e$}

                    \deadline{4}{$d_e$}
                    \deadline{5}{$d_j$}

                    \completion{1}{$C_e$}
                    \completion{5}{$C_j$}

                \end{etttschedule}%
            }

            \vspace{0.05cm}

            {\scriptsize $(r_e,p_e)=(0,1)$}
        \end{minipage}
        \hfill
        \begin{minipage}[t]{0.24\linewidth}
            \centering
            \resizebox{\linewidth}{!}{%
                \let\scriptsize\large
                \let\small\large
                \begin{etttschedule}{5}

                    \TTjob{3}{2}{$j$}
                    \ETjob{0}{2}{$e$}

                    \release{0}{$r_j,\ r_e$}

                    \deadline{4}{$d_e$}
                    \deadline{5}{$d_j$}

                    \completion{2}{$C_e$}
                    \completion{5}{$C_j$}

                \end{etttschedule}%
            }

            \vspace{0.05cm}

            {\scriptsize $(r_e,p_e)=(0,2)$}
        \end{minipage}
        \hfill
        \begin{minipage}[t]{0.24\linewidth}
            \centering
            \resizebox{\linewidth}{!}{%
                \let\scriptsize\large
                \let\small\large
                \begin{etttschedule}{5}

                    \TTjob{3}{2}{$j$}
                    \ETjob{1}{1}{$e$}

                    \release{0}{$r_j$}
                    \release{1}{$r_e$}

                    \deadline{4}{$d_e$}
                    \deadline{5}{$d_j$}

                    \completion{2}{$C_e$}
                    \completion{5}{$C_j$}

                \end{etttschedule}%
            }

            \vspace{0.05cm}

            {\scriptsize $(r_e,p_e)=(1,1)$}
        \end{minipage}
        \hfill
        \begin{minipage}[t]{0.24\linewidth}
            \centering
            \resizebox{\linewidth}{!}{%
                \let\scriptsize\large
                \let\small\large
                \begin{etttschedule}{5}

                    \TTjob{3}{2}{$j$}
                    \ETjob{1}{2}{$e$}

                    \release{0}{$r_j$}
                    \release{1}{$r_e$}

                    \deadline{4}{$d_e$}
                    \deadline{5}{$d_j$}

                    \completion{3}{$C_e$}
                    \completion{5}{$C_j$}

                \end{etttschedule}%
            }

            \vspace{0.05cm}

            {\scriptsize $(r_e,p_e)=(1,2)$}
        \end{minipage}

        \caption{Feasible $\tt$ schedule for all four scenarios.}
        \label{fig:ettt_example_feasible}
    \end{subfigure}

    \caption{An $\ettt$ instance with $\TTs=\{j\}$, $(r_j,p_j,d_j)=(0,2,5)$, and $\ETs=\{e\}$ with $r_e\in[0,1]$, $p_e\in[1,2]$, $d_e=4$, scheduled by $\Pi=\mathrm{CV}\text{-}L_{\mathrm{EDF}}$ (four scenarios). The $\tt$ schedule in \autoref{fig:ettt_example_nonfeasible} is not feasible, as $e$ misses its deadline in scenario $(r_e,p_e)=(1,2)$. The $\tt$ schedule in
    \autoref{fig:ettt_example_feasible} is a witness, i.e. feasible for all four scenarios.}
    \label{fig:ettt_example}
\end{figure}

Let $\mc I$ be an instance of $\ettt$ with $\ETs$ the set of event-triggered jobs and $\TTs$ the set of time-triggered jobs, with their parameters, and $\Pi$ a scheduling policy for $\et$ jobs  of type $X\in\{L,R,P\}$.  Let $\mc J\defeq\ETs\cupdot\TTs$.  All numbers and intervals are restricted to integers.
  We assume without loss of generality that the $\et$ jobs are indexed in priority order, i.e., $i<j$ whenever $\pi_i<\pi_j$, with ties broken arbitrarily but deterministically. \autoref{fig:ettt_example} illustrates the upcoming definitions; we start by precisely defining feasible schedules.
\begin{definition}[Feasible schedules for a given scenario]
Let $\omega\in\Omega(\mc I)$ be a scenario for $\et$ jobs. A \emph{schedule} $\sigma$ for scenario $\omega$ assigns each job $j$ in some subset of $\mc J$ execution intervals with integer endpoints and total length $p_j^{\omega}$ for $j\in\ETs$, or $p_j$ for $j\in\TTs$, starting no earlier than its release time, with no overlap between jobs. It is \emph{non-preemptive} if each job occupies one uninterrupted interval; otherwise preemption is allowed.
The \emph{start time} $S_j^\sigma(\omega)$ and \emph{completion time} $C_j^\sigma(\omega)$ are the beginning of its first and the end of its last execution interval, respectively; we omit $(\omega)$ for $\tt$ jobs, and omit $\sigma$ when it is clear from context.
A schedule $\sigma$ for scenario $\omega$ is \emph{feasible} if $C_j^\sigma(\omega)\leq d_j$ for every job in that subset. We write $\sigma_{\tt}$ for a schedule of the $\tt$ jobs, fixed across scenarios.
\end{definition}

We now define the elements characterizing our scheduling policies for $\et$ jobs.
A job is \emph{available} if released but unfinished. A \emph{scheduling policy} $\Pi$  for $\et$ jobs deterministically selects an available job to execute or chooses to idle, using the given job parameters and any information observed during execution. Actual releases are observed when they occur. We distinguish policies \wrt{} their available information:
\begin{itemize}[nosep,leftmargin=*]
\item \emph{Clairvoyant (CV):} The actual processing time $p_j^{\omega}$ is revealed upon the job's release.
\item \emph{Non-clairvoyant (NCV):} The actual processing time $p_j^{\omega}$ is revealed only upon the job's completion.
\end{itemize}

Given schedule $\sigma_{\tt}$ of the $\tt$ jobs, and a scenario $\omega$ a non-preemptive $\et$ job $j$ is eligible to start at any time $t$ if (i) $t\ge r_j^{\omega}$, (ii) there is no other job currently being executed at $t$, and (iii) $t+p$ does not exceed the next start of a $\tt$ job, using $p=p_j^{\omega}$ for CV and $p=\overline{p_j}$ for NCV to avoid overlap with the $\tt$ schedule.

We now define our policies.
\begin{definition}[scheduling policies]\label{def:policies} Consider the following policies, with $L$ and $R$ non-preemptive:
\begin{itemize}[nosep,leftmargin=*]
\item $L$ (\emph{list}): whenever the machine is free, execute the highest-priority eligible job that can execute without collision, skipping jobs that cannot.
\item $R$ (\emph{rigid}): execute jobs in the prescribed order, waiting until the first unfinished job is released and can execute without collision.
\item $P$ (\emph{preemptive}): outside TT execution, execute the highest-priority available job, allowing preemption by higher-priority jobs or TT jobs.
\end{itemize}
\end{definition}
Earliest deadline first (EDF) orders jobs by increasing deadline; $L_{\mathrm{EDF}}$ denotes the list scheduling policy using this order.
A policy $\Pi$ is fully specified by its type, information model, and priority order, e.g., $\mathrm{CV}\text{-}L_{\mathrm{EDF}}$ or $\mathrm{NCV}\text{-}R$, and is part of the input; for $P$, CV and NCV coincide. In the terminology of \citet{Nasri17} and \citet{VJH24}, $P$ is work-conserving and $R$ is not; $L$ idles only to avoid collisions with $\tt$ jobs.
We are now ready to formally define the problem considered here.
\begin{definition}[\ettt]
\label{def:ettt}
An instance $\mc I$ of $\ettt$ is a triple $(\TTs,\ETs,\Pi)$, where $\TTs$ is a set of $n_{\tt}$ time-triggered jobs, $\ETs$ is a set of $n_{\et}$ event-triggered jobs, and $\Pi$ is part of the input; we only consider policies that can be executed in time polynomial in the size of the input, i.e., of $\TTs$ and $\ETs$. We write $n \defeq n_{\tt}+n_{\et}$. The question is whether there exists a feasible non-preemptive $\tt$ schedule $\sigma_{\tt}$ such that all $\et$ jobs meet their deadlines in every scenario under $\Pi$ with this schedule. We call such a schedule $\sigma_{\tt}$ \emph{feasible for $\mc I$} or a \emph{witness for $\mc I$}. Throughout, $\Pi$ is executed alongside a given $\sigma_{\tt}$, i.e., \emph{with respect to $\sigma_{\tt}$}; the $\tt$ start times are identical in all scenarios, while the $\et$ start times and execution order may vary.
\end{definition}
For given $\Pi$ and $\sigma_{\tt}$, a scenario $\overline{\omega}\in\Omega(\mc I)$ is a \emph{worst-case scenario} if some $\et$ job misses its deadline in $\overline{\omega}$ whenever some $\et$ job misses its deadline in some scenario.
We use $\ettt_X$ and $\fixedettt_X$ as introduced in \autoref{sec:problem_definition}, where $\fixedettt_X$ is given a feasible $\tt$ schedule $\sigma_{\tt}$. The variants $\ettt_L$ and $\ettt_R$ include both CV and NCV policies unless stated otherwise. We write $\et_X$ for the restriction of $\ettt_X$ to instances with $\TTs=\emptyset$, i.e., the special case of $\fixedettt_X$ with an empty $\tt$ schedule. Since $\fixedettt_X$ verifies a given witness, $\ettt_X\in\NP$ whenever $\fixedettt_X$ is solvable in polynomial time.
Without jitter, there is a single scenario, so a given $\sigma_{\tt}$ can be verified by one simulation of $\Pi$:
\begin{lem}
    \label{lem:ettt_fixed_r_and_p_in_NP}
    $\ettt$, with $\underline{p_j} = \overline{p_j} \land \underline{r_j} = \overline{r_j}$ for all jobs $j \in \ETs$, is in $\NP$.
\end{lem}
\begin{proof}
    Given $\sigma_{\tt}$, check its feasibility and simulate $\Pi$ in the single scenario; both take polynomial time.
\end{proof}

\section{$\ettt$ with Preemptive Scheduling Policies}
\label{sec:preempt}
 In this section we prove the following theorems:
 \begin{thm}
 \label{thm:Npcomplete_preemptive}
     Problem $\ettt_P$  is strongly $\NP$-complete.
 \end{thm}
 \begin{thm}
    \label{thm:et_preempt} Problem $\fixedettt_P$ can be solved in time $\mathcal{O}(n^2\log n)$, where $n=n_{\tt}+n_{\et}$
\end{thm}

  We first establish a reduction from the problem with fixed TT schedule to $\et_P$. We   prove some basic properties of workloads on intervals in a preemptive schedule, that yield a polynomial number of dominant scenarios for $\et$. We use the TT schedule as a certificate, and prove that once it is fixed we can decide in polynomial time whether a job will miss its deadline. This gives the proofs of our theorems.

 \subsection{Basic properties of $\ettt$ with preemptive policy and fixed TT schedule}
 Notice that in a preemptive scheduling policy, a job can only be interrupted by higher priority jobs.
 We deduce the following lemma
 \begin{lem}
     \label{lem:ettt_pmtn_fixed_reduction}
    The problem $\fixedettt_P$ with preemptive policy and fixed schedule of the TT jobs polynomially reduces to $\et_P$.
 \end{lem}
 \begin{proof}
     Let $\mathcal{I}$ be an instance of $\ettt$ with preemptive policy, and assume a schedule $\sigma$ of the TT jobs is given. We build an instance $\mathcal{I}'$ of $\et_P$ by considering the set of TT jobs as additional ET jobs of highest priority in $\mathcal{I'}$: $\ETs(\mathcal{I}')=\ETs(\mathcal{I})\cup \TTs(\mathcal{I})$.  For $i\in \TTs(\mathcal{I})$  we set $\underline{r_i}=\overline{r_i}=S_i^\sigma, d_i=C_i^\sigma $. We then renumber the jobs of $\mathcal{I'}$ such that jobs of $ \TTs(\mathcal{I})$ are the first jobs, in any order, and then jobs of $ \ETs(\mathcal{I})$ in the same order as in $\mathcal{I}$.
     According to our previous remark, in $\mathcal{I'}$, jobs of $\TTs(\mathcal{I})$ will not be preempted, so they will always be scheduled non preemptively according to $\sigma$. So in any scenario $\omega$ for the jobs of $\ETs(\mathcal{I})$, the preemptive schedule of instance $\mathcal{I}$ with fixed TT schedule $\sigma$ equals the preemptive schedule of instance $\mathcal{I}'$. This implies that a job of $\ETs(\mathcal{I})$ misses its deadline in $\mathcal{I}$ if and only if it misses its deadline in $\mathcal{I}'$.
 \end{proof}

 So, to prove that the $\ettt$ problem with fixed TT schedule and preemptive policy is polynomial, we study the complexity of  $\et$ with preemptive scheduling policy.

 Let us denote by $H_i$ the set of jobs $h\le i$ (including $i$).   Let  $\omega$ be a scenario for the jobs, $i$ an ET job and $a,b$ two integers such that $a<b$. We denote by $H_i^{\omega}(a,b)$ the set of jobs of $H_i$ released in the interval $[a,b)$ in scenario $\omega$:
  \begin{equation}H_i^{\omega}(a,b)=\{j\in H_i, a\le r_j^{\omega}<b\}.\end{equation} We define the workload of this set for scenario $\omega$ and denote by $W_i^{\omega}(a,b)$ the value \begin{equation}W_i^{\omega}(a,b)=\sum_{j\in H_i^{\omega}(a,b)}p_j^{\omega}\end{equation}

  We prove a basic lemma that characterizes the completion times of jobs in a preemptive schedule of the $\et$ instance.
  \begin{lem}[Characterization of completion times]
\label{lem:char}
Fix a scenario $\omega$.  Then
\begin{enumerate}[label=(\alph*)]
  \item\label{char:a} if $i$ is unfinished at time $b>r^{\omega}_i$, then there is
  $a\le r^{\omega}_i$ with \\ $W^{\omega}_i(a,b)>b-a$;
  \item\label{char:b}
  $C_i(\omega)=\min\bigl\{\,b>r^{\omega}_i \;:\; W^{\omega}_i(a,b)\le b-a \text{ for all } a\le r^{\omega}_i\,\bigr\}$.

\end{enumerate}
\end{lem}

\begin{proof}
jobs of lower priority than $i$ are processed in a slot only if no job of
$H_i$ is pending in that slot; by induction over the slots, the set of slots
used by $H_i$ jobs, and which $H_i$ job uses each of them, is the same with or
without the lower-priority jobs. Hence we may assume all jobs belong to $H_i$.

\ref{char:a} Let $a$ be the largest integer $a\le b$ such that the slot
$[a-1,a)$ is idle, or $a=0$ if there is none. Since $i$ is pending in every
slot of $[r^{\omega}_i,b)$ and the policy is work-conserving, no slot of
$[r^{\omega}_i,b)$ is idle; hence $a\le r^{\omega}_i$. A slot is idle only when no job is
pending, and a job released at $a-1$ would be pending in slot $[a-1,a)$; so every
job released before $a$ is complete at $a$. All $b-a$ slots of $[a,b)$ are busy,
and all of them process work released in $[a,b)$. As $i$, released in $[a,b)$,
is unfinished at $b$, we get $W^{\omega}_i(a,b)>b-a$.

\ref{char:b} Let $c=C_i(\omega)$ and $a\le r_i^{\omega}$. In slot $[c-1,c)$ job $i$ is processed, so no job of
higher priority is pending in that slot; hence every job of $H_i$ released before
$c$ is complete at $c$, and work released in $[a,c)$, including $i$, is processed in $[a,c)$,
giving $W^{\omega}_i(a,c)\le c-a$ for all $a\le r_i^{\omega}$. Thus $c$ belongs to the set.
Conversely, every $b$ with $r^{\omega}_i<b<c$ is not in the set: $i$ is unfinished
at $b$, and \ref{char:a} gives a violating $a\le r_i^{\omega}$. So $c$ is the minimum.

\end{proof}
\subsection{Processing times jitter in $\et$}
Consider an instance of $\et_P$ and a scenario $\omega$. We define the worst case processing time scenario $p(\omega)$ built from $\omega$ by setting of each job $i$ $p_i^{p(\omega)}=\overline{p_i}$, and setting the release times in $p(\omega)$ as in $\omega$.
An immediate outcome of  Lemma~\ref{lem:char}  is the dominance of scenario $p(\omega)$ over scenario $\omega$.
\begin{lem}
    Let $\omega$ be any scenario. Then for any job $i$, $C_i(\omega)\le C_i(p(\omega))$.
    \label{lem:dominance_proctime_jitter}
\end{lem}
\begin{proof}
Let $\omega$ be a scenario, and  $i$ be a job. By Lemma~\ref{lem:char}\ref{char:b}, we know that for $b=C_i(p(\omega))$ and any $a\le r_i^{\omega}$,  $W_i^{p(\omega)}(a,b)\le b-a$. Then, $ W_i^{\omega}(a,b)\le W_i^{p(\omega)}(a,b)\le b-a$, so that $C_i(\omega)\le C_i(p(\omega))$.
\end{proof}
This implies that if there is only processing time jitter in the $\et$ instance, there is a unique worst case scenario.
\begin{cor}
\label{cor:worstcase_proctime_jitter}
Let $\mathcal{I}$ be an instance of $\et_P$. Let $\mathcal{I}'$ be the instance built from  $\mathcal{I}$  by setting the processing times of jobs to their maximum value. Then
     $\mathcal{I}$  is feasible if and only if  $\mathcal{I}'$  is feasible. If in instance  $\mathcal{I}$  there are no release time jitter, then the feasibility check can be done by running the preemptive schedule once on instance  $\mathcal{I}'$ in time $\mathcal{O}(n_{\et}\log(n_{\et}))$.
     \end{cor}
     \begin{proof}
     If $\mathcal{I}$ is feasible, then in any scenario, including the ones with maximum processing times, all jobs meet their deadlines, so that $\mathcal{I}'$ is feasible. Conversely if $\mathcal{I}'$ is feasible, then for any scenario $\omega$ of $\mathcal{I}$, we can build the scenario $p(\omega)$ which is in instance $\mathcal{I}'$  and thus in which all jobs meet their deadlines; $\forall i, C_i(p(\omega))\le d_i$. By Lemma~\ref{lem:dominance_proctime_jitter}, $\forall i, C_i(\omega)\le C_i(p(\omega))\le d_i$.

     So if in instance $\mathcal{I}$ there are no release time jitter, we can just run the preemptive schedule on $\mathcal{I}'$ and check whether there is a late job. To run the schedule we need to sort the jobs according to their release times so as, when a job is scheduled, to compute the next event at which the decision can be modified (completion of a job or next release time). Obviously there are $\mathcal{O}(n_{\et})$ such events, so the main complexity is to sort the jobs ($\mathcal{O}(n_{\et}\log(n_{\et}))$) and put the pending jobs in a data structure that allows in $\mathcal{O}(\log(n_{\et}))$ to retrieve the highest priority job at a decision event.
     \end{proof}
\subsection{Release times jitter in $\et$}
According to Corollary~\ref{cor:worstcase_proctime_jitter}, we can assume that in any instance of $\et_P$ there is no processing time jitter, since we can set the processing times to their maximum value to check feasibility.
Let $i$ be a job. We define the canonical scenario of $i$ and denote by $\omega(i)$ the following scenario:
\begin{itemize}
\item  $r_i^{\omega(i)}=\overline{r_i}$
\item If $j>i$, $r_j^{\omega(i)}=\overline{r_j}$ (this is for the sake of clarity but it could be any value)
\item if $j<i$ and $\overline{r_j}\le\overline{r_i}$, $r_j^{\omega(i)}=\overline{r_j}$
\item If $j<i$ and $\underline{r_j}>\overline{r_i}$,  $r_j^{\omega(i)}=\underline{r_j}$
\item Otherwise, $r_j^{\omega(i)}=\overline{r_i}$
\end{itemize}
We claim that if the canonical scenario  of $ i$ yields  a feasible preemptive schedule then in any scenario, $i$ will meet its deadline. More accurately,
\begin{lem}
    \label{lem:canonical_scenario}
    Let $\omega$ be any scenario, and $i$ a job. Then $C_i(\omega)\le C_i(\omega(i))$.
\end{lem}
\begin{proof}
Write $c\defeq C_i(\omega)$ and $c^*\defeq C_i(\omega(i))$. By Lemma~\ref{lem:char},
$c^*>\overline{r_i}$. If $c\le\overline{r_i}+1$ we are done, so assume $c>\overline{r_i}+1$, and let
$b$ be any integer with $\overline{r_i}<b<c$. We show that $i$ is unfinished at $b$ in
$\omega(i)$; this gives $c^*\ge c$.

Since $b<c$, job $i$ is unfinished at $b$ in $\omega$, and $b>\overline{r_i}\ge r^{\omega}_i$. By
Lemma~\ref{lem:char}\ref{char:a} there is $a\le r^{\omega}_i\le\overline{r_i}$ with
$W^{\omega}_i(a,b)>b-a$. We claim $W^{\omega(i)}_i(a,b)\ge W^{\omega}_i(a,b)$. It suffices to show that every job
$j\in H_i^{\omega}(a,b)$ , i.e.\ with $a\le r^{\omega}_j<b$, is also released
in $[a,b)$ in scenario $\omega(i)$. For $j=i$:
$r^{\omega(i)}_i=\overline{r_i}\in[a,b)$. For an ET job $j<i$ distinguish:
\begin{itemize}
\item $\overline{r_j}\le\overline{r_i}$: then $r^{\omega(i)}_j=\overline{r_j} \ge r^{\omega}_j\ge a$ and
$\overline{r_j}\le\overline{r_i}<b$.
\item $\underline{r_j}\le\overline{r_i}<\overline{r_j}$: then $r^{\omega(i)}_j=\overline{r_i}\in[a,b)$.
\item $\underline{r_j}>\overline{r_i}$: then $r^{\omega(i)}_j=\underline{r_j}\le r^{\omega}_j<b$ and
$\underline{r_j}>\overline{r_i}\ge a$.
\end{itemize}
Hence, $H^{\omega}_i(a,b)\subseteq H^{\omega(i)}_i(a,b)$, and $W^{\omega(i)}_i(a,b)\ge W^{\omega}_i(a,b)>b-a$. By
Lemma~\ref{lem:char}\ref{char:b} (the condition fails at $b$), $b\ne c^*$; as this
holds for every $b\in(\overline{r_i},c)$ and $c^*>\overline{r_i}$, we get $c^*\ge c$.
\end{proof}
\subsection{Theorems proofs}
We deduce from Lemma~\ref{lem:dominance_proctime_jitter} and Lemma~\ref{lem:canonical_scenario} our Theorem~\ref{thm:et_preempt} that states that $\et_P$ can be solved in polynomial time:

\begin{proof}[Proof of Theorem~\ref{thm:et_preempt}]
    By Lemma~\ref{lem:ettt_pmtn_fixed_reduction}, an instance of $\fixedettt_P$ reduces in linear time to an instance of $\et_P$ with $n=n_{\tt}+n_{\et}$ jobs. We show that the latter can be solved in $\mathcal{O}(n_{\et}^2\log(n_{\et}))$, where $n_{\et}$ is its number of jobs; applied to the reduced instance, this gives the claimed bound.
    Let $\mathcal{I}$ be an instance of $\et_P$. We first build the worst case processing time instance in $\mathcal{O}(n_{\et})$. Then for each job $i$, we build scenario $\omega(i)$ in $\mathcal{O}(n_{\et})$ and then run the preemptive schedule for this scenario in $\mathcal{O}(n_{\et}\log(n_{\et}))$ (we need to sort the release times). If $i$ misses its deadline in scenario $\omega(i)$ then the instance is infeasible, otherwise in any scenario, $i$ will meet its deadline. So the overall complexity is $\mathcal{O}(n_{\et}^2\log(n_{\et}))$.
\end{proof}

We can now state the proof of our first theorem, stating the strong $\NP$-completeness of $\ettt_P$.

\begin{proof}[Proof of Theorem~\ref{thm:Npcomplete_preemptive}]
Let us consider an instance of $\ettt$. We can consider a $TT$ schedule as a certificate (that does not depend on the ET jobs' parameters).  According to Lemma~\ref{lem:ettt_pmtn_fixed_reduction}, we can build in linear time an instance of $\et_P$ with $n=n_{\tt}+n_{\et}$ jobs for which we can check feasibility in polynomial time according to Theorem~\ref{thm:et_preempt}. Hence $\ettt_P$ is in $\NP$. Since it is strongly $\NP$-hard even when there are no ET jobs, it is strongly $\NP$-complete.
\end{proof}

\section{$\ettt$ with Rigid Scheduling Policies}
\label{sec:rigid}
In this section we prove that, for both the CV and the NCV variant of the rigid policy, we have the following complexity results:
\begin{thm}
    \label{thm:NPrigid}
    $\ettt_R$ is strongly $\NP$-complete.
\end{thm}
\begin{thm}
    \label{thm:fixedTT_rigid}
    There is a unique worst case scenario so that for any TT schedule, feasibility of  $\fixedettt_R$  can be solved in $\mathcal{O}(n_{\tt}\log(n_{\tt})+n_{\et}
     )$.
\end{thm}

\subsection{Complexity results}

If the scheduler is rigid, then we can interpret the priorities as considering that all ET jobs form a chain linked by precedence constraints.
So the completion time of an ET job $i$ in scenario $\omega$, assuming a given TT schedule is:
$C_i(\omega)=\max(r_i^{\omega},C_{i-1}(\omega))+p_i^{\omega}$ if there is no TT job $k$ that would collide with $i$, i.e., such that $C_k> \max(r_i^{\omega},C_{i-1}(\omega))$ and $C_k-p_k<\max(r_i^{\omega},C_{i-1}(\omega))+p_i^{\omega}$ (with $\overline{p_i}$ instead of $p_i^{\omega}$ if we consider a $\mathrm{NCV}\text{-}R$ policy). Otherwise if such a TT job exists let $k$ be the one with maximum completion time, then $i$ cannot start before $C_k$, and the rule is applied again from $C_k$.

\begin{lem}
\label{lem:suffix}
   Assuming a given TT schedule, in $\mathrm{CV}\text{-}R$ or $\mathrm{NCV}\text{-}R$ variants, if two scenarios $\omega,\omega'$ are identical for jobs $j>i$ and if $C_i(\omega)\le C_i(\omega')$, then $\forall j>i, C_j(\omega)\le C_j(\omega')$.
\end{lem}
\begin{proof}
    We prove it by induction on $n_{\et}-i$. It is trivially true for $i=n_{\et}$, since there are no ET job $j>i$.
    Suppose that it is true for $i+1$, and let us prove it for $i$.
    Let us define the ideal starting time of $i+1$ in scenario $\omega$ as $e_{i+1}(\omega)=\max(r_{i+1}^{\omega},C_{i}(\omega))$. If there is a TT job $k$ that collides with $i+1$ if it was scheduled at $e_{i+1}(\omega)$, then $i+1$ starts at the earliest time not before $e_{i+1}(\omega)$ at which it collides with no TT job; as $C_i(\omega)\le C_i(\omega')$, we have $e_{i+1}(\omega')\ge e_{i+1}(\omega)$, and as the collision test is the same in both scenarios, $C_{i+1}(\omega')\ge C_{i+1}(\omega)$.

    If $i+1$ can start at $e_{i+1}(\omega)$ in scenario $\omega$, then either it can start at $e_{i+1}(\omega')\ge e_{i+1}(\omega)$ in $\omega'$, so that $C_{i+1}(\omega')\ge C_{i+1}(\omega)$, or it collides with a TT job $k$ and then starts not before $C_k\ge e_{i+1}(\omega')\ge e_{i+1}(\omega)$, so that again, $C_{i+1}(\omega')\ge C_{i+1}(\omega)$
 We can then use the recurrence assumption to conclude.
\end{proof}

We now prove that there is a unique worst case scenario for rigid policies.
\begin{lem}
    Consider an instance of $\ettt$ with rigid policy and a fixed schedule of TT jobs. Let $\overline{\omega}$ be the scenario where processing time and release time of any job $i$ are  $\overline{p_i},\overline{r_i}$. Then for any other scenario $\omega$, $C_i(\omega)\le C_i(\bar{\omega}) $, in $\mathrm{CV}\text{-}R$ and $\mathrm{NCV}\text{-}R$ variants.
    \label{lem:rigid_opt}
\end{lem}
\begin{proof}
    First consider two scenarios $\omega,\omega'$ which differ only for one ET job $i$ for which $p_i^{\omega'}=p_i^{\omega}+1$ (the release times are identical).  The  schedules for the two scenarios coincide for all ET jobs $j<i$. Then in scenario $\omega'$ $i$ starts not earlier than in scenario $\omega$, so that $C_i(\omega)\le C_i(\omega')$. By Lemma~\ref{lem:suffix} we conclude that for all $j$, $C_j(\omega)\le C_j(\omega')$.

    Then we can consider two scenarios which differ only for a job $i$ for which $r_i^{\omega'}=r_i^{\omega}+1$. Similarly, the two associated schedules coincide for all ET jobs $j<i$. As $\max(r_i^{\omega'},C_{i-1}(\omega'))\ge  \max(r_i^{\omega},C_{i-1}(\omega))$ we deduce that $C_{i}(\omega')\ge C_{i}(\omega)$, as in the proof of Lemma~\ref{lem:suffix}. By Lemma~\ref{lem:suffix}, this inequality holds for all $j\ge i$.

    Iterating from any scenario $\omega$ to the worst-case scenario $\overline{\omega}$ by increasing step by step the relevant processing times and release times, we get our result.
\end{proof}
Notice that in this worst-case scenario, $\mathrm{CV}\text{-}R$ and $\mathrm{NCV}\text{-}R$ variants of the rigid policy give the same result.
We can now state the proof of Theorem~\ref{thm:fixedTT_rigid}
\begin{proof}[Proof of Theorem~\ref{thm:fixedTT_rigid}]
Consider an instance of $\ettt$ and assume we are given a schedule of the TT jobs.  Then, according to Lemma~\ref{lem:rigid_opt}, if in the worst case scenario with maximum processing times and release times the rigid schedule meets the deadlines, it will meet the deadlines in any other scenario. Building the schedule can be done in linear time $\mathcal{O}(n_{\et}+n_{\tt})$ once the TT jobs are sorted by starting times, which takes $\mathcal{O}(n_{\tt}\log(n_{\tt}))$.
 \end{proof}
 \begin{proof}[Proof of Theorem~\ref{thm:NPrigid}]
Considering an instance of $\ettt$, we use a TT schedule as a certificate.  By  Theorem~\ref{thm:fixedTT_rigid} we can check in polynomial time whether the ET jobs meet their deadlines in all scenarios. This proves the $\NP$ membership of $\ettt_R$. As we get strong $\NP$-hardness if there are no ET jobs, this proves that $\ettt_R$ is strongly $\NP$-complete.
 \end{proof}

\section{$\ettt$ with List Scheduling Policies}
\label{sec:list}
In this section, we show that $\ettt_L$ is $\stwo$-complete, even if either $\underline{p_j} = \overline{p_j}$ or $\underline{r_j} = \overline{r_j}$ for all jobs $j \in \ETs$, i.e. there is either no execution time or no release time jitter.
The hardness results below hold for both $\mathrm{CV}\text{-}L$ and $\mathrm{NCV}\text{-}L$; we present the constructions using the former and explain why they also apply to the latter.
We start by showing that \ettt{} is in $\stwo$ for any polynomial-time computable scheduling policy $\Pi$.

\begin{lem}
    \label{lem:ettt_in_stwo}
    \ettt{} is in $\stwo$.
\end{lem}
\begin{proof}
    We give a polynomial time verifier $V$ s.t.
    \begin{align*}
    \mc I \in \ettt \iff &\exists \text{ a schedule } \sigma_{\tt} \text{ of $\tt$ jobs } \\
    &\forall \text{ scenarios } \omega \text{ of $\et$ jobs} : V(\mc I,\sigma_{\tt},\omega) = 1
    \end{align*}
    By definition of $\stwo$, \ettt{} is in $\stwo$ if and only if such a $V$ exists \citep[cf., e.g.,][Section 17.2]{P94}.
    We define $V$ as follows: first check that $\sigma_{\tt}$ is a feasible non-preemptive schedule of all jobs in $\TTs$; otherwise return $0$.
    For a given $\sigma_{\tt}$, we execute $\Pi$ with respect to $\sigma_{\tt}$ for the $\et$ jobs in $\mc I$ with fixed release and execution times as given by $\omega$.
    If all jobs in $\mc I$ meet their deadlines in the resulting schedule, we set $V(\mc I,\sigma_{\tt},\omega) = 1$, and $0$ otherwise.
    Clearly, this can be done in polynomial time for any polynomial-time computable scheduling policy $\Pi$.

    If $\mc  I \in \ettt$, there exists some schedule $\sigma_{\tt}$ of $\tt$ jobs s.t. all jobs meet their deadlines in the resulting execution in every scenario.
    Thus, $V(\mc I,\sigma_{\tt},\omega) = 1, \forall \omega$ and this $\sigma_{\tt}$.
    If there exists some schedule $\sigma_{\tt}$ of $\tt$ jobs s.t. $V(\mc I,\sigma_{\tt},\omega) = 1, \forall \omega$, then all jobs meet their deadlines in the resulting execution in every scenario (by definition of $V$).
    Thus, $\mc I \in \ettt$.
    In total, this implies $\ettt \in \stwo$.
\end{proof}

We continue with $\stwo$-hardness of $\ettt_L$ under both restrictions to either $\underline{p_j} = \overline{p_j}$ or $\underline{r_j} = \overline{r_j}$ by considering the two cases separately.
This then implies $\stwo$-completeness of $\ettt$ under either restriction as well, as membership in $\stwo$ is guaranteed by \autoref{lem:ettt_in_stwo}.
We aim to show hardness via reduction from the problem \bss{}, which is defined as follows.

\begin{definition}[\textsc{Bilevel Subset Sum} (\bss{}); \cite{EGORV21}, Definition A.2]
An instance of \bss{} is given by a positive integer $T$ and two multisets of positive integers $A$ and $B$.
It is a YES-instance if there exists a sub-multiset $A' \subseteq A$ such that for all sub-multisets $B' \subseteq B$ it holds that $\sum_{a \in A'} a + \sum_{b \in B'} b \neq T$, and a NO-instance otherwise.
\end{definition}

\bss{} is known to be $\stwo$-complete~\citep{BKLPR02}.
For the two multisets $A$ and $B$, we assume that their elements are distinctly labeled (even if their values coincide).
$A \cupdot B$ denotes their disjoint union, and $A' \subseteq A$ denotes a sub-multiset.
For purpose of readability, we may refer to their elements by their numeric value.
Wlog., we restrict the problem to non-trivial instances where $\sum_{a \in A} a + \sum_{b \in B} b > T$, $\sum_{a \in A} a \leq T$, $A \neq \emptyset$ and $B \neq \emptyset$.
Both reductions follow the same basic idea: the existential choice of $A'$ is made by the $\tt$ schedule $\sigma_{\tt}$, and the universal choice of $B'$ by the scenario, i.e., by the jitter of the $\et$ jobs. The selected elements $i$ then contribute jobs of processing time $i$ to one region of the schedule, either directly (\autoref{sec:reduction_release_jitter}) or by deferring $\et$ jobs that represent them (\autoref{sec:reduction_processing_jitter}), and two jobs $u$ and $c$ detect whether this region has length exactly $T$, in which case $c$ misses its deadline.

\subsection{$\stwo$-completeness of $\ettt_L$ with release-time jitter only}
\label{sec:reduction_release_jitter}
Let $\mc I$ be an arbitrary non-trivial instance of \bss{}.
We construct an instance $\mc I'$ of $\ettt_L$ where $\mc I' = f(\mc I)$ for a polynomial-time computable function $f$.
For each $i\in A$, the $\tt$ job $a_i$ has processing time $i$, and scheduling it at the start of $\sigma_{\tt}$ corresponds to $i\in A'$. For each $i\in B$, the $\et$ job $b_i$ has processing time $i$ and a release time in $[0,T+1]$, and releasing it early enough that it is scheduled together with all other $A'$ and $B'$ jobs in one \enquote{block} corresponds to $i\in B'$. The jobs $u$ and $c$ are chosen such that $c$ misses its deadline if and only if this block ends exactly at time $T$.
We define the instance $\mc I'$ from $\mc I$ by setting $\tt$ and $\et$ as described in \autoref{tab:reduction_ettt_p}, and using $L=\mathrm{CV}\text{-}L_{\mathrm{EDF}}$ as the list scheduling policy.
\begin{table}[ht!]
    \centering
    \small\setlength{\tabcolsep}{4pt}\ADLinactivate%
    \begin{subtable}[t]{0.42\textwidth}
        \centering
        \begin{tabular}{c|c|c|c}
            $j \in \TTs$ & $p_j$ & $r_j$ & $d_j$\\
            \hline
            $a_i$ & $i$ & $0$ & $M$\\
            $z$ & $1$ & $M-1$ & $M$
        \end{tabular}
        \caption{$\tt$ jobs, $i\in A$.}
        \label{tab:reduction_ettt_p_tt}
    \end{subtable}\hfill
    \begin{subtable}[t]{0.56\textwidth}
        \centering
        \begin{tabular}{c|c|c|c}
            $j \in \ETs$ & $[\underline{p_j},\overline{p_j}]$ & $[\underline{r_j},\overline{r_j}]$ & $d_j$\\
            \hline
            $b_i$ & $i$ & $[0,T + 1]$ & $M-1$\\
            $u$ & $M'$ & $0$ & $M$\\
            $c$ & $1$ & $T + 1$ & $T + M'$
        \end{tabular}
        \caption{$\et$ jobs, $i\in B$.}
        \label{tab:reduction_ettt_p_et}
    \end{subtable}
    \caption{Reduction parameters for transforming instances of $\bss$ to instances of $\ettt_L$ with $\underline{p_j} = \overline{p_j}$ for all $j \in \ETs$.}
    \label{tab:reduction_ettt_p}
\end{table}

Let $\mc J \defeq \ETs \cup \TTs = \{a_i:i\in A\}\cup\{b_i:i\in B\}\cup\{z,u,c\}$ be all the jobs in $\mc I'$, $M \defeq \sum_{j \in \mc J} p_j$, and $M' \defeq \max(T, \max_{b \in B} b) + 1$.
By definition of $\mc I'$ and the fact that
\[
d_c=T+M'<M-1=d_{b_i}<M=d_u,\quad(i\in B)
\]

for $\sum_{a \in A} a + \sum_{b \in B} b > T$, the (fixed) priorities of the $\et$ jobs \wrt{} $L$ are as follows: $\pi_c < \pi_{b_i} < \pi_u$ for every $i\in B$. All our arguments necessary for the reduction use only this priority order; hence, the reduction, and with it $\stwo$-hardness, applies to every list policy that is able to order the $\et$ jobs of $\mc I'$ in this way (not only to $L_{\mathrm{EDF}}$).
Ties are broken arbitrarily but deterministically.
Clearly, $\underline{p_j} = \overline{p_j}$ for all jobs $j \in \ETs$.
Since all processing times are fixed, $\mathrm{CV}\text{-}L_{\mathrm{EDF}}$ and $\mathrm{NCV}\text{-}L_{\mathrm{EDF}}$ produce identical executions for every $\tt$ schedule and scenario.
All parameters have encoding size polynomial in $\mc I$, and all transformation steps can be computed in time polynomial in the encoding size of $\mc I$ as well.

\begin{figure}[htbp]
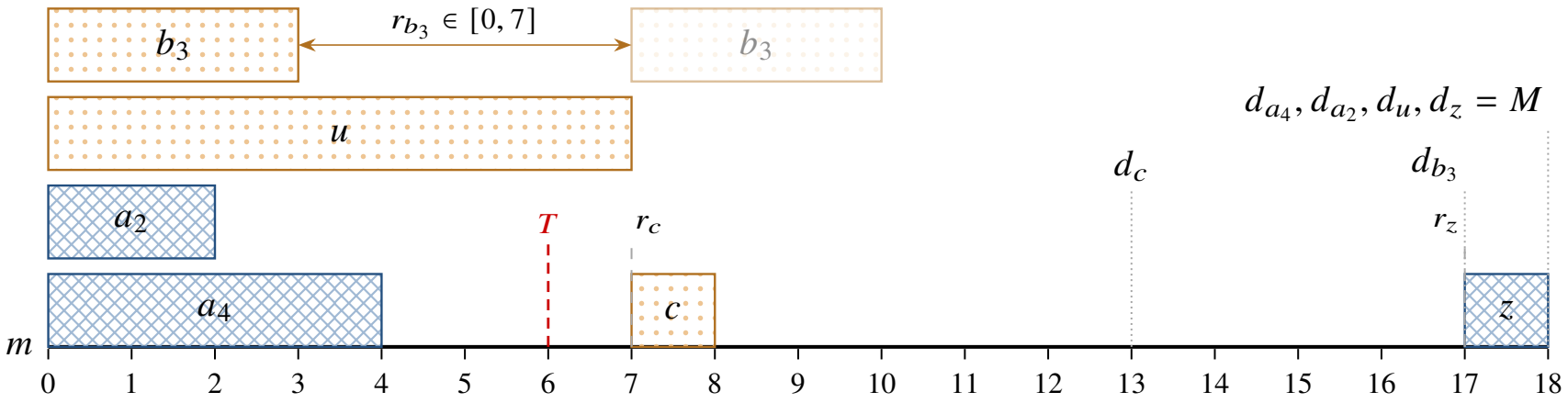

  \begingroup
\newcommand{\FPRelease}[3][south]{%
  \draw[dashed,gray!70,line width=0.5pt] (#2,0)--(#2,1.02);
  \node[font=\scriptsize,anchor=#1,inner sep=1pt] at (#2,1.05) {#3};}
\newcommand{\FPMark}[4][south]{%
  \draw[densely dashed,#4,line width=0.7pt] (#2,0)--(#2,1.40);
  \node[font=\small,text=#4,anchor=#1,inner sep=1pt] at (#2,1.43) {#3};}
\newcommand{\FPDeadline}[3][south]{%
  \draw[densely dotted,gray!70,line width=0.5pt] (#2,0)--(#2,1.40);
  \node[font=\small,anchor=#1,inner sep=1pt] at (#2,1.43) {#3};}
\newcommand{\FPFinish}[3][north]{%
  \draw[gray!70,line width=0.5pt] (#2,-0.32)--(#2,-0.61);
  \node[font=\scriptsize,anchor=#1,inner sep=1pt] at (#2,-0.65) {#3};}
\newcommand{\FPNoThreshold}[1]{%
  \draw[red!80!black,dashed,line width=0.9pt] (#1,0)--(#1,1.40);
  \node[font=\small,text=red!80!black,anchor=south,inner sep=1pt] at (#1,1.43) {$T$};}
\newcommand{\FPNoDeadline}[2]{%
  \draw[dashed,#2,line width=0.8pt] (#1,0)--(#1,1.40);
  \node[font=\small,text=#2,anchor=south,inner sep=1pt] at (#1,1.43) {$d_c=#1$};}
\newcommand{\FPIdle}[2]{%
  \fill[red!10] (#1,0) rectangle (#2,0.7);
  \draw[red!65!black,dashed,line width=0.6pt] (#1,0) rectangle (#2,0.7);
  \node[font=\scriptsize,text=red!80!black,rotate=90] at ({(#1+#2)/2},0.35) {idle};}

\renewcommand{\FPMark}[5][south]{%
  \draw[densely dotted,#4,line width=0.5pt] (#2,0)--(#2,#5);
  \node[font=\small,anchor=#1,inner sep=1pt] at (#2,#5+0.03) {#3};}
\centering
\scalebox{\ETTTscale}{%
  \begin{etttschedule}{18}

    \TTjob{0}{4}{$a_4$}
    \begin{scope}[yshift=0.85cm]\TTjob{0}{2}{$a_2$}\end{scope}
    \begin{scope}[yshift=1.70cm]\ETjob{0}{7}{$u$}\end{scope}
    \begin{scope}[yshift=2.55cm]
      \ETjob{0}{3}{$b_3$}
      \begin{scope}[opacity=0.45]\ETjob{7}{3}{$b_3$}\end{scope}
      \draw[<->,>=Stealth,ETorange!80!black] (3,0.35)--(7,0.35);
      \node[font=\scriptsize,anchor=south,inner sep=1.5pt] at (5,0.35) {$r_{b_3}\in[0,7]$};
    \end{scope}
    \ETjob{7}{1}{$c$}
    \TTjob{17}{1}{$z$}
    \FPRelease[south west]{7}{$r_c$}
    \FPRelease[south east]{17}{$r_z$}
    \draw[densely dashed,red!80!black,line width=0.7pt] (6,0)--(6,1.02);
    \node[font=\scriptsize,text=red!80!black,anchor=south,inner sep=1pt] at (6,1.05) {$T$};
    \FPMark{13}{$d_c$}{gray!70}{1.52}
    \FPMark[south east]{17}{$d_{b_3}$}{gray!70}{1.52}
    \FPMark[south east]{18}{$d_{a_4},d_{a_2},d_u,d_z=M$}{gray!70}{2.10}

  \end{etttschedule}%
}\par
\endgroup

  \caption{The $\ettt_L$ instance $\mc I'$ resulting from the $\bss$ instance $\mc I$. The figure does not represent a feasible schedule, but instead represents all jobs at their release times, with the job's processing times and deadlines. Jobs with release time jitter ($b_3$) are represented by being pictured at their earliest and latest possible release time.}
  \label{fig:ettt-fixed-p-instance}
\end{figure}

To give an example, let $\mc I$ be a $\bss$ instance with $A=\{4,2\}$, $B=\{3\}$, and $T=6$.
Note that $\mc I$ is a YES-instance with solution $A'=\{4\}$.
We picture the resulting $\ettt_L$ instance $\mc I' = f(\mc I)$ in \autoref{fig:ettt-fixed-p-instance}; here, $M'=7$ and $M=18$.

The question for $\mc I'$ now is:
$\exists$ a schedule $\sigma_{\tt}$ for jobs $\{a_i:i\in A\}\cup\{z\}$, s.t. $\forall \omega\in\Omega(\mc I')$, all jobs $\mc J$ meet their deadlines?

Note that total sum of processing times in $\mc I'$ is $\sum_{j \in \mc J} p_j = M$ by definition.
If the machine would idle at any time $t' \in [0,M]$ in a schedule, then some job $j \in \mc J$ must finish at some time $\geq M+1$.
Since the deadline of all jobs is $\leq M$, this would cause a deadline miss for $j$.
We are thus able to make the following observation.
\begin{obs}
\label{obs:ettt_red_no_idle_gap}
    Any schedule $\sigma_{\tt}$ of $\tt$ jobs, for which there exists a scenario $\omega$ such that the machine idles for at least $1$ time unit in $[0,M]$ in the resulting schedule, is not a feasible solution for $\mc I'$.
\end{obs}
Furthermore, note that in any feasible schedule $\sigma_{\tt}$ of $\tt$ jobs, job $z$ is always scheduled in $[M-1,M]$.
Thus, in the following we will always assume this to be the case, i.e. when defining a $\sigma_{\tt}$ for the $\tt$ jobs, we only define placement of jobs $a_i$, $i\in A$, with the placement of $z$ in $[M-1,M]$ being implied.

Note that the only jobs with release jitter are the jobs $b_i$, $i\in B$.
For any $B' \subseteq B$, we denote by $\omega(B')$ the scenario where all jobs $b_i$ with $i\in B'$ are released at $0$, and all jobs $b_i$ with $i\in B\setminus B'$ are released at $T + 1$, i.e.
\begin{equation}\label{eq:scenario_release}
\omega(B')\in\Omega(\mc I') \text{ with } r_{b_i}^{\omega(B')}=0\ \forall i\in B' \text{ and } r_{b_i}^{\omega(B')}=T+1\ \forall i\in B\setminus B'\enspace .
\end{equation}
A job $b_i$ released at $0$ can join the block of $\tt$ jobs $a_i$, $i\in A'$, at the start of the schedule, whereas a job released at $T+1$ cannot; in this way, the scenarios $\omega(B')$ simulate every possible choice of $B'\subseteq B$.
These scenarios form only a subset of $\Omega(\mc I')$, since each $b_i$ may be released at any time in $[0,T+1]$.

\noindent We now are ready to show
$$\mc I \in \bss \iff \mc I' \in \ettt_L \enspace .$$
We do this by showing each direction separately.

\begin{lem}
    \label{lem:ettt_stwo_hard_fixed_p_rightarrow}
    $\mc I \in \bss \implies \mc I' \in \ettt_L.$
\end{lem}
\begin{proof}
    By assumption, there exists a sub-multiset $A' \subseteq A$ s.t. $\forall B' \subseteq B, \sum_{a \in A'} a + \sum_{b \in B'} b \neq T$.
    We define a schedule $\sigma_{\tt}$ for jobs $a_i$, $i\in A$, of $\mc I'$, where the jobs $a_i$ with $i\in A'$ are scheduled from $0$ to $\sum_{a \in A'} a$, and the jobs $a_i$ with $i\in A\setminus A'$ from $M - 1 - \sum_{a \in A \setminus A'} a$ to $M - 1$.
We give an example of such a $\sigma_{\tt}$ in \autoref{fig:ettt-fixed-p-witness}.
\begin{figure}[htbp]
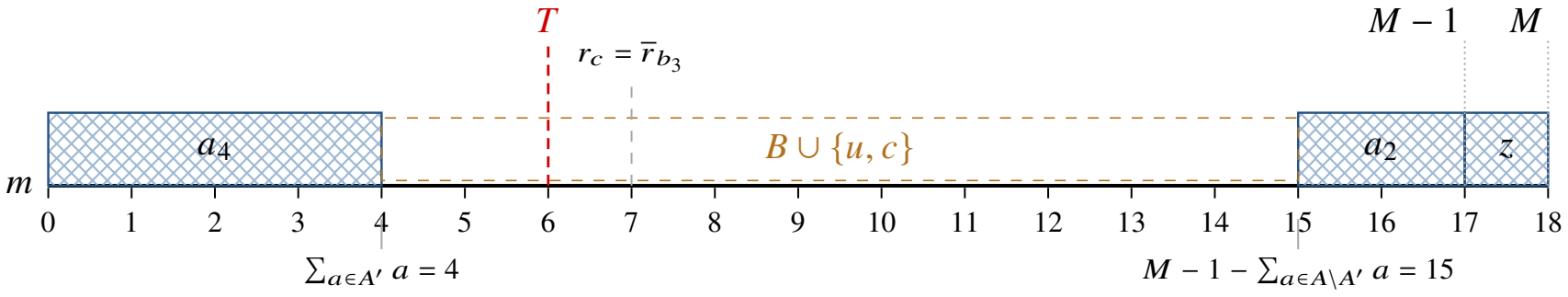

  \begingroup
\newcommand{\FPRelease}[3][south]{%
  \draw[dashed,gray!70,line width=0.5pt] (#2,0)--(#2,1.02);
  \node[font=\scriptsize,anchor=#1,inner sep=1pt] at (#2,1.05) {#3};}
\newcommand{\FPMark}[4][south]{%
  \draw[densely dashed,#4,line width=0.7pt] (#2,0)--(#2,1.40);
  \node[font=\small,text=#4,anchor=#1,inner sep=1pt] at (#2,1.43) {#3};}
\newcommand{\FPDeadline}[3][south]{%
  \draw[densely dotted,gray!70,line width=0.5pt] (#2,0)--(#2,1.40);
  \node[font=\small,anchor=#1,inner sep=1pt] at (#2,1.43) {#3};}
\newcommand{\FPFinish}[3][north]{%
  \draw[gray!70,line width=0.5pt] (#2,-0.32)--(#2,-0.61);
  \node[font=\scriptsize,anchor=#1,inner sep=1pt] at (#2,-0.65) {#3};}
\newcommand{\FPNoThreshold}[1]{%
  \draw[red!80!black,dashed,line width=0.9pt] (#1,0)--(#1,1.40);
  \node[font=\small,text=red!80!black,anchor=south,inner sep=1pt] at (#1,1.43) {$T$};}
\newcommand{\FPNoDeadline}[2]{%
  \draw[dashed,#2,line width=0.8pt] (#1,0)--(#1,1.40);
  \node[font=\small,text=#2,anchor=south,inner sep=1pt] at (#1,1.43) {$d_c=#1$};}
\newcommand{\FPIdle}[2]{%
  \fill[red!10] (#1,0) rectangle (#2,0.7);
  \draw[red!65!black,dashed,line width=0.6pt] (#1,0) rectangle (#2,0.7);
  \node[font=\scriptsize,text=red!80!black,rotate=90] at ({(#1+#2)/2},0.35) {idle};}

\centering
\scalebox{\ETTTscale}{%
  \begin{etttschedule}{18}

    \TTjob{0}{4}{$a_4$}\TTjob{15}{2}{$a_2$}\TTjob{17}{1}{$z$}
    \draw[ETorange!80!black,dashed] (4,0.05) rectangle (15,0.65);
    \node[font=\small,text=ETorange!80!black] at (9.5,0.35) {$B\cup\{u,c\}$};
    \FPMark{6}{$T$}{red!80!black}
    \FPRelease{7}{$r_c=\overline r_{b_3}$}
    \FPDeadline[south east]{17}{$M-1$}
    \FPDeadline[south east]{18}{$M$}
    \FPFinish{4}{$\sum_{a\in A'}a=4$}
    \FPFinish{15}{$M-1-\sum_{a\in A\setminus A'}a=15$}

  \end{etttschedule}%
}\par
\endgroup

  \caption{A $\tt$ schedule $\sigma_{\tt}$ for the $\bss$ instance $A=\{4,2\}$, $B=\{3\}$, $T=6$, with $A'=\{4\}$.
  The $\et$ jobs will be scheduled by $L$ in $[4,15]$ according to their availability and priority.}
  \label{fig:ettt-fixed-p-witness}
\end{figure}

    We show that $\sigma_{\tt}$ is a witness for $\mc I'$, i.e. for this schedule, all jobs $\mc J$ meet their deadlines in all scenarios, and thus $\mc I' \in \ettt_L$.
    Intuitively, $\sigma_{\tt}$ fixes the choice of $A'$, and the scenario determines which jobs $b_i$ join the block starting at $\sum_{a\in A'}a$. Together, the processing times of the jobs in this block never add up to exactly $T$, so the block never ends exactly at $T$. Note that we cannot restrict ourselves to the scenarios $\omega(B')$ here, as $\sigma_{\tt}$ has to be feasible for every release time in $[0,T+1]$; the set $B'$ below is therefore defined by the scenario.
    For any scenario $\omega$, let $t'$ be the first point in time where the jobs $b_i$ with indices in some sub-multiset $B'\subseteq B$ have been released and scheduled without any idle time in $[\sum_{a \in A'} a, t']$, i.e. $t' = \sum_{a \in A'} a + \sum_{b \in B'} b$, but in $[t',t' + 1]$, no job $b_i$ with $i\in B\setminus B'$ is scheduled.
    Note that $B' = \emptyset$ is possible.

    Such a $t'$ can occur either because (i) there is no job $b_i$ with $i\in B\setminus B'$ available at $t'$, (ii) some other $\et$ job is available at $t'$ and has higher priority \wrt{} $L$ than all jobs $b_i$ with $i\in B\setminus B'$ available at $t'$, or (iii) scheduling any such $b_i$ would cause a collision with a job scheduled by $\sigma_{\tt}$.
    However, regarding (iii), if all $\et$ jobs are scheduled without the machine idling in $[\sum_{a \in A'}a, M - 1 - \sum_{a \in A \setminus A'} a]$ (which we will show to be the case), no collision between $\et$ jobs and jobs scheduled by $\sigma_{\tt}$ can occur by definition of $M$ and $\sigma_{\tt}$.
    By assumption ($\forall B' \subseteq B, \sum_{a \in A'} a + \sum_{b \in B'} b \neq T$), either $t' < T$ or $t' > T$.
    We make a distinction on these two cases.

    \begin{compactcasesenv}
    \case[$t' < T$] \label{case:t'_lesser_t}
    We give an example for this case in \autoref{fig:ettt-fixed-p-yes-smaller}.
\begin{figure}[htbp]
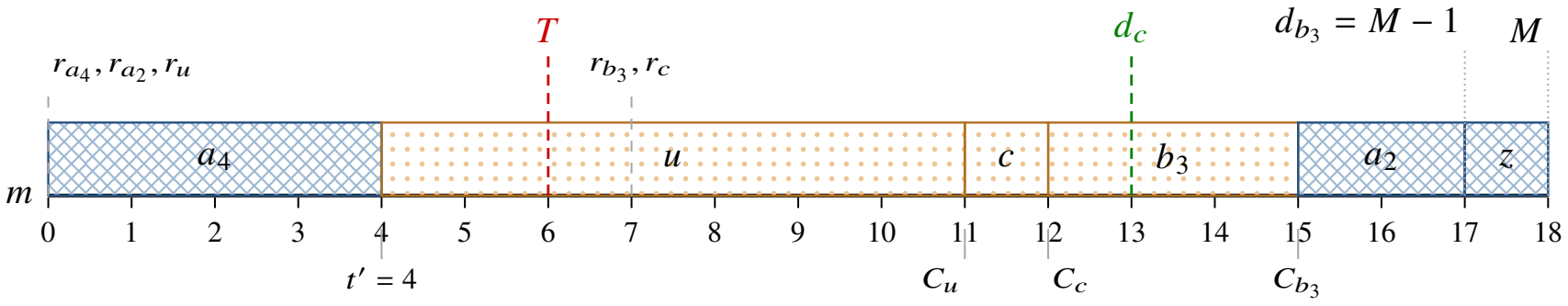

  \begingroup
\newcommand{\FPRelease}[3][south]{%
  \draw[dashed,gray!70,line width=0.5pt] (#2,0)--(#2,1.02);
  \node[font=\scriptsize,anchor=#1,inner sep=1pt] at (#2,1.05) {#3};}
\newcommand{\FPMark}[4][south]{%
  \draw[densely dashed,#4,line width=0.7pt] (#2,0)--(#2,1.40);
  \node[font=\small,text=#4,anchor=#1,inner sep=1pt] at (#2,1.43) {#3};}
\newcommand{\FPDeadline}[3][south]{%
  \draw[densely dotted,gray!70,line width=0.5pt] (#2,0)--(#2,1.40);
  \node[font=\small,anchor=#1,inner sep=1pt] at (#2,1.43) {#3};}
\newcommand{\FPFinish}[3][north]{%
  \draw[gray!70,line width=0.5pt] (#2,-0.32)--(#2,-0.61);
  \node[font=\scriptsize,anchor=#1,inner sep=1pt] at (#2,-0.65) {#3};}
\newcommand{\FPNoThreshold}[1]{%
  \draw[red!80!black,dashed,line width=0.9pt] (#1,0)--(#1,1.40);
  \node[font=\small,text=red!80!black,anchor=south,inner sep=1pt] at (#1,1.43) {$T$};}
\newcommand{\FPNoDeadline}[2]{%
  \draw[dashed,#2,line width=0.8pt] (#1,0)--(#1,1.40);
  \node[font=\small,text=#2,anchor=south,inner sep=1pt] at (#1,1.43) {$d_c=#1$};}
\newcommand{\FPIdle}[2]{%
  \fill[red!10] (#1,0) rectangle (#2,0.7);
  \draw[red!65!black,dashed,line width=0.6pt] (#1,0) rectangle (#2,0.7);
  \node[font=\scriptsize,text=red!80!black,rotate=90] at ({(#1+#2)/2},0.35) {idle};}

\centering
\scalebox{\ETTTscale}{%
  \begin{etttschedule}{18}

    \TTjob{0}{4}{$a_4$}\ETjob{4}{7}{$u$}\ETjob{11}{1}{$c$}
    \ETjob{12}{3}{$b_3$}\TTjob{15}{2}{$a_2$}\TTjob{17}{1}{$z$}
    \FPRelease[south west]{0}{$r_{a_4},r_{a_2},r_u$}
    \FPRelease{7}{$r_{b_3},r_c$}
    \FPMark{6}{$T$}{red!80!black}\FPMark{13}{$d_c$}{green!50!black}
    \FPDeadline[south east]{17}{$d_{b_3}=M-1$}
    \FPDeadline[south east]{18}{$M$}
    \FPFinish{4}{$t'=4$}\FPFinish[north east]{11}{$C_u$}
    \FPFinish[north west]{12}{$C_c$}\FPFinish{15}{$C_{b_3}$}

  \end{etttschedule}%
}\par
\endgroup

  \caption{Case $t'<T$ for the $\bss$ instance $A=\{4,2\}$, $B=\{3\}$, $T=6$, with $A'=\{4\}$, in every scenario with $r_{b_3}\in[5,7]$, e.g., $\omega(\emptyset)$.
  At $t'=4$, no job $b_i$ is available, so $u$ executes at $t'$, followed by $c$.
  All deadlines are met, with $C_c=12<d_c=13$.}
  \label{fig:ettt-fixed-p-yes-smaller}
\end{figure}

    Since all jobs $b_i$, $i\in B$, have higher priority than $u$ \wrt{} $L$, at time $t'$, $u$ is released but has not yet been scheduled.
    In this case, it is the only job available at $t'$: as $c$ is not yet released and $u$ has lower priority than all jobs $b_i$, only reason (i) is possible here, i.e. no job $b_i$ with $i\in B\setminus B'$ has been released yet.
    Thus, $u$ is scheduled next by $L$, finishing at $t' + M' \in [M',T-1+M']$, as $t' \leq T-1$ by integrality.
	Since $M' \geq T+1$, at any time in this range, all remaining $\et$ jobs are available.
	As $c$ has the highest priority of all $\et$ jobs, it is scheduled directly after $u$, finishing latest at $T-1+M'+1 = d_c$, meeting its deadline.

	Afterwards, all jobs $b_i$ with $i\in B\setminus B'$ are scheduled by $L$ in arbitrary order, with the last of these jobs finishing latest at $t' + M' + 1 + \sum_{b \in B \setminus B'} b \leq M - 1$, implying that all these jobs, and by extension all $\et$ jobs, meet their deadlines when scheduled by $L$ \wrt{} $\sigma_{\tt}$.
	All $\tt$ jobs meet their deadlines by definition of $\sigma_{\tt}$.
    This implies $\mc I' \in \ettt_L$.

    \case[$t' > T$] \label{case:t'_greater_t}
    We give an example for this case in \autoref{fig:ettt-fixed-p-yes-greater}.
\begin{figure}[H]
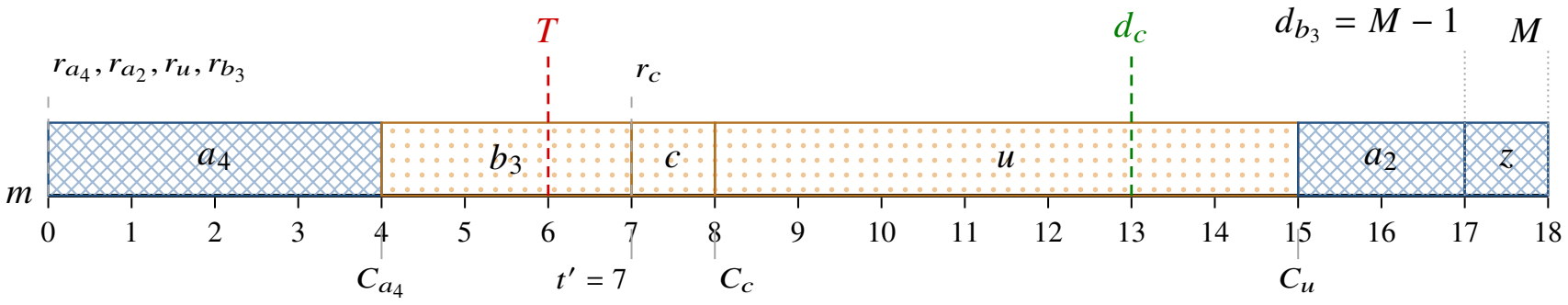

  \begingroup
\newcommand{\FPRelease}[3][south]{%
  \draw[dashed,gray!70,line width=0.5pt] (#2,0)--(#2,1.02);
  \node[font=\scriptsize,anchor=#1,inner sep=1pt] at (#2,1.05) {#3};}
\newcommand{\FPMark}[4][south]{%
  \draw[densely dashed,#4,line width=0.7pt] (#2,0)--(#2,1.40);
  \node[font=\small,text=#4,anchor=#1,inner sep=1pt] at (#2,1.43) {#3};}
\newcommand{\FPDeadline}[3][south]{%
  \draw[densely dotted,gray!70,line width=0.5pt] (#2,0)--(#2,1.40);
  \node[font=\small,anchor=#1,inner sep=1pt] at (#2,1.43) {#3};}
\newcommand{\FPFinish}[3][north]{%
  \draw[gray!70,line width=0.5pt] (#2,-0.32)--(#2,-0.61);
  \node[font=\scriptsize,anchor=#1,inner sep=1pt] at (#2,-0.65) {#3};}
\newcommand{\FPNoThreshold}[1]{%
  \draw[red!80!black,dashed,line width=0.9pt] (#1,0)--(#1,1.40);
  \node[font=\small,text=red!80!black,anchor=south,inner sep=1pt] at (#1,1.43) {$T$};}
\newcommand{\FPNoDeadline}[2]{%
  \draw[dashed,#2,line width=0.8pt] (#1,0)--(#1,1.40);
  \node[font=\small,text=#2,anchor=south,inner sep=1pt] at (#1,1.43) {$d_c=#1$};}
\newcommand{\FPIdle}[2]{%
  \fill[red!10] (#1,0) rectangle (#2,0.7);
  \draw[red!65!black,dashed,line width=0.6pt] (#1,0) rectangle (#2,0.7);
  \node[font=\scriptsize,text=red!80!black,rotate=90] at ({(#1+#2)/2},0.35) {idle};}

\centering
\scalebox{\ETTTscale}{%
  \begin{etttschedule}{18}

    \TTjob{0}{4}{$a_4$}\ETjob{4}{3}{$b_3$}\ETjob{7}{1}{$c$}
    \ETjob{8}{7}{$u$}\TTjob{15}{2}{$a_2$}\TTjob{17}{1}{$z$}
    \FPRelease[south west]{0}{$r_{a_4},r_{a_2},r_u,r_{b_3}$}
    \FPRelease[south west]{7}{$r_c$}
    \FPMark{6}{$T$}{red!80!black}\FPMark{13}{$d_c$}{green!50!black}
    \FPDeadline[south east]{17}{$d_{b_3}=M-1$}
    \FPDeadline[south east]{18}{$M$}
    \FPFinish{4}{$C_{a_4}$}\FPFinish[north east]{7}{$t'=7$}
    \FPFinish[north west]{8}{$C_c$}\FPFinish{15}{$C_u$}

  \end{etttschedule}%
}\par
\endgroup

  \caption{Case $t'>T$ for the $\bss$ instance $A=\{4,2\}$, $B=\{3\}$, $T=6$, with $A'=\{4\}$, in every scenario with $r_{b_3}\in[0,4]$, e.g., $\omega(\{3\})$.
  At $t'=7$, job $c$ is available and executed.
  All deadlines are met, with $C_c=8<d_c=13$.}
  \label{fig:ettt-fixed-p-yes-greater}
\end{figure}

    In this case, since $t' \geq T+1$, all $\et$ jobs have been released.
    Furthermore, $t' \leq T + \max_{b \in B} b$: Since $c$ has highest priority among all $\et$ jobs \wrt{} $L$, the last job $b_i$, $i\in B$, scheduled by $L$ before $c$ has to start latest at $T$, finishing latest at $T + \max_{b \in B} b$.
    Thus, job $c$ is scheduled next by $L$, finishing latest at $T + \max_{b \in B} b + 1 \leq T + M' = d_c$, meeting its deadline.

    The remaining jobs $b_i$ with $i\in B\setminus B'$ are scheduled next by $L$, followed by $u$, all meeting their deadlines by definition of $M$.
	Since the machine never idles in this schedule, no collision with the jobs $a_i$ with $i\in A\setminus A'$ starting at $M - 1 - \sum_{a \in A \setminus A'} a$ occurs either.
    This implies $\mc I' \in \ettt_L$.

    \end{compactcasesenv}
\end{proof}

\begin{lem}
    \label{lem:ettt_stwo_hard_fixed_p_leftarrow_new}
    $\mc I \notin \bss \implies \mc I' \notin \ettt_L.$
\end{lem}
\begin{proof}

Intuitively, every $\sigma_{\tt}$ corresponds to some choice of $A'$, namely the jobs $a_i$ scheduled before $T$. As $\mc I\notin\bss$, there is a $B'$ with $\sum_{a\in A'}a+\sum_{b\in B'}b=T$, and scenario $\omega(B')$ makes the block end exactly at $T$, which forces $u$ to start before $c$ is released.

In the following, for any possible schedule $\sigma_{\tt}$ of $\tt$ jobs for $\mc I'$, let $A'\subseteq A$ be the set of indices $i$ whose $\tt$ jobs $a_i$ start processing at or before $T$ in $\sigma_{\tt}$, i.e.
$$A' = \{i\in A:S^{\sigma_{\tt}}_{a_i}\leq T\}\enspace .$$

It is now left to be proven that, for any possible schedule $\sigma_{\tt}$ of $\tt$ jobs, there always exists a scenario s.t. at least one job misses its deadline.
By definition of $A'$, we know $S^{\sigma_{\tt}}_{a_i} > T$ for all $i\in A\setminus A'$.
Let $B' \subseteq B$ be a sub-multiset s.t. $\sum_{a \in A'} a + \sum_{b \in B'}b = T$, which exists for every $A' \subseteq A$ by the assumption that $\mc I \notin \bss$.
We distinguish whether $\sigma_{\tt}$ forces the machine to idle in one of the scenarios $\omega(\emptyset)$ and $\omega(B')$ (see \eqref{eq:scenario_release}).

\begin{compactcasesenv}
\case[$\sigma_{\tt}$ forces idle time] \label{case:no_sigma_idle}
This will exactly be the case in the following two situations; in both, $\sigma_{\tt}$ is infeasible for $\mc I'$ (see \autoref{obs:ettt_red_no_idle_gap}).

First, if the jobs $a_i$ with $i\in A'$ are not scheduled in $[0,\sum_{a \in A'} a]$, the machine has a gap of at most $T$ time units in $[0,T]$ before the last of these jobs.
In scenario $\omega(\emptyset)$, the only available $\et$ job in $[0,T]$ is $u$, which does not fit into this gap as $p_u = M' > T$, so the machine idles (see \autoref{fig:ettt-fixed-p-gap}).

Second, let the jobs $a_i$ with $i\in A'$ be scheduled without gaps in $[0,\sum_{a \in A'} a]$, and consider scenario $\omega(B')$.
While $u$ is available at time $\sum_{a \in A'} a$, all jobs $b_i$ with $i\in B'$ have higher priority than $u$ \wrt{} $L$, and are thus scheduled by $L$ in exactly $[\sum_{a \in A'} a,T]$.
In scenario $\omega(B')$, all jobs $b_i$ with $i\in B\setminus B'$ are released at $T+1$; job $c$ is released at $T+1$ in every scenario.
This means that at $T$, the only available $\et$ job is $u$.
If $\sigma_{\tt}$ blocks $u$ from starting at $T$, this forces the machine to idle (at least) in $[T,T+1]$.
We visualize this situation in \autoref{fig:ettt-fixed-p-blocked}.
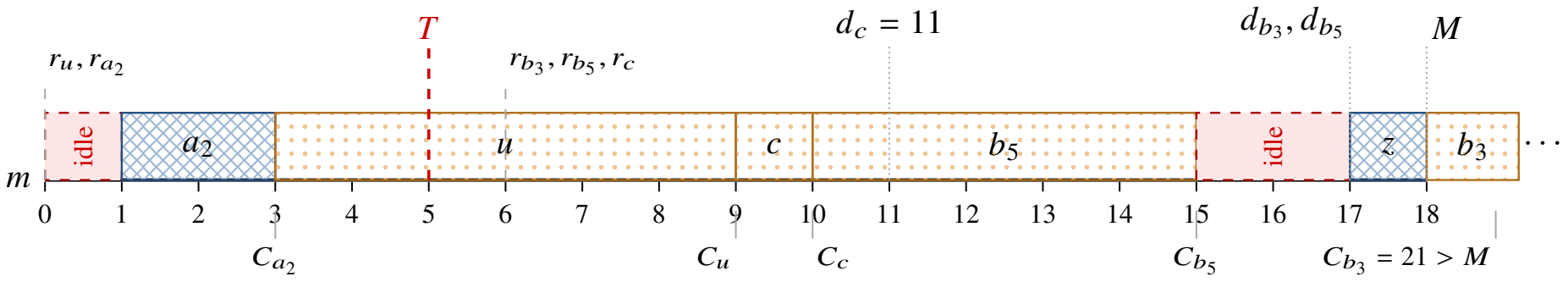
\begin{figure}[htbp]
  \centering
  \begin{subfigure}[t]{\linewidth}
    \centering
    \begingroup
\newcommand{\FPRelease}[3][south]{%
  \draw[dashed,gray!70,line width=0.5pt] (#2,0)--(#2,1.02);
  \node[font=\scriptsize,anchor=#1,inner sep=1pt] at (#2,1.05) {#3};}
\newcommand{\FPMark}[4][south]{%
  \draw[densely dashed,#4,line width=0.7pt] (#2,0)--(#2,1.40);
  \node[font=\small,text=#4,anchor=#1,inner sep=1pt] at (#2,1.43) {#3};}
\newcommand{\FPDeadline}[3][south]{%
  \draw[densely dotted,gray!70,line width=0.5pt] (#2,0)--(#2,1.40);
  \node[font=\small,anchor=#1,inner sep=1pt] at (#2,1.43) {#3};}
\newcommand{\FPFinish}[3][north]{%
  \draw[gray!70,line width=0.5pt] (#2,-0.32)--(#2,-0.61);
  \node[font=\scriptsize,anchor=#1,inner sep=1pt] at (#2,-0.65) {#3};}
\newcommand{\FPNoThreshold}[1]{%
  \draw[red!80!black,dashed,line width=0.9pt] (#1,0)--(#1,1.40);
  \node[font=\small,text=red!80!black,anchor=south,inner sep=1pt] at (#1,1.43) {$T$};}
\newcommand{\FPNoDeadline}[2]{%
  \draw[dashed,#2,line width=0.8pt] (#1,0)--(#1,1.40);
  \node[font=\small,text=#2,anchor=south,inner sep=1pt] at (#1,1.43) {$d_c=#1$};}
\newcommand{\FPIdle}[2]{%
  \fill[red!10] (#1,0) rectangle (#2,0.7);
  \draw[red!65!black,dashed,line width=0.6pt] (#1,0) rectangle (#2,0.7);
  \node[font=\scriptsize,text=red!80!black,rotate=90] at ({(#1+#2)/2},0.35) {idle};}

\centering
\scalebox{\ETTTscale}{%
  \begin{etttschedule}{18}

    \FPIdle{0}{1}\TTjob{1}{2}{$a_2$}\ETjob{3}{6}{$u$}
    \ETjob{9}{1}{$c$}\ETjob{10}{5}{$b_5$}\FPIdle{15}{17}
    \TTjob{17}{1}{$z$}
    \ETjob{18}{1.2}{$b_3$}\node[font=\small] at (19.55,0.35) {$\cdots$};
    \FPRelease[south west]{0}{$r_u,r_{a_2}$}\FPRelease[south west]{6}{$r_{b_3},r_{b_5},r_c$}
    \FPNoThreshold{5}
    \FPDeadline{11}{$d_c=11$}
    \FPDeadline[south east]{17}{$d_{b_3},d_{b_5}$}
    \FPDeadline[south west]{18}{$M$}
    \FPFinish{3}{$C_{a_2}$}\FPFinish[north east]{9}{$C_u$}
    \FPFinish[north west]{10}{$C_c$}\FPFinish{15}{$C_{b_5}$}
    \FPFinish[north east]{18.9}{$C_{b_3}=21>M$}

  \end{etttschedule}%
}\par
\endgroup

    \caption{Gap in $[0,1]$ before $a_2$, scenario $\omega(\emptyset)$: $u$ does not fit, and $b_3$ completes at $21>M$.}
    \label{fig:ettt-fixed-p-gap}
  \end{subfigure}
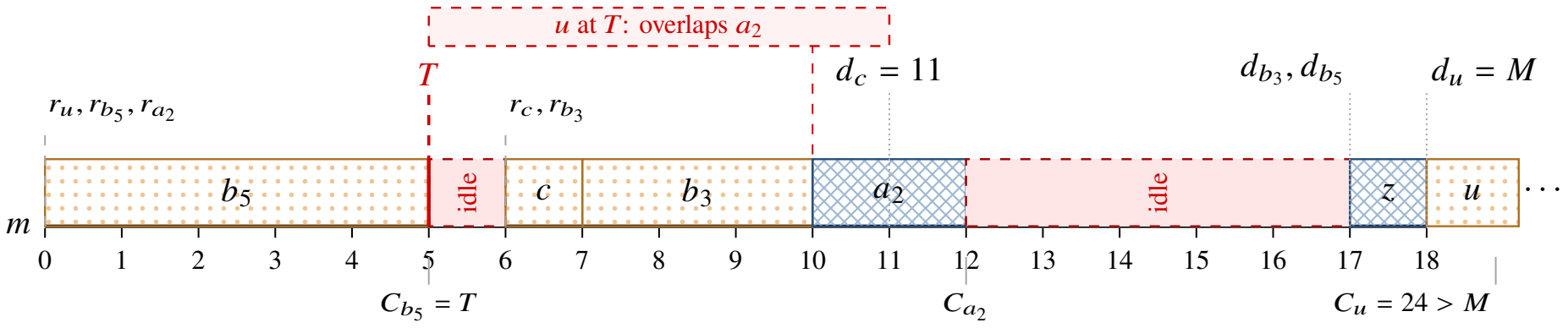
\par
  \smallskip
  \begin{subfigure}[t]{\linewidth}
    \centering
    \begingroup
\newcommand{\FPRelease}[3][south]{%
  \draw[dashed,gray!70,line width=0.5pt] (#2,0)--(#2,1.02);
  \node[font=\scriptsize,anchor=#1,inner sep=1pt] at (#2,1.05) {#3};}
\newcommand{\FPMark}[4][south]{%
  \draw[densely dashed,#4,line width=0.7pt] (#2,0)--(#2,1.40);
  \node[font=\small,text=#4,anchor=#1,inner sep=1pt] at (#2,1.43) {#3};}
\newcommand{\FPDeadline}[3][south]{%
  \draw[densely dotted,gray!70,line width=0.5pt] (#2,0)--(#2,1.40);
  \node[font=\small,anchor=#1,inner sep=1pt] at (#2,1.43) {#3};}
\newcommand{\FPFinish}[3][north]{%
  \draw[gray!70,line width=0.5pt] (#2,-0.32)--(#2,-0.61);
  \node[font=\scriptsize,anchor=#1,inner sep=1pt] at (#2,-0.65) {#3};}
\newcommand{\FPNoThreshold}[1]{%
  \draw[red!80!black,dashed,line width=0.9pt] (#1,0)--(#1,1.40);
  \node[font=\small,text=red!80!black,anchor=south,inner sep=1pt] at (#1,1.43) {$T$};}
\newcommand{\FPNoDeadline}[2]{%
  \draw[dashed,#2,line width=0.8pt] (#1,0)--(#1,1.40);
  \node[font=\small,text=#2,anchor=south,inner sep=1pt] at (#1,1.43) {$d_c=#1$};}
\newcommand{\FPIdle}[2]{%
  \fill[red!10] (#1,0) rectangle (#2,0.7);
  \draw[red!65!black,dashed,line width=0.6pt] (#1,0) rectangle (#2,0.7);
  \node[font=\scriptsize,text=red!80!black,rotate=90] at ({(#1+#2)/2},0.35) {idle};}

\centering
\scalebox{\ETTTscale}{%
  \begin{etttschedule}{18}

    \ETjob{0}{5}{$b_5$}\FPIdle{5}{6}\ETjob{6}{1}{$c$}\ETjob{7}{3}{$b_3$}
    \TTjob{10}{2}{$a_2$}\FPIdle{12}{17}\TTjob{17}{1}{$z$}
    \ETjob{18}{1.2}{$u$}\node[font=\small] at (19.55,0.35) {$\cdots$};
    \FPRelease[south west]{0}{$r_u,r_{b_5},r_{a_2}$}
    \FPRelease[south west]{6}{$r_c,r_{b_3}$}
    \FPNoThreshold{5}
    \draw[red!80!black,line width=1.1pt] (5,0)--(5,0.7);
    \FPDeadline{11}{$d_c=11$}
    \FPDeadline[south east]{17}{$d_{b_3},d_{b_5}$}
    \FPDeadline[south west]{18}{$d_u=M$}
    \draw[red!80!black,dashed,line width=0.6pt,fill=red!5] (5,1.88) rectangle (11,2.28);
    \node[font=\scriptsize,text=red!80!black] at (8,2.08) {$u$ at $T$: overlaps $a_2$};
    \draw[red!80!black,dashed,line width=0.5pt] (10,0.75)--(10,1.88);
    \FPFinish{5}{$C_{b_5}=T$}\FPFinish{12}{$C_{a_2}$}
    \FPFinish[north east]{18.9}{$C_u=24>M$}

  \end{etttschedule}%
}\par
\endgroup

    \caption{$a_2$ at $10$ blocks $u$ at $T$, scenario $\omega(\{5\})$: $u$ completes at $24>M$.}
    \label{fig:ettt-fixed-p-blocked}
  \end{subfigure}
  \caption{Both situations of Case~\ref{case:no_sigma_idle} for the $\bss$ instance $A=\{2\}$, $B=\{3,5\}$, and $T=5$. In both, $\sigma_{\tt}$ forces idle time, so that some job misses its deadline.}
  \label{fig:ettt-fixed-p-idle}
\end{figure}

\case[$\sigma_{\tt}$ forces no idle time] \label{case:no_sigma_no_idle}
Then, the jobs $a_i$ with $i\in A'$ are scheduled without gaps in $[0,\sum_{a \in A'} a]$, and in scenario $\omega(B')$, $u$ is the only available $\et$ job at $T$ (see Case~\ref{case:no_sigma_idle}).
Thus, job $u$ is scheduled next by $L$ in $[T,T+M']$.
Since $c$ has not been scheduled yet, $S_{c} \geq T + M'$ and thus $C_c \geq T + M' + 1 > d_c$, i.e. $c$ will always miss its deadline.
This shows that there does not exist any $\sigma_{\tt}$ s.t. all jobs $\mc J$ meet their deadlines in all scenarios, implying $\mc I' \notin \ettt_L$.
We give an example for this case in \autoref{fig:ettt-fixed-p-no-cases}.

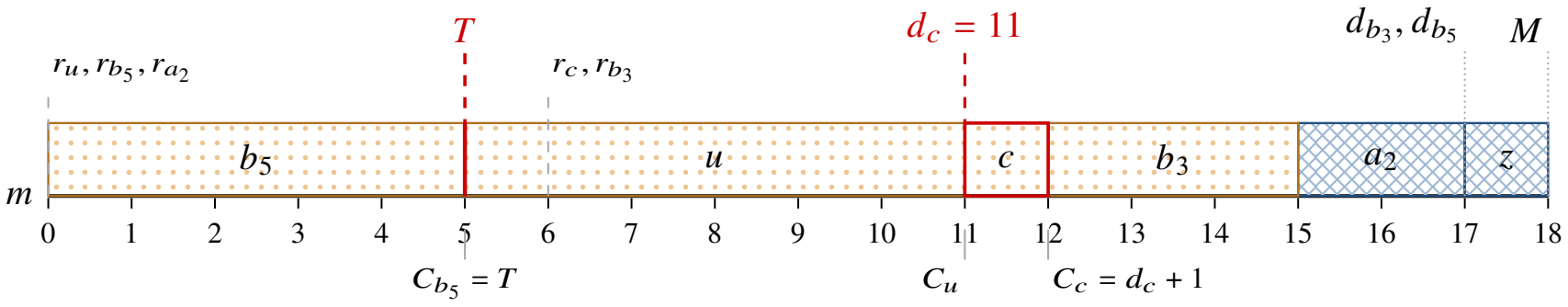
\begin{figure}[htbp]
  \centering
  \begin{subfigure}[t]{\linewidth}
    \centering
    \begingroup
\newcommand{\FPRelease}[3][south]{%
  \draw[dashed,gray!70,line width=0.5pt] (#2,0)--(#2,1.02);
  \node[font=\scriptsize,anchor=#1,inner sep=1pt] at (#2,1.05) {#3};}
\newcommand{\FPMark}[4][south]{%
  \draw[densely dashed,#4,line width=0.7pt] (#2,0)--(#2,1.40);
  \node[font=\small,text=#4,anchor=#1,inner sep=1pt] at (#2,1.43) {#3};}
\newcommand{\FPDeadline}[3][south]{%
  \draw[densely dotted,gray!70,line width=0.5pt] (#2,0)--(#2,1.40);
  \node[font=\small,anchor=#1,inner sep=1pt] at (#2,1.43) {#3};}
\newcommand{\FPFinish}[3][north]{%
  \draw[gray!70,line width=0.5pt] (#2,-0.32)--(#2,-0.61);
  \node[font=\scriptsize,anchor=#1,inner sep=1pt] at (#2,-0.65) {#3};}
\newcommand{\FPNoThreshold}[1]{%
  \draw[red!80!black,dashed,line width=0.9pt] (#1,0)--(#1,1.40);
  \node[font=\small,text=red!80!black,anchor=south,inner sep=1pt] at (#1,1.43) {$T$};}
\newcommand{\FPNoDeadline}[2]{%
  \draw[dashed,#2,line width=0.8pt] (#1,0)--(#1,1.40);
  \node[font=\small,text=#2,anchor=south,inner sep=1pt] at (#1,1.43) {$d_c=#1$};}
\newcommand{\FPIdle}[2]{%
  \fill[red!10] (#1,0) rectangle (#2,0.7);
  \draw[red!65!black,dashed,line width=0.6pt] (#1,0) rectangle (#2,0.7);
  \node[font=\scriptsize,text=red!80!black,rotate=90] at ({(#1+#2)/2},0.35) {idle};}

\centering
\scalebox{\ETTTscale}{%
  \begin{etttschedule}{18}

    \TTjob{15}{2}{$a_2$}\TTjob{17}{1}{$z$}
    \ETjob{0}{5}{$b_5$}\ETjob{5}{6}{$u$}
    \ETjob{11}{1}{$c$}\ETjob{12}{3}{$b_3$}
    \draw[red!80!black,line width=0.9pt] (11,0) rectangle (12,0.7);
    \FPRelease[south west]{0}{$r_u,r_{b_5},r_{a_2}$}
    \FPRelease[south west]{6}{$r_c,r_{b_3}$}
    \FPNoThreshold{5}
    \draw[red!80!black,line width=1.1pt] (5,0)--(5,0.7);\FPNoDeadline{11}{red!80!black}
    \FPDeadline[south east]{17}{$d_{b_3},d_{b_5}$}
    \FPDeadline[south east]{18}{$M$}
    \FPFinish{5}{$C_{b_5}=T$}\FPFinish[north east]{11}{$C_u$}
    \FPFinish[north west]{12}{$C_c=d_c+1$}

  \end{etttschedule}%
}\par
\endgroup

    \caption{$A'=\emptyset$ and scenario $\omega(\{5\})$, i.e., $r_{b_5}=0$ and $r_{b_3}=T+1=6$.}
    \label{fig:ettt-fixed-p-no-empty}
  \end{subfigure}
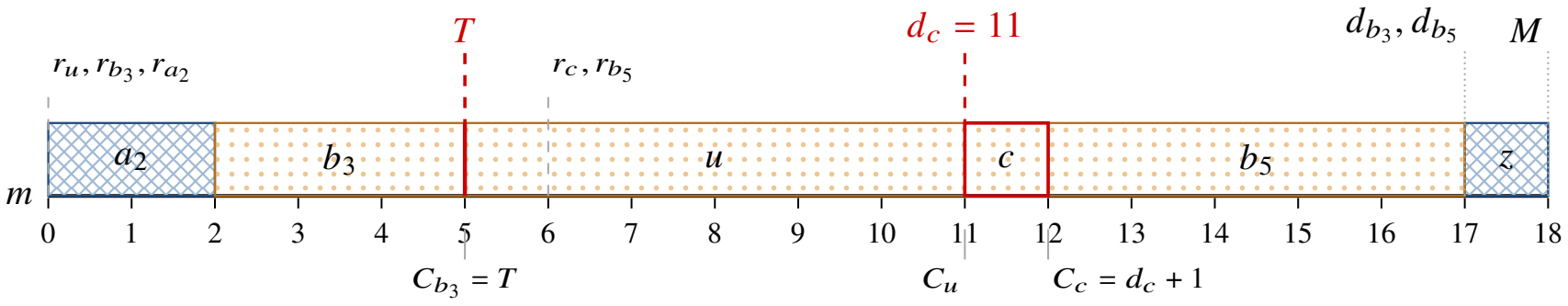
\par
  \medskip
  \begin{subfigure}[t]{\linewidth}
    \centering
    \begingroup
\newcommand{\FPRelease}[3][south]{%
  \draw[dashed,gray!70,line width=0.5pt] (#2,0)--(#2,1.02);
  \node[font=\scriptsize,anchor=#1,inner sep=1pt] at (#2,1.05) {#3};}
\newcommand{\FPMark}[4][south]{%
  \draw[densely dashed,#4,line width=0.7pt] (#2,0)--(#2,1.40);
  \node[font=\small,text=#4,anchor=#1,inner sep=1pt] at (#2,1.43) {#3};}
\newcommand{\FPDeadline}[3][south]{%
  \draw[densely dotted,gray!70,line width=0.5pt] (#2,0)--(#2,1.40);
  \node[font=\small,anchor=#1,inner sep=1pt] at (#2,1.43) {#3};}
\newcommand{\FPFinish}[3][north]{%
  \draw[gray!70,line width=0.5pt] (#2,-0.32)--(#2,-0.61);
  \node[font=\scriptsize,anchor=#1,inner sep=1pt] at (#2,-0.65) {#3};}
\newcommand{\FPNoThreshold}[1]{%
  \draw[red!80!black,dashed,line width=0.9pt] (#1,0)--(#1,1.40);
  \node[font=\small,text=red!80!black,anchor=south,inner sep=1pt] at (#1,1.43) {$T$};}
\newcommand{\FPNoDeadline}[2]{%
  \draw[dashed,#2,line width=0.8pt] (#1,0)--(#1,1.40);
  \node[font=\small,text=#2,anchor=south,inner sep=1pt] at (#1,1.43) {$d_c=#1$};}
\newcommand{\FPIdle}[2]{%
  \fill[red!10] (#1,0) rectangle (#2,0.7);
  \draw[red!65!black,dashed,line width=0.6pt] (#1,0) rectangle (#2,0.7);
  \node[font=\scriptsize,text=red!80!black,rotate=90] at ({(#1+#2)/2},0.35) {idle};}

\centering
\scalebox{\ETTTscale}{%
  \begin{etttschedule}{18}

    \TTjob{0}{2}{$a_2$}\TTjob{17}{1}{$z$}
    \ETjob{2}{3}{$b_3$}\ETjob{5}{6}{$u$}
    \ETjob{11}{1}{$c$}\ETjob{12}{5}{$b_5$}
    \draw[red!80!black,line width=0.9pt] (11,0) rectangle (12,0.7);
    \FPRelease[south west]{0}{$r_u,r_{b_3},r_{a_2}$}
    \FPRelease[south west]{6}{$r_c,r_{b_5}$}
    \FPNoThreshold{5}
    \draw[red!80!black,line width=1.1pt] (5,0)--(5,0.7);\FPNoDeadline{11}{red!80!black}
    \FPDeadline[south east]{17}{$d_{b_3},d_{b_5}$}
    \FPDeadline[south east]{18}{$M$}
    \FPFinish{5}{$C_{b_3}=T$}\FPFinish[north east]{11}{$C_u$}
    \FPFinish[north west]{12}{$C_c=d_c+1$}

  \end{etttschedule}%
}\par
\endgroup

    \caption{$A'=\{2\}$ and every scenario with $r_{b_3}\in[0,2]$ and $r_{b_5}=T+1=6$, e.g., $\omega(\{3\})$.}
    \label{fig:ettt-fixed-p-no-nonempty}
  \end{subfigure}\par
  \caption{All possible $A'$ schedules for the $\bss$ instance $A=\{2\}$, $B=\{3,5\}$, and $T=5$, i.e. $A' = \emptyset$ and $A' = \{2\}$.
  For both $A'$, there exists a scenario $\omega(B')$ s.t. the jobs $a_i$ with $i\in A'$ and $b_i$ with $i\in B'$ finish at exactly $T$.
  This causes $L$ to start $u$ at $T$ (before $c$), implying $C_c=12>d_c=11$ for all possible $A'$.}
  \label{fig:ettt-fixed-p-no-cases}
\end{figure}
\end{compactcasesenv}
\end{proof}

\noindent These statements lead to the following lemma.

\begin{lem}
    \label{lem:ettt_stwo_hard_fixed_p}
    $\ettt_L$ is $\stwo$-hard, even if $\underline{p_j} = \overline{p_j}$ for all jobs $j \in \ETs$.
\end{lem}

\begin{proof}
    As $\mc I' = f(\mc I)$ for any arbitrary non-trivial instance $\mc I$ of \bss{}, and $f$ is a polynomial-time computable function by its definition, the statement holds if
    $$\mc I \in \bss \iff \mc I' \in \ettt_L \enspace ,$$
    which is true by combination of \autoref{lem:ettt_stwo_hard_fixed_p_rightarrow} and \autoref{lem:ettt_stwo_hard_fixed_p_leftarrow_new}.
    Thus, the statement follows.
\end{proof}

\begin{thm}
    \label{thm:ettt_stwo_complete_fixed_p}
    $\ettt_L$ is $\stwo$-complete, even if $\underline{p_j} = \overline{p_j}$ for all jobs $j \in \ETs$.
\end{thm}
\begin{proof}
    A problem is $\stwo$-complete if it is both in $\stwo$ and $\stwo$-hard.
    The statement then follows directly by combination of \autoref{lem:ettt_in_stwo} and \autoref{lem:ettt_stwo_hard_fixed_p}.
\end{proof}

\begin{compactschedulefigures}
\subsection{$\stwo$-completeness of $\ettt_L$ with processing-time jitter only}
\label{sec:reduction_processing_jitter}
Within a fixed scenario $\omega$, we omit the superscript $\omega$ from realized release and processing times.
Let $\mc I$ be an arbitrary non-trivial instance of \bss{}.
We construct an instance $\mc I'$ of $\ettt_L$ where $\mc I' = f(\mc I)$ for a polynomial-time computable function $f$.
If $1 \in A \cupdot B$, we scale all input parameters of $\bss$ by $2$; note that this does not change the feasibility of any solution $A' \subseteq A$ in any way, nor does it make new solutions feasible, but it now holds that $i \geq 2$ for all $i \in A \cupdot B$.
Here, each element $i\in A\cupdot B$ gets its own gadget, a short time window starting at $\Gi$ (defined below) in which the $\et$ job $x_i$ of processing time $i$ is released. For $i\in A$, the position of the $\tt$ job $a_i$ decides whether $x_i$ runs inside its gadget or is pushed back after all gadgets (to time $K$ or later); pushing it back corresponds to $i\in A'$. For $i\in B$, the same effect is caused by the processing time of the $\et$ job $b_i$, which is not chosen but given by the scenario: if $p_{b_i}=2$, then $x_i$ is pushed back, which corresponds to $i\in B'$. As the $\tt$ schedule must work for every scenario, this models the \enquote{for all $B'$} part of \bss{}. The jobs $u$ and $c$ then detect whether the pushed-back jobs fill exactly the interval $[K,K+T]$.

We define the instance $\mc I'$ from $\mc I$ by setting $\tt$ and $\et$ as described in \autoref{tab:reduction_ettt_r}, and using $L=\mathrm{CV}\text{-}L_{\mathrm{EDF}}$ as the list scheduling policy.
We start by sorting the elements $A \cupdot B$ in non-ascending order, breaking ties arbitrarily, in time $\Oh(n \log(n))$.
In the following, we will always assume $A \cupdot B$ to be ordered this way.
We define $a \prec b$ for $a,b \in A \cupdot B$ to denote that $a$ precedes $b$ in the ordered set $A \cupdot B$.
Note that $a \prec b$ implies $a \geq b$.
Let
$$\Gi \defeq \sum_{i' \prec i} (i' + 2) \enspace ,$$
i.e. $P(i)$ is the sum of all predecessors of $i$ in $A \cupdot B$, plus two times their number.
Moreover, let $\rho(i) \defeq \abs{\{i' : i' \prec i\}} + 1$ denote the position of $i$ in this order.
We define $\imin \defeq \max_{\prec}(A \cupdot B)$ and $\imax \defeq \min_{\prec}(A \cupdot B)$, i.e. $\imin$ is the last and smallest, $\imax$ the first and largest element of the ordered $A \cupdot B$.
\begin{table}[ht!]
    \centering
    \small\setlength{\tabcolsep}{4pt}\ADLinactivate%
    \begin{subtable}[t]{0.44\textwidth}
        \centering
        \resizebox{\linewidth}{!}{%
        \begin{tabular}{c|c|c|c}
            $j \in \TTs$ & $p_j$ & $r_j$ & $d_j$\\
            \hline
            $z_i$ & $1$ & $\Gi + i + 1$ & $\Gi + i + 2$\\
            $a_i$ & $1$ & $\Gi$ & $\Gi + 2$
        \end{tabular}}
        \caption{$\tt$ jobs, $i\in A\protect\cupdot B$ for $z_i$ and $i\in A$ for $a_i$.}
        \label{tab:reduction_ettt_r_tt}
    \end{subtable}\hfill
    \begin{subtable}[t]{0.54\textwidth}
        \centering
        \resizebox{\linewidth}{!}{%
        \begin{tabular}{c|c|c|c}
            $j \in \ETs$ & $[\underline{p_j},\overline{p_j}]$ & $[\underline{r_j},\overline{r_j}]$ & $d_j$\\
            \hline
            $b_i$ & $[1,2]$ & $\Gi$ & $\Gi + 2$\\
            $x_i$ & $i$ & $\Gi$ & $M-\rho(i)$\\
            $u$ & $\imax+1$ & $K + T - 1$ & $M$\\
            $c$ & $1$ & $K+T+1$ & $K+T + \imax+1$
        \end{tabular}}
        \caption{$\et$ jobs, $i\in B$ for $b_i$ and $i\in A\protect\cupdot B$ for $x_i$.}
        \label{tab:reduction_ettt_r_et}
    \end{subtable}
    \caption{Reduction parameters for transforming instances of $\bss$ to instances of $\ettt_L$ with $\underline{r_j} = \overline{r_j}$ for all $j \in \ETs$.}
    \label{tab:reduction_ettt_r}
\end{table}
Let $K \defeq P(\imin) + \imin + 2$, i.e. the time when all gadgets finish, and let $M \defeq K + T + \imax + (\sum_{i \in A \cupdot B} i) + 1$.
By definition of $\mc I'$ and the fact that $K + T + \imax + 1 < M - \abs{A \cupdot B}$, the (fixed) priorities of the $\et$ jobs \wrt{} $L$ are as follows: $\pi_{b_{\imax}} < \cdots < \pi_{b_{\imin}} < \pi_c < \pi_{x_{\imin}} < \cdots < \pi_{x_{\imax}} < \pi_u$. All our arguments necessary for the reduction use only this priority order; hence, the reduction, and with it $\stwo$-hardness, applies to every list policy that is able to order the $\et$ jobs of $\mc I'$ in this way (not only to $L_{\mathrm{EDF}}$).
Clearly, $\underline{r_j} = \overline{r_j}$ for all jobs $j \in \ETs$.
All parameters have encoding size polynomial in $\mc I$, and all transformation steps can be computed in time polynomial in the encoding size of $\mc I$ as well.

To give an example, let $\mc I$ be the $\bss$ instance with $A=\{4,2\}$, $B=\{3\}$, and $T=6$, which is a YES-instance with solution $A'=\{4\}$. We picture the resulting $\ettt_L$ instance $\mc I'=f(\mc I)$ in \autoref{fig:ettt-red-fixed-r-example}; here, $K=15$ and $M=35$.
\begin{figure}[htbp]
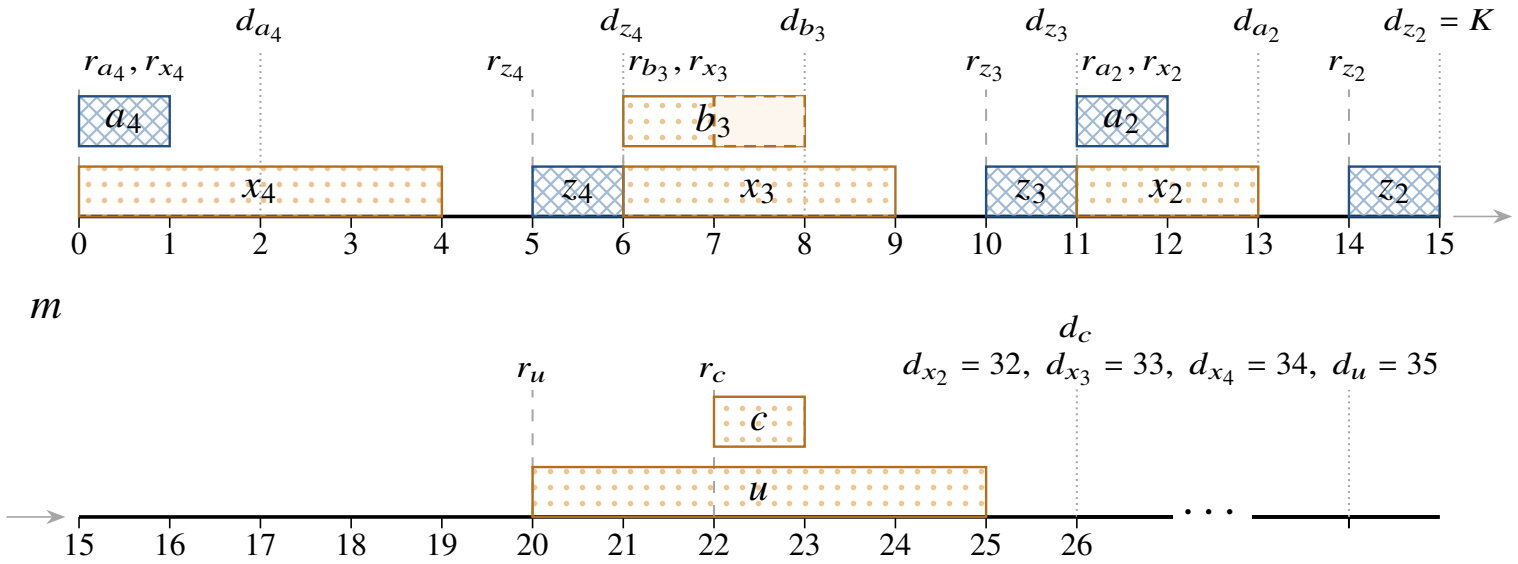

  \begingroup
\centering
\scalebox{\ETTTscale}{%
  \begin{etttschedulewrapped}{26}{15}
    \releaseWrapped[anchor=south west]{0}{$r_{a_4},r_{x_4}$}
    \releaseWrapped[anchor=south east]{5}{$r_{z_4}$}
    \releaseWrapped[anchor=south west]{6}{$r_{b_3},r_{x_3}$}
    \releaseWrapped{10}{$r_{z_3}$}
    \releaseWrapped[anchor=south west]{11}{$r_{a_2},r_{x_2}$}
    \releaseWrapped{14}{$r_{z_2}$}
    \releaseWrapped{20}{$r_{u}$}
    \releaseWrapped{22}{$r_c$}

    \deadlineWrapped{2}{$d_{a_4}$}
    \deadlineWrapped{6}{$d_{z_4}$}
    \deadlineWrapped{8}{$d_{b_3}$}
    \deadlineWrapped[anchor=south east]{11}{$d_{z_3}$}
    \deadlineWrapped{13}{$d_{a_2}$}
    \deadlineWrapped{15}{$d_{z_2}=K$}
    \deadlineWrapped{26}{$d_{c}$}

    \TTjobWrapped{5}{1}{$z_4$}
    \TTjobWrapped{10}{1}{$z_3$}
    \TTjobWrapped{14}{1}{$z_2$}
    \ETjobWrapped{0}{4}{$x_4$}
    \ETjobWrapped{6}{3}{$x_3$}
    \ETjobWrapped{11}{2}{$x_2$}
    \ETjobWrapped{20}{5}{$u$}

    \TTjobRaisedWrapped{0}{1}{$a_4$}
    \TTjobRaisedWrapped{11}{1}{$a_2$}
    \ETjobPuncertainWrapped[\WrappedTopBottom]{6}{1}{2}{$b_3$}
    \ETjobRaisedWrapped{22}{1}{$c$}

    \lateDeadlinesWrapped{$d_{x_2}=32,\ d_{x_3}=33,\ d_{x_4}=34,\ d_u=35$}
  \end{etttschedulewrapped}%
}\par
\endgroup

  \caption{
The $\ettt_L$ instance $\mc I'$ resulting from the $\bss$ instance $\mc I$. The figure represents all jobs at their release times, with their processing times and deadlines, rather than a feasible schedule. Overlapping boxes are separated vertically for readability.
Execution time jitter of jobs ($b_3$) is represented by a dashed box.
Both rows show consecutive portions of the same machine $m$.}
  \label{fig:ettt-red-fixed-r-example}
\end{figure}

The question for $\mc I'$ now is:
$\exists$ a schedule $\sigma_{\tt}$ for the $\tt$ jobs, s.t. $\forall \omega\in\Omega(\mc I')$, all jobs $\ETs \cup \TTs$ meet their deadlines?

We start by making the following observation, which follows directly from the definition of release times, processing times, deadlines and relative priority ordering \wrt{} $L$ of the respective jobs.
\begin{obs}
    \label{obs:ettt_fixed_pos}
    In any feasible schedule $\sigma_{\tt}'$ of $\tt$ jobs, all jobs $z_i, i \in A \cupdot B$ are scheduled in $[\Gi+i+1,\Gi+i+2]$, all $a_i, i \in A$ are scheduled either in $[\Gi,\Gi+1]$ or $[\Gi+1,\Gi+2]$

    For any such $\sigma_{\tt}'$, jobs $b_i, i \in B$ are scheduled in $[\Gi,\Gi+1]$ if $p_{b_i} = 1$, and in $[\Gi,\Gi+2]$ otherwise by $L$.
\end{obs}

The observation holds for both information models: each $b_i$ starts at $P(i)$, and its upper processing-time bound $2$ fits before the next $\tt$ start $P(i)+i+1$, since $i\geq2$. All other $\et$ jobs have fixed processing times. Thus, for every feasible schedule of the $\tt$ jobs and every scenario, both variants produce the same execution, so this reduction also establishes hardness for $\mathrm{NCV}\text{-}L_{\mathrm{EDF}}$.

We give an example of the limited possible positions observed here in \autoref{fig:ettt-fixed-positions-example}.

\begin{figure}[htbp]
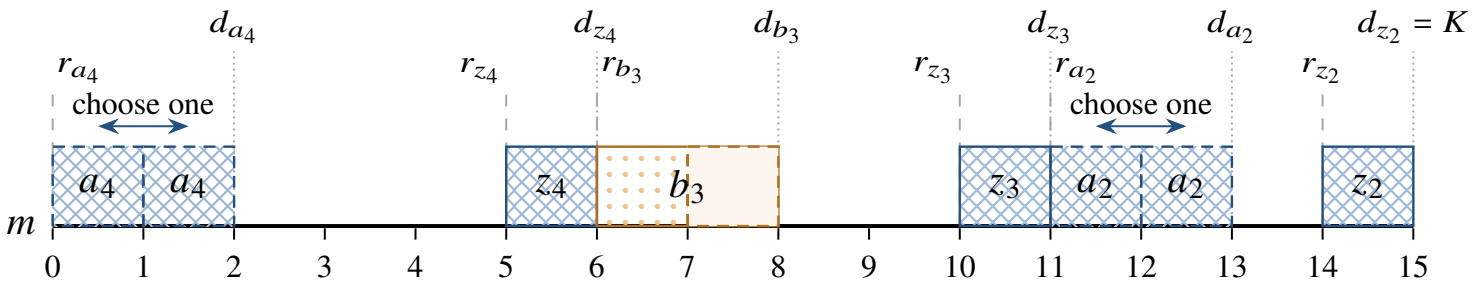

  \begingroup
\newcommand{\FixedPositionReleaseHeight}{1.22}
\newcommand{\FixedPositionDeadlineHeight}{1.57}
\newcommand{\FixedPositionPuncertain}[4]{%
  \draw[draw=ETorange!80!black,fill=ETorange!20,pattern=dots,
    pattern color=ETorange!50,line width=0.6pt]
    (#1,0) rectangle ({#1+#3},0.7);
  \draw[draw=ETorange!80!black,fill=ETorange!8,densely dashed,line width=0.6pt]
    ({#1+#2},0) rectangle ({#1+#3},0.7);
  \draw[densely dashed,ETorange!80!black,line width=0.7pt]
    ({#1+#2},0)--({#1+#2},0.7);
  \node[font=\small] at ({#1+#3/2},0.35) {#4};
}

\newcommand{\FixedPositionChoice}[2]{%
  \begin{scope}[densely dashed]
    \TTjob{#1}{1}{#2}
    \pgfmathsetmacro{\FixedPositionRight}{(#1)+1}%
    \TTjob{\FixedPositionRight}{1}{#2}
  \end{scope}
  \draw[<->,>=Stealth,TTblue!80!black,line width=0.5pt]
    ({(#1)+0.5},0.88)--({(#1)+1.5},0.88);
  \node[font=\scriptsize,anchor=south,inner sep=1pt]
    at ({(#1)+1},0.94) {choose one};
}

\newcommand{\FixedPositionRelease}[3][south]{%
  \draw[dashed,gray!70,line width=0.5pt] (#2,0)--(#2,{\FixedPositionReleaseHeight-0.03});
  \node[font=\scriptsize,anchor=#1,inner sep=1pt]
    at (#2,\FixedPositionReleaseHeight) {#3};
}
\newcommand{\FixedPositionDeadline}[3][south]{%
  \draw[densely dotted,gray!70,line width=0.5pt] (#2,0)--(#2,{\FixedPositionDeadlineHeight-0.03});
  \node[font=\scriptsize,anchor=#1,inner sep=1pt]
    at (#2,\FixedPositionDeadlineHeight) {#3};
}

\centering
\scalebox{\ETTTscale}{%
  \begin{etttschedule}{15}
    \FixedPositionRelease[south west]{0}{$r_{a_4}$}
    \FixedPositionDeadline{2}{$d_{a_4}$}
    \FixedPositionRelease[south east]{5}{$r_{z_4}$}
    \FixedPositionDeadline{6}{$d_{z_4}$}
    \FixedPositionRelease[south west]{6}{$r_{b_3}$}
    \FixedPositionDeadline{8}{$d_{b_3}$}
    \FixedPositionRelease[south east]{10}{$r_{z_3}$}
    \FixedPositionDeadline{11}{$d_{z_3}$}
    \FixedPositionRelease[south west]{11}{$r_{a_2}$}
    \FixedPositionDeadline{13}{$d_{a_2}$}
    \FixedPositionRelease{14}{$r_{z_2}$}
    \FixedPositionDeadline{15}{$d_{z_2}=K$}

    \FixedPositionChoice{0}{$a_4$}   %
    \FixedPositionChoice{11}{$a_2$}  %

    \TTjob{5}{1}{$z_4$}
    \TTjob{10}{1}{$z_3$}
    \TTjob{14}{1}{$z_2$}

    \FixedPositionPuncertain{6}{1}{2}{$b_3$}
  \end{etttschedule}%
}\par
\endgroup

  \caption{
The limited positions as implied by \autoref{obs:ettt_fixed_pos} for the $\bss$ instance $A=\{4,2\}$, $B=\{3\}$, and $T=6$.
Each $a_i$ occupies one of its two possible slots, while each $z_i$ has a fixed position.
Execution time jitter of jobs ($b_3$) is represented by a dashed box.}
  \label{fig:ettt-fixed-positions-example}
\end{figure}

This leads directly to the following lemma.
Recall that $S_j$ is the starting time, $C_j$ the completion time of a job $j$ \wrt{} some schedule $\sigma$.

\begin{lem}
    \label{lem:ettt_blocked_slots}
    In any feasible schedule $\sigma_{\tt}'$ of $\tt$ jobs and any scenario, either $C_{x_i} \leq \Gi + i + 1$ or $S_{x_i} \geq K$, for all $i \in A \cupdot B$.
\end{lem}
\begin{proof}
    As $z_i$ is scheduled in $[\Gi+i+1,\Gi+i+2]$ (\autoref{obs:ettt_fixed_pos}), if $C_{x_i} > \Gi + i + 1$, then $S_{x_i} \geq \Gi + i + 2$ must hold to avoid collision.
    Any $b_{i'}$ with $i \prec i'$, i.e. released after $x_i$, has both higher priority and $p_{b_{i'}} \leq p_{x_i}$, i.e. $L$ will always schedule any such $b_{i'}$ before $x_i$.

    Let $i'$ be any successor of $i$ in $A \cupdot B$, and let $i''$ be the predecessor of $i'$ in $A \cupdot B$.
    If $S_{a_{i'}} = P(i')+1$ for any $a_{i'}$, the idle gap between $C_{z_{i''}}$ and $S_{a_{i'}}$ is at most $1 < i$.
    Thus, in any such $\sigma_{\tt}'$ and any scenario, the size of the largest gap $k$ where there are no $\tt$ jobs or higher priority $\et$ scheduled in $[\Gi + i + 2,K]$ is at most $i' \leq i$, between $t' \defeq C_{a_{i'}}$ (if $i' \in A$) or $t' \defeq C_{b_{i'}}$ (if $i' \in B$) and $S_{z_{i'}}$, for all successors $i'$ of $i$ in $A \cupdot B$.

    If $k < i$, $x_i$ cannot be scheduled in any of these gaps.
    If $k = i$, then $x_{i'}$ for a successor $i'$ of $i$ is available at all such $t'$, and scheduled in this gap by $L$ due to its higher priority, filling the gap exactly.
    Thus, $S_{x_i} \geq K$ must hold.
\end{proof}

These observations help us prove the two following lemmata.

\begin{lem}
    \label{lem:ettt_limpos_A}
    For any $i \in A$,
    in any feasible schedule $\sigma_{\tt}'$ of $\tt$ jobs and in every scenario, $S_{x_i} = \Gi + 1$ if $S_{a_i} = \Gi$, and $S_{x_i} \geq K$ otherwise.
\end{lem}
\begin{proof}
    Recall that $p_{x_i} = i$.
We give an example of these two cases in \autoref{fig:ettt-limpos-A-example}.

\begin{figure}[H]
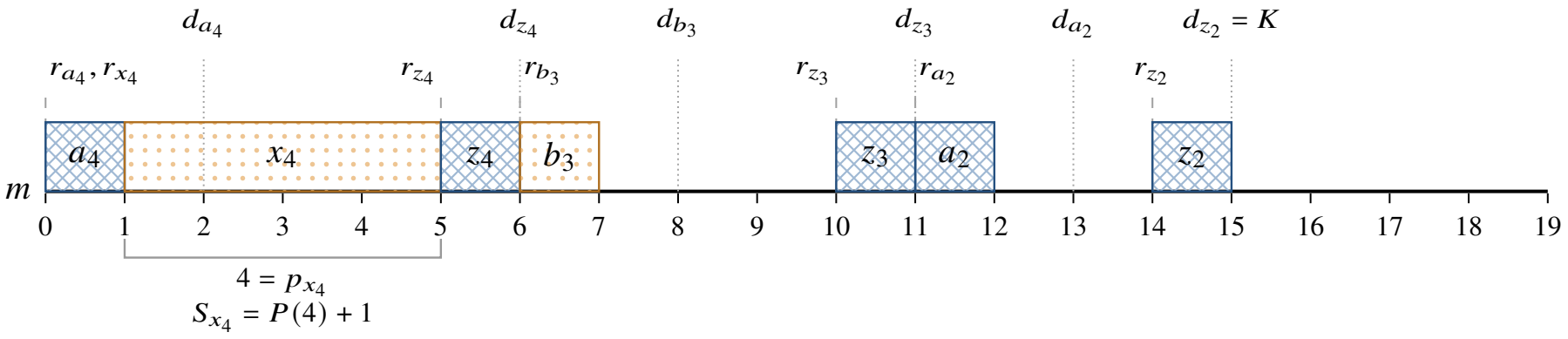
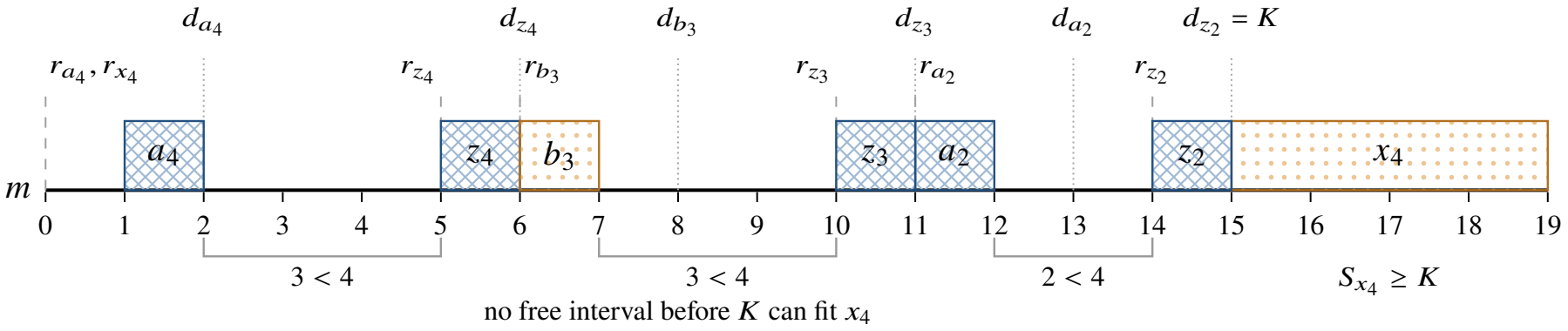

  \begingroup
  \newcommand{\LimposRelease}[3][south]{%
  \draw[dashed,gray!75,line width=0.5pt] (#2,0)--(#2,1.02);
  \node[font=\scriptsize,anchor=#1,inner sep=1pt]
    at (#2,1.04) {#3};
}
\newcommand{\LimposASchedule}[2]{%
  \begin{etttschedule}{19}
    \LimposRelease[south west]{0}{$r_{a_4},r_{x_4}$}
    \LimposRelease[south east]{5}{$r_{z_4}$}
    \LimposRelease[south west]{6}{$r_{b_3}$}
    \LimposRelease[south east]{10}{$r_{z_3}$}
    \LimposRelease[south west]{11}{$r_{a_2}$}
    \LimposRelease{14}{$r_{z_2}$}

    \deadline{2}{$d_{a_4}$}
    \deadline{6}{$d_{z_4}$}
    \deadline{8}{$d_{b_3}$}
    \deadline{11}{$d_{z_3}$}
    \deadline{13}{$d_{a_2}$}
    \deadline{15}{$d_{z_2}=K$}
    \TTjob{#1}{1}{$a_4$}
    \ETjob{#2}{4}{$x_4$}
    \TTjob{5}{1}{$z_4$}
    \ETjob{6}{1}{$b_3$}
    \TTjob{10}{1}{$z_3$}
    \TTjob{11}{1}{$a_2$}
    \TTjob{14}{1}{$z_2$}

    \ifnum#1=0
      \draw[gray!80,line width=0.6pt]
        (1,-0.48)--(1,-0.67)--(5,-0.67)--(5,-0.48);
      \node[font=\scriptsize,anchor=north,inner sep=2pt]
        at (3,-0.70) {$4=p_{x_4}$};
      \node[font=\scriptsize,anchor=north,inner sep=1pt]
        at (3,-1.08) {$S_{x_4} = P(4) + 1$};
    \else
      \draw[gray!80,line width=0.6pt]
        (2,-0.48)--(2,-0.67)--(5,-0.67)--(5,-0.48);
      \node[font=\scriptsize,anchor=north,inner sep=2pt]
        at (3.5,-0.70) {$3<4$};
      \draw[gray!80,line width=0.6pt]
        (7,-0.48)--(7,-0.67)--(10,-0.67)--(10,-0.48);
      \node[font=\scriptsize,anchor=north,inner sep=2pt]
        at (8.5,-0.70) {$3<4$};
      \draw[gray!80,line width=0.6pt]
        (12,-0.48)--(12,-0.67)--(14,-0.67)--(14,-0.48);
      \node[font=\scriptsize,anchor=north,inner sep=2pt]
        at (13,-0.70) {$2<4$};
      \node[font=\scriptsize,anchor=north,inner sep=1pt]
        at (8,-1.08) {no free interval before $K$ can fit $x_4$};
      \node[font=\scriptsize,anchor=north,inner sep=2pt]
        at (17,-0.70) {$S_{x_4} \geq K$};
    \fi

    \pgfresetboundingbox
    \path[use as bounding box] (-0.8,-1.40) rectangle (19.4,1.90);
  \end{etttschedule}%
}

\newcommand{\LimposAPanel}[2]{%
  \begingroup
  \scalebox{\ETTTscale}{\LimposASchedule{#1}{#2}}\par
  \endgroup
}

  \centering
  \begin{subfigure}[t]{\linewidth}
    \centering
    \LimposAPanel{0}{1}
    \caption{
$S_{a_4}=P(4)=0$.}
    \label{fig:ettt-limpos-A-early}
  \end{subfigure}\par
  \medskip
  \begin{subfigure}[t]{\linewidth}
    \centering
    \LimposAPanel{1}{15}
    \caption{
$S_{a_4}=P(4)+1=1$.}
    \label{fig:ettt-limpos-A-late}
  \end{subfigure}\par
  \endgroup
  \caption{
The two possible positions of $a_4$ for the $\bss$ instance $A=\{4,2\}$, $B=\{3\}$, and $T=6$. In (\subref{fig:ettt-limpos-A-early}), $x_4$ is then scheduled in $[1,5]$ by $L$.
In (\subref{fig:ettt-limpos-A-late}), $x_4$ can only start at or after $K=15$ without collision.}
  \label{fig:ettt-limpos-A-example}
\end{figure}

    If $S_{a_i} = \Gi$, then $x_i$ is scheduled in $[\Gi+1,\Gi+i+1]$ by $L$:
    Job $x_i$ is available at $\Gi$, and by the priority ordering, the currently highest released $\et$ job.
    By \autoref{obs:ettt_fixed_pos}, the next scheduled $\tt$ in any feasible $\sigma_{\tt}'$ is $z_i$, with $S_{z_i} = \Gi + i + 1$.
    As $p_{a_i} = 1$, job $a_i$ finishes at $\Gi+1$.
    Therefore, $x_i$ can be scheduled in $[\Gi+1,\Gi+i+1]$ without collision.

    Now assume that $S_{a_i} \neq \Gi$, implying that $a_i$ is scheduled in $[\Gi+1,\Gi+2]$ (\autoref{obs:ettt_fixed_pos}).
    From $S_{z_i} = \Gi + i + 1$ and $p_{x_i} = i$ it follows that $C_{x_i} \geq \Gi + i + 2 > \Gi + i + 1$, implying $S_{x_i} \geq K$ (\autoref{lem:ettt_blocked_slots}).
\end{proof}

\begin{lem}
    \label{lem:ettt_limpos_B}
    For any $i \in B$,
    in any feasible schedule $\sigma_{\tt}'$ of $\tt$ jobs, $S_{x_i} = \Gi + 1$ in any scenario $\omega$ where $p_{b_i} = 1$, and $S_{x_i} \geq K$ otherwise.
\end{lem}
\begin{proof}
    Recall that $p_{x_i} = i$.
We give an example of these two cases in \autoref{fig:ettt-limpos-B-example}.

\begin{figure}[H]
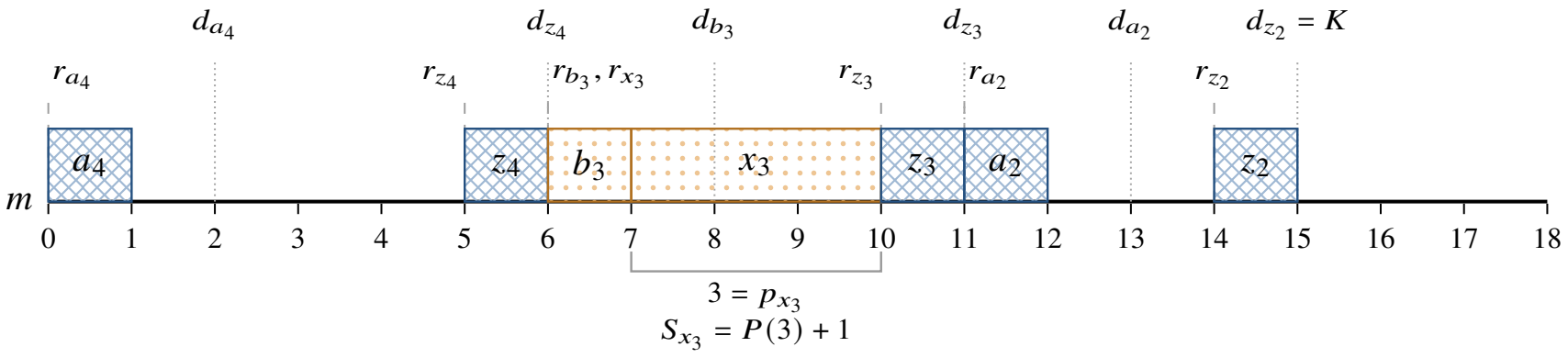
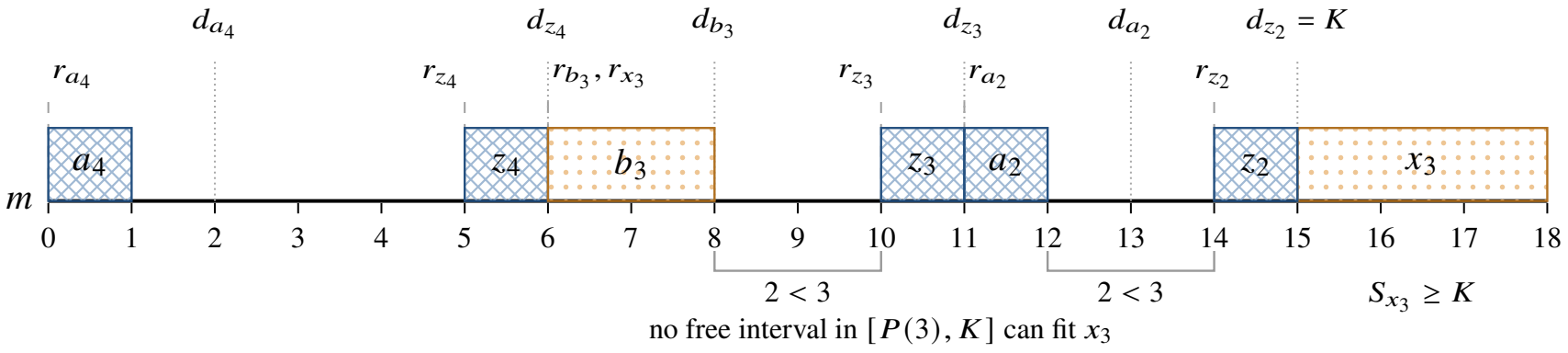

  \begingroup
  \newcommand{\LimposRelease}[3][south]{%
  \draw[dashed,gray!75,line width=0.5pt] (#2,0)--(#2,1.02);
  \node[font=\scriptsize,anchor=#1,inner sep=1pt]
    at (#2,1.04) {#3};
}
\newcommand{\LimposBSchedule}[2]{%
  \begin{etttschedule}{18}
    \LimposRelease[south west]{0}{$r_{a_4}$}
    \LimposRelease[south east]{5}{$r_{z_4}$}
    \LimposRelease[south west]{6}{$r_{b_3},r_{x_3}$}
    \LimposRelease[south east]{10}{$r_{z_3}$}
    \LimposRelease[south west]{11}{$r_{a_2}$}
    \LimposRelease{14}{$r_{z_2}$}

    \deadline{2}{$d_{a_4}$}
    \deadline{6}{$d_{z_4}$}
    \deadline{8}{$d_{b_3}$}
    \deadline{11}{$d_{z_3}$}
    \deadline{13}{$d_{a_2}$}
    \deadline{15}{$d_{z_2}=K$}
    \TTjob{0}{1}{$a_4$}
    \TTjob{5}{1}{$z_4$}
    \ETjob{6}{#1}{$b_3$}
    \ETjob{#2}{3}{$x_3$}
    \TTjob{10}{1}{$z_3$}
    \TTjob{11}{1}{$a_2$}
    \TTjob{14}{1}{$z_2$}

    \ifnum#1=1
      \draw[gray!80,line width=0.6pt]
        (7,-0.48)--(7,-0.67)--(10,-0.67)--(10,-0.48);
      \node[font=\scriptsize,anchor=north,inner sep=2pt]
        at (8.5,-0.70) {$3=p_{x_3}$};
      \node[font=\scriptsize,anchor=north,inner sep=1pt]
        at (8.5,-1.08) {$S_{x_3} = P(3) + 1$};
    \else
      \draw[gray!80,line width=0.6pt]
        (8,-0.48)--(8,-0.67)--(10,-0.67)--(10,-0.48);
      \node[font=\scriptsize,anchor=north,inner sep=2pt]
        at (9,-0.70) {$2<3$};
      \draw[gray!80,line width=0.6pt]
        (12,-0.48)--(12,-0.67)--(14,-0.67)--(14,-0.48);
      \node[font=\scriptsize,anchor=north,inner sep=2pt]
        at (13,-0.70) {$2<3$};
      \node[font=\scriptsize,anchor=north,inner sep=1pt]
        at (10,-1.08) {no free interval in $[P(3),K]$ can fit $x_3$};
      \node[font=\scriptsize,anchor=north,inner sep=2pt]
        at (16.5,-0.70) {$S_{x_3} \geq K$};
    \fi

    \pgfresetboundingbox
    \path[use as bounding box] (-0.8,-1.40) rectangle (18.4,1.90);
  \end{etttschedule}%
}

\newcommand{\LimposBPanel}[2]{%
  \begingroup
  \scalebox{\ETTTscale}{\LimposBSchedule{#1}{#2}}\par
  \endgroup
}

  \centering
  \begin{subfigure}[t]{\linewidth}
    \centering
    \LimposBPanel{1}{7}
    \caption{
$p_{b_3}=1$.}
    \label{fig:ettt-limpos-B-early}
  \end{subfigure}\par
  \medskip
  \begin{subfigure}[t]{\linewidth}
    \centering
    \LimposBPanel{2}{15}
    \caption{
$p_{b_3}=2$.}
    \label{fig:ettt-limpos-B-late}
  \end{subfigure}\par
  \endgroup
  \caption{
The two possible processing times of $b_3$ for the $\bss$ instance $A=\{4,2\}$, $B=\{3\}$, and $T=6$. In (\subref{fig:ettt-limpos-B-early}), $x_3$ is then scheduled in $[7,10]$ by $L$.
In (\subref{fig:ettt-limpos-B-late}), $x_3$ can only start at or after $K=15$ without collision.}
  \label{fig:ettt-limpos-B-example}
\end{figure}

    If $p_{b_i} = 1$, then $x_i$ is scheduled in $[\Gi+1,\Gi+i+1]$ by $L$:
    Job $b_i$ and $x_i$ are both available at $\Gi$, and by the priority ordering, $b_i$ is the currently highest, and $x_i$ the second highest priority released $\et$ job.
    By \autoref{obs:ettt_fixed_pos}, the next scheduled $\tt$ in any feasible $\sigma_{\tt}'$ is $z_i$, with $S_{z_i} = \Gi + i + 1$.
    Job $b_i$ is then scheduled by $L$ in $[\Gi,\Gi+1]$, and $x_i$ is scheduled by $L$ in $[\Gi+1,\Gi+i+1]$ without collision.

    Now assume that $p_{b_i} \neq 1$ in some scenario $\omega'$.
    Job $b_i$ is scheduled in $[\Gi,\Gi+2]$ by $L$ (\autoref{obs:ettt_fixed_pos}).
    From $S_{z_i} = \Gi + i + 1$ and $p_{x_i} = i$ it follows that $C_{x_i} \geq \Gi + i + 2 > \Gi + i + 1$, implying $S_{x_i} \geq K$ (\autoref{lem:ettt_blocked_slots}).
\end{proof}

\noindent We now are ready to show
$$\mc I \in \bss \iff \mc I' \in \ettt_L \enspace .$$
We do this by showing each direction separately.
Note that the only jobs with execution time jitter are the jobs $b_i, \forall i \in B$.
By $\omega(B')$, we refer to the scenario $\omega$ where $p_{b_i} = 2, \forall i \in B' \subseteq B$ and $p_{b_i} = 1, \forall i \in B \setminus B'$, i.e.
\begin{equation}\label{eq:scenario_processing}
\omega(B')\in\Omega(\mc I') \text{ with } p_{b_i}^{\omega(B')}=2\ \forall i\in B' \text{ and } p_{b_i}^{\omega(B')}=1\ \forall i\in B\setminus B'\enspace .
\end{equation}
Since $p_{b_i}\in[1,2]$ is integral, these are all scenarios, i.e. $\{\omega(B') : B'\subseteq B\} = \Omega(\mc I')$.
By \autoref{lem:ettt_limpos_B}, $p_{b_i}=2$ pushes $x_i$ back to $K$ or later, just as scheduling $a_i$ in $[\Gi+1,\Gi+2]$ does for $i\in A$; the scenario thus chooses $B'$ in the same way as $\sigma_{\tt}$ chooses $A'$.

\begin{lem}
    \label{lem:ettt_stwo_hard_fixed_r_rightarrow}
    $\mc I \in \bss \implies \mc I' \in \ettt_L.$
\end{lem}
\begin{proof}
    By assumption, there exists a sub-multiset $A' \subseteq A$ s.t. $\forall B' \subseteq B, \sum_{a \in A'} a + \sum_{b \in B'} b \neq T$.
    We define a schedule $\sigma_{\tt}$ for the $\tt$ jobs $z_i, i \in A \cupdot B$ and $a_i, i \in A$ of $\mc I'$:
    Each $z_i$ is scheduled in $[\Gi+i+1,\Gi+i+2]$.
    All $a_i$ where $i \in A'$ are scheduled in $[\Gi+1,\Gi+2]$, and all $a_i$ where $i \in A \setminus A'$ are scheduled in $[\Gi,\Gi+1]$.
    This directly implies that $S_{x_i} \geq K, \forall i \in A'$ and $S_{x_i} = \Gi + 1, \forall i \in A \setminus A'$ (\autoref{lem:ettt_limpos_A}).

    Intuitively, $\sigma_{\tt}$ pushes back exactly the jobs $x_i$, $i\in A'$, and every scenario $\omega(B')$ adds the jobs $x_i$, $i\in B'$; as their processing times never add up to exactly $T$, $u$ and $c$ never execute in the \enquote{wrong order}.
    We show that $\sigma_{\tt}$ is a witness for $\mc I'$, i.e. for this schedule, all jobs $\ETs \cup \TTs$ meet their deadlines in all scenarios, and thus $\mc I' \in \ettt_L$.
    Consider scenario $\omega(B')$ (see \eqref{eq:scenario_processing}) for any $B' \subseteq B$.
    Then, for $\omega(B')$, it holds that $S_{x_i} \geq K, \forall i \in B'$ and $S_{x_i} = \Gi + 1, \forall i \in B \setminus B'$ (\autoref{lem:ettt_limpos_B}).
    In fact, all jobs scheduled before $K$ all meet their deadlines, both if they are scheduled by $\sigma_{\tt}$ or $L$, simply by definition of $\sigma_{\tt}$ and their respective deadlines (cf. \autoref{tab:reduction_ettt_r}).

    We thus only need to look at all jobs that are not yet scheduled at time $K$.
    For our $\sigma_{\tt}$ defined as above and in scenario $\omega(B')$, those are precisely the jobs $x_i, \forall i \in A' \mathbin{\cupdot} B'$, job $u$, and job $c$.
    All such $x_i$ are available at $K$, whereas none of the other jobs are; thus, $L$ will always schedule some subset of these jobs starting at $K$.
    Let $t' \geq K$ be the first such point in time where no job $x_i, i \in A' \mathbin{\cupdot} B'$ is scheduled by $L$.

    This can occur either due to the fact that (i) all such jobs $x_i$ have been scheduled by $L$ or (ii) some job $x_i$ finished processing at $t'$, and some other job with higher priority than any remaining job $x_{i'}$ is available at $t'$.
    As
    $$\sum_{i \in A' \mathbin{\cupdot} B'} p_{x_i} = \sum_{a \in A'} a + \sum_{b \in B'} b \neq T, \forall B' \subseteq B \enspace ,$$
    by assumption, and the only job with higher priority than any such $x_i$ releases at $K+T+1$ (job $c$), either $t' < K + T$ or $t' > K + T$.
    We make a distinction on these two cases.

    \begin{casesenv}
    \case[$t' < K + T$] \label{case:t'_lesser_t_fixed_r}
    We give an example for this case in \autoref{fig:ettt-fixed-r-yes-smaller-t}.
\begin{figure}[htbp]
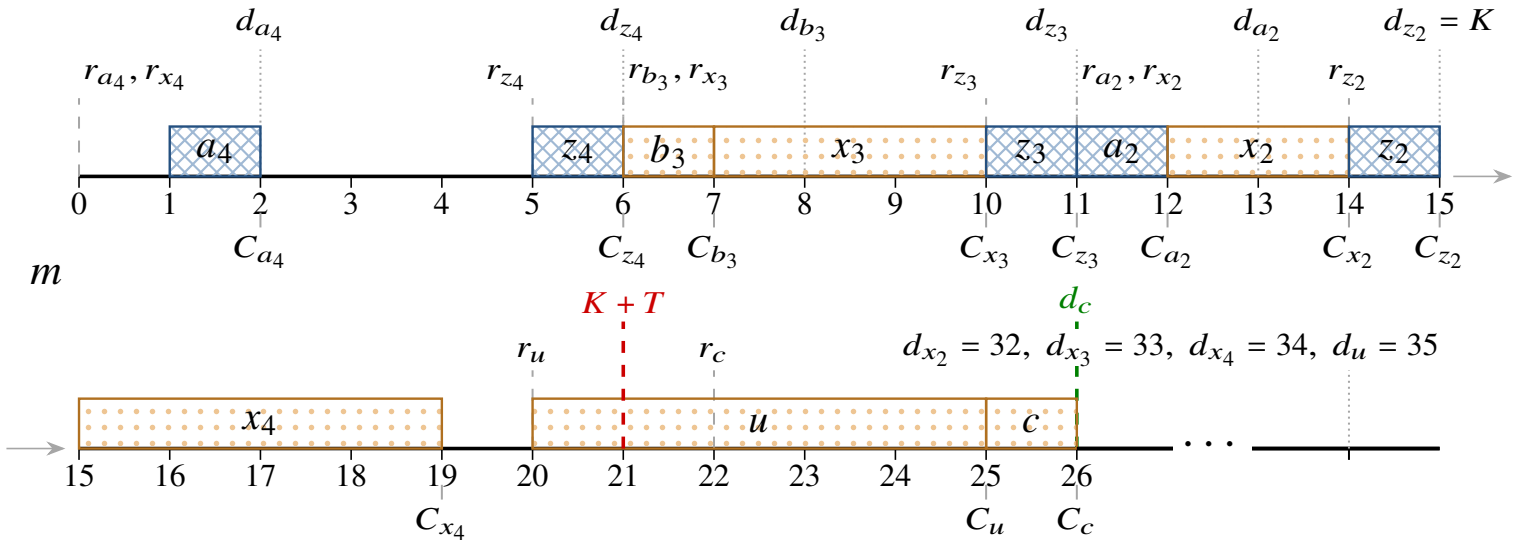

  \begingroup
\renewcommand{\WrappedRowSep}{2.40}
\renewcommand{\WrappedReleaseHeight}{0.72}
\renewcommand{\WrappedDeadlineHeight}{1.15}
\centering
\scalebox{\ETTTscale}{%
  \begin{etttschedulewrapped}{26}{15}
    \releaseWrapped[anchor=south west]{0}{$r_{a_4},r_{x_4}$}
    \releaseWrapped[anchor=south east]{5}{$r_{z_4}$}
    \releaseWrapped[anchor=south west]{6}{$r_{b_3},r_{x_3}$}
    \releaseWrapped[anchor=south east]{10}{$r_{z_3}$}
    \releaseWrapped[anchor=south west]{11}{$r_{a_2},r_{x_2}$}
    \releaseWrapped{14}{$r_{z_2}$}
    \releaseWrapped{20}{$r_u$}
    \releaseWrapped{22}{$r_c$}

    \deadlineWrapped{2}{$d_{a_4}$}
    \deadlineWrapped{6}{$d_{z_4}$}
    \deadlineWrapped{8}{$d_{b_3}$}
    \deadlineWrapped[anchor=south east]{11}{$d_{z_3}$}
    \deadlineWrapped{13}{$d_{a_2}$}
    \deadlineWrapped{15}{$d_{z_2}=K$}
    \WrappedSetupRight{26}%
    \draw[green!50!black,dashed,line width=0.9pt]
      (\WrappedXTmp,\WrappedYTmp)
      --(\WrappedXTmp,{\WrappedYTmp+\WrappedDeadlineHeight-0.03});
    \node[font=\scriptsize,text=green!50!black,anchor=south,inner sep=1pt]
      at (\WrappedXTmp,{\WrappedYTmp+\WrappedDeadlineHeight}) {$d_c$};

    \TTjobWrapped{1}{1}{$a_4$}
    \TTjobWrapped{5}{1}{$z_4$}
    \ETjobWrapped{6}{1}{$b_3$}
    \ETjobWrapped{7}{3}{$x_3$}
    \TTjobWrapped{10}{1}{$z_3$}
    \TTjobWrapped{11}{1}{$a_2$}
    \ETjobWrapped{12}{2}{$x_2$}
    \TTjobWrapped{14}{1}{$z_2$}
    \ETjobWrapped{15}{4}{$x_4$}
    \ETjobWrapped{20}{5}{$u$}
    \ETjobWrapped{25}{1}{$c$}

    \WrappedSetupLeft{21}%
    \draw[red!80!black,dashed,line width=0.9pt]
      (\WrappedXTmp,\WrappedYTmp)
      --(\WrappedXTmp,{\WrappedYTmp+\WrappedDeadlineHeight-0.03});
    \node[font=\scriptsize,text=red!80!black,anchor=south,inner sep=1pt]
      at (\WrappedXTmp,{\WrappedYTmp+\WrappedDeadlineHeight}) {$K+T$};
    \completionWrapped[anchor=north]{2}{$C_{a_4}$}
    \completionWrapped[anchor=north]{6}{$C_{z_4}$}
    \completionWrapped[anchor=north]{7}{$C_{b_3}$}
    \completionWrapped[anchor=north]{10}{$C_{x_3}$}
    \completionWrapped[anchor=north]{11}{$C_{z_3}$}
    \completionWrapped[anchor=north]{12}{$C_{a_2}$}
    \completionWrapped[anchor=north]{14}{$C_{x_2}$}
    \completionWrapped[anchor=north]{15}{$C_{z_2}$}
    \completionWrapped[anchor=north]{19}{$C_{x_4}$}
    \completionWrapped[anchor=north]{25}{$C_{u}$}
    \completionWrapped[anchor=north]{26}{$C_{c}$}

    \lateDeadlinesWrapped{$d_{x_2}=32,\ d_{x_3}=33,\ d_{x_4}=34,\ d_u=35$}
  \end{etttschedulewrapped}%
}\par
\endgroup

  \caption{
Case $t'<K+T$ for the $\bss$ instance $A=\{4,2\}$, $B=\{3\}$, $T=6$, with $A'=\{4\}$, in scenario $\omega(\emptyset)$, i.e., $p_{b_3}=1$. Only $x_4$ is pushed back after $K$, giving $t'=19<K+T=21$.
Job $u$ executes at its release time $20$, followed by $c$. All deadlines are met, with $C_c=d_c=26$.}
  \label{fig:ettt-fixed-r-yes-smaller-t}
\end{figure}
    Here, $t' \leq K+T-1$, and all jobs $x_i$, $i\in A'\cupdot B'$, have been scheduled by $L$, meeting their respective deadlines by definition of $M$.
    In $[t', K+T-1]$, no job is available; at $K+T-1$, $u$ is available and scheduled by $L$ in $[K+T-1,K+T+\imax]$, meeting its deadline.
    At $K+T+\imax$, job $c$ is available and the only job left, and is scheduled next by $L$, finishing at $K+T+\imax+1 = d_c$, meeting its deadline.
    Thus, all jobs meet their deadlines in the resulting execution in all scenarios $\omega(B')$, implying $\mc I' \in \ettt_L$.

    \case[$t' > K + T$] \label{case:t'_greater_t_fixed_r}
We give an example for this case in \autoref{fig:ettt-fixed-r-yes-greater-t}.
\begin{figure}[H]
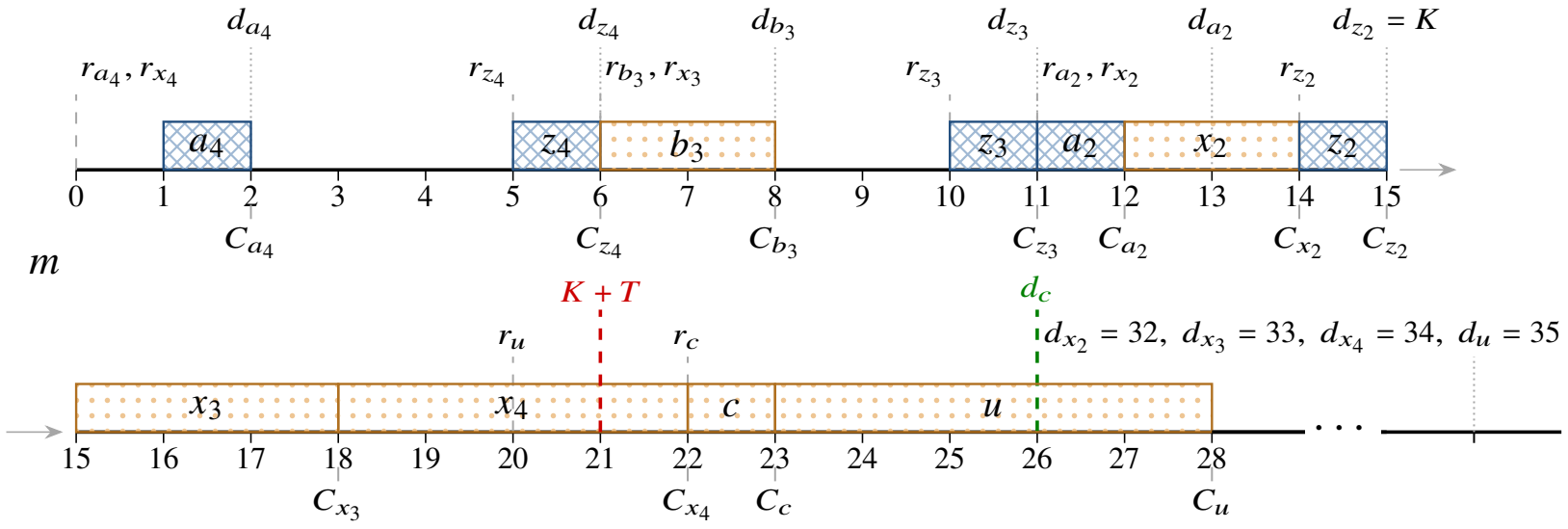

  \begingroup
\renewcommand{\WrappedRowSep}{2.40}
\renewcommand{\WrappedReleaseHeight}{0.72}
\renewcommand{\WrappedDeadlineHeight}{1.15}
\centering
\scalebox{\ETTTscale}{%
  \begin{etttschedulewrapped}{28}{15}
    \releaseWrapped[anchor=south west]{0}{$r_{a_4},r_{x_4}$}
    \releaseWrapped[anchor=south east]{5}{$r_{z_4}$}
    \releaseWrapped[anchor=south west]{6}{$r_{b_3},r_{x_3}$}
    \releaseWrapped[anchor=south east]{10}{$r_{z_3}$}
    \releaseWrapped[anchor=south west]{11}{$r_{a_2},r_{x_2}$}
    \releaseWrapped{14}{$r_{z_2}$}
    \releaseWrapped{20}{$r_u$}
    \releaseWrapped{22}{$r_c$}

    \deadlineWrapped{2}{$d_{a_4}$}
    \deadlineWrapped{6}{$d_{z_4}$}
    \deadlineWrapped{8}{$d_{b_3}$}
    \deadlineWrapped[anchor=south east]{11}{$d_{z_3}$}
    \deadlineWrapped{13}{$d_{a_2}$}
    \deadlineWrapped{15}{$d_{z_2}=K$}
    \WrappedSetupRight{26}%
    \draw[green!50!black,dashed,line width=0.9pt]
      (\WrappedXTmp,\WrappedYTmp)
      --(\WrappedXTmp,{\WrappedYTmp+\WrappedDeadlineHeight-0.03});
    \node[font=\scriptsize,text=green!50!black,anchor=south,inner sep=1pt]
      at (\WrappedXTmp,{\WrappedYTmp+\WrappedDeadlineHeight}) {$d_c$};

    \TTjobWrapped{1}{1}{$a_4$}
    \TTjobWrapped{5}{1}{$z_4$}
    \ETjobWrapped{6}{2}{$b_3$}
    \TTjobWrapped{10}{1}{$z_3$}
    \TTjobWrapped{11}{1}{$a_2$}
    \ETjobWrapped{12}{2}{$x_2$}
    \TTjobWrapped{14}{1}{$z_2$}
    \ETjobWrapped{15}{3}{$x_3$}
    \ETjobWrapped{18}{4}{$x_4$}
    \ETjobWrapped{22}{1}{$c$}
    \ETjobWrapped{23}{5}{$u$}

    \WrappedSetupLeft{21}%
    \draw[red!80!black,dashed,line width=0.9pt]
      (\WrappedXTmp,\WrappedYTmp)
      --(\WrappedXTmp,{\WrappedYTmp+\WrappedDeadlineHeight-0.03});
    \node[font=\scriptsize,text=red!80!black,anchor=south,inner sep=1pt]
      at (\WrappedXTmp,{\WrappedYTmp+\WrappedDeadlineHeight}) {$K+T$};
    \completionWrapped[anchor=north]{2}{$C_{a_4}$}
    \completionWrapped[anchor=north]{6}{$C_{z_4}$}
    \completionWrapped[anchor=north]{8}{$C_{b_3}$}
    \completionWrapped[anchor=north]{11}{$C_{z_3}$}
    \completionWrapped[anchor=north]{12}{$C_{a_2}$}
    \completionWrapped[anchor=north]{14}{$C_{x_2}$}
    \completionWrapped[anchor=north]{15}{$C_{z_2}$}
    \completionWrapped[anchor=north]{18}{$C_{x_3}$}
    \completionWrapped[anchor=north]{22}{$C_{x_4}$}
    \completionWrapped[anchor=north]{23}{$C_{c}$}
    \completionWrapped[anchor=north]{28}{$C_{u}$}

    \lateDeadlinesWrapped{$d_{x_2}=32,\ d_{x_3}=33,\ d_{x_4}=34,\ d_u=35$}
  \end{etttschedulewrapped}%
}\par
\endgroup

  \caption{
Case $t'>K+T$ for the $\bss$ instance $A=\{4,2\}$, $B=\{3\}$, $T=6$, with $A'=\{4\}$, in scenario $\omega(\{3\})$, i.e., $p_{b_3}=2$. Jobs $x_3$ and $x_4$ are deferred, giving $t'=22>K+T=21$. At $t'$, job $c$ is available and executed. All deadlines are met, with $C_c=23<d_c=26$. Both rows show consecutive portions of the same machine's timeline.}
  \label{fig:ettt-fixed-r-yes-greater-t}
\end{figure}
	Here, not only $t' \geq K+T+1$ holds, but also $t' \leq K + T + \imax$:
    Job $c$ is released at $K + T + 1$, and has higher priority than all $x_i, i \in A' \mathbin{\cupdot} B'$.
    Then there is some $x_i$ scheduled by $L$ with $C_{x_i} = K + T + 1$, or $S_{x_i} < K + T + 1$ and $C_{x_i} \leq K + T + \imax$, where the latter inequality follows from the fact that $p_{x_i} \leq \imax, \forall x_i, i \in A \cupdot B$.
    As $c$ has higher priority than $u$ as well, it is scheduled next, finishing latest at $K + T + \imax + 1= d_c$, meeting its deadline.

    The remaining jobs $x_i$, $i\in A'\cupdot B'$, and $u$ are scheduled by $L$ directly after without the machine idling, all meeting their deadlines by definition of $M$.
    Thus, all jobs meet their deadlines in all scenarios $\omega(B')$, implying $\mc I' \in \ettt_L$.

    \end{casesenv}
\end{proof}

\begin{lem}
    \label{lem:ettt_stwo_hard_fixed_r_leftarrow}
    $\mc I \notin \bss \implies \mc I' \notin \ettt_L.$
\end{lem}
\begin{proof}
We show that, in this case, for any possible schedule $\sigma_{\tt}$ of $\tt$ jobs for $\mc I'$, there always is one scenario where at least one job misses its deadline, implying $\mc I' \notin \ettt_L$.
Intuitively, every such $\sigma_{\tt}$ fixes some $A'$ through the positions of the jobs $a_i$, but there always exists a scenario $\omega(B')$ such that the jobs $x_i$, $i\in A'\mathbin{\cupdot} B'$, together end at exactly $K+T$.
By \autoref{obs:ettt_fixed_pos}, we may restrict ourselves to $\sigma_{\tt}$ where all jobs $z_i$ are scheduled in $[\Gi+i+1,\Gi+i+2]$, and all jobs $a_i$ are scheduled either in $[\Gi,\Gi+1]$ or $[\Gi+1,\Gi+2]$ (as otherwise, there already exists at least one deadline miss in all scenarios).
For any such $\sigma_{\tt}$, let $A'$ be the set of elements $i$ whose $x_i$ start after $K$, i.e.
\[
A'\defeq \{i\in A:S_{x_i}\ge K\} \enspace ,
\]
which are exactly those with $a_i \in [\Gi+1,\Gi+2]$ (\autoref{lem:ettt_limpos_A}).

By assumption, for every sub-multiset $A' \subseteq A$, there exists at least one $B' \subseteq B$ s.t. $\sum_{a \in A'} a + \sum_{b \in B'} b = T$.
We consider scenario $\omega(B')$ (see \eqref{eq:scenario_processing}), i.e. $S_{x_i} \geq K, \forall i \in B'$ (\autoref{lem:ettt_limpos_B}).
Recall that $p_{x_i} = i, \forall i \in A' \mathbin{\cupdot} B'$.

For any such schedule $\sigma_{\tt}$, all jobs $x_i, i \in A' \mathbin{\cupdot} B'$ are scheduled in $[K,K+T]$ by $L$:
$$\sum_{i \in A' \mathbin{\cupdot} B'} p_{x_i} = \sum_{a \in A'} a + \sum_{b \in B'} b = T$$
by assumption, and they are the highest priority available $\et$ jobs in this range (even though $u$ is released in this range, it has lower priority than any $x_i$).

At $K+T$, only $u$ is available, and is therefore scheduled by $L$ in $[K+T,K+T+\imax+1]$.
Afterwards, job $c$ is available and scheduled by $L$, finishing at $K+T+\imax+2 > d_c$, missing its deadline.
Thus, $\mc I' \notin \ettt_L$.
We give an example for this situation in \autoref{fig:ettt-fixed-r-no-cases}.
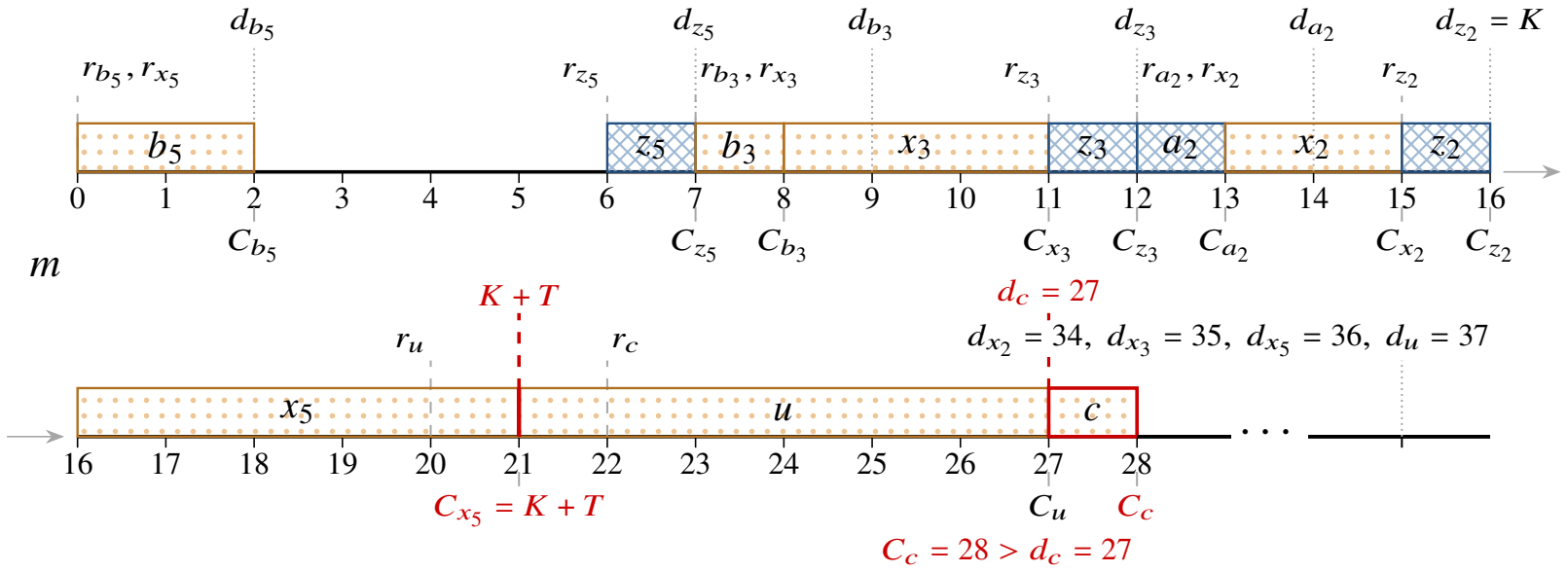
\begin{figure}[H]
  \centering
  \phantomcaption
  \label{fig:ettt-fixed-r-no-cases}
  \begin{subfigure}[t]{\linewidth}
    \centering
    \begingroup
\renewcommand{\WrappedRowSep}{2.40}
\renewcommand{\WrappedReleaseHeight}{0.72}
\renewcommand{\WrappedDeadlineHeight}{1.15}
\centering
\scalebox{\ETTTscale}{%
  \begin{etttschedulewrapped}{28}{16}
    \releaseWrapped[anchor=south west]{0}{$r_{b_5},r_{x_5}$}
    \releaseWrapped[anchor=south east]{6}{$r_{z_5}$}
    \releaseWrapped[anchor=south west]{7}{$r_{b_3},r_{x_3}$}
    \releaseWrapped[anchor=south east]{11}{$r_{z_3}$}
    \releaseWrapped[anchor=south west]{12}{$r_{a_2},r_{x_2}$}
    \releaseWrapped{15}{$r_{z_2}$}
    \releaseWrapped[anchor=south east]{20}{$r_u$}
    \releaseWrapped[anchor=south west]{22}{$r_c$}

    \deadlineWrapped{2}{$d_{b_5}$}
    \deadlineWrapped{7}{$d_{z_5}$}
    \deadlineWrapped{9}{$d_{b_3}$}
    \deadlineWrapped{12}{$d_{z_3}$}
    \deadlineWrapped{14}{$d_{a_2}$}
    \deadlineWrapped{16}{$d_{z_2}=K$}
    \WrappedSetupRight{27}%
    \draw[dashed,red!80!black,line width=0.8pt]
      (\WrappedXTmp,\WrappedYTmp)--(\WrappedXTmp,{\WrappedYTmp+\WrappedDeadlineHeight-0.03});
    \node[font=\scriptsize,text=red!80!black,anchor=south,inner sep=1pt]
      at (\WrappedXTmp,{\WrappedYTmp+\WrappedDeadlineHeight}) {$d_c=27$};

    \ETjobWrapped{0}{2}{$b_5$}
    \TTjobWrapped{6}{1}{$z_5$}
    \ETjobWrapped{7}{1}{$b_3$}
    \ETjobWrapped{8}{3}{$x_3$}
    \TTjobWrapped{11}{1}{$z_3$}
    \TTjobWrapped{12}{1}{$a_2$}
    \ETjobWrapped{13}{2}{$x_2$}
    \TTjobWrapped{15}{1}{$z_2$}
    \ETjobWrapped{16}{5}{$x_5$}
    \ETjobWrapped{21}{6}{$u$}
    \begin{scope}
      \tikzset{ettt wrapped ET/.append style={draw=red!80!black,line width=0.9pt}}
      \ETjobWrapped{27}{1}{$c$}
    \end{scope}

    \WrappedSetupRight{21}%
    \draw[red!80!black,line width=1.1pt]
      (\WrappedXTmp,{\WrappedYTmp+\WrappedETBottom})
      --(\WrappedXTmp,{\WrappedYTmp+\WrappedETBottom+\WrappedJobHeight});
    \draw[red!80!black,dashed,line width=0.9pt]
      (\WrappedXTmp,\WrappedYTmp)
      --(\WrappedXTmp,{\WrappedYTmp+\WrappedDeadlineHeight-0.03});
    \node[font=\scriptsize,text=red!80!black,anchor=south,inner sep=1pt]
      at (\WrappedXTmp,{\WrappedYTmp+\WrappedDeadlineHeight}) {$K+T$};

    \completionWrapped[anchor=north]{2}{$C_{b_5}$}
    \completionWrapped[anchor=north]{7}{$C_{z_5}$}
    \completionWrapped[anchor=north]{8}{$C_{b_3}$}
    \completionWrapped[anchor=north]{11}{$C_{x_3}$}
    \completionWrapped[anchor=north]{12}{$C_{z_3}$}
    \completionWrapped[anchor=north]{13}{$C_{a_2}$}
    \completionWrapped[anchor=north]{15}{$C_{x_2}$}
    \completionWrapped[anchor=north]{16}{$C_{z_2}$}
    \completionWrapped[anchor=north,text=red!80!black]{21}{$C_{x_5}=K+T$}
    \completionWrapped[anchor=north]{27}{$C_{u}$}
    \completionWrapped[anchor=north,text=red!80!black]{28}{$C_c$}
    \WrappedSetupRight{28}%
    \node[font=\scriptsize,text=red!80!black,anchor=north east,inner sep=1pt]
      at (\WrappedXTmp,{\WrappedYTmp-0.88}) {$C_c=28>d_c=27$};

    \lateDeadlinesWrapped{$d_{x_2}=34,\ d_{x_3}=35,\ d_{x_5}=36,\ d_u=37$}
  \end{etttschedulewrapped}%
}\par
\endgroup

    \caption{
$A'=\emptyset$ and scenario $\omega(\{5\})$, i.e., $p_{b_5}=2$ and $p_{b_3}=1$.}
    \label{fig:ettt-fixed-r-no-emptyA}
  \end{subfigure}
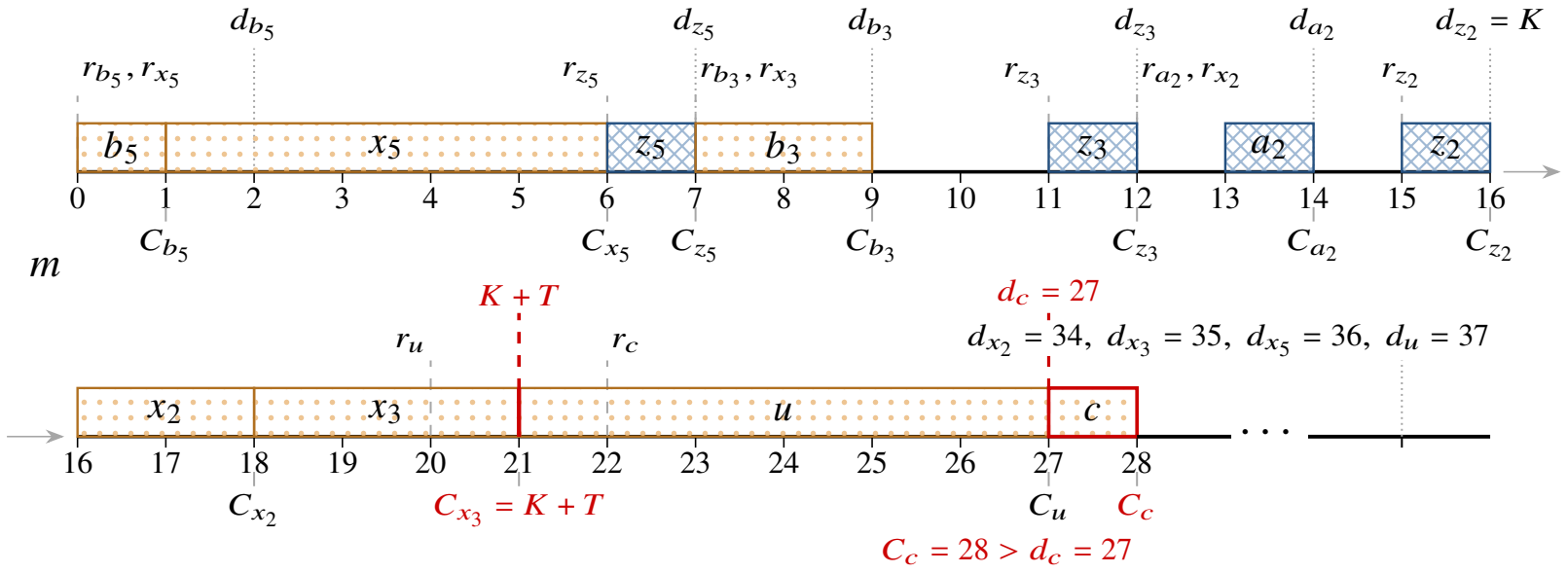
\par
  \medskip
  \begin{subfigure}[t]{\linewidth}
    \centering
    \begingroup
\renewcommand{\WrappedRowSep}{2.40}
\renewcommand{\WrappedReleaseHeight}{0.72}
\renewcommand{\WrappedDeadlineHeight}{1.15}
\centering
\scalebox{\ETTTscale}{%
  \begin{etttschedulewrapped}{28}{16}
    \releaseWrapped[anchor=south west]{0}{$r_{b_5},r_{x_5}$}
    \releaseWrapped[anchor=south east]{6}{$r_{z_5}$}
    \releaseWrapped[anchor=south west]{7}{$r_{b_3},r_{x_3}$}
    \releaseWrapped[anchor=south east]{11}{$r_{z_3}$}
    \releaseWrapped[anchor=south west]{12}{$r_{a_2},r_{x_2}$}
    \releaseWrapped{15}{$r_{z_2}$}
    \releaseWrapped[anchor=south east]{20}{$r_u$}
    \releaseWrapped[anchor=south west]{22}{$r_c$}

    \deadlineWrapped{2}{$d_{b_5}$}
    \deadlineWrapped{7}{$d_{z_5}$}
    \deadlineWrapped{9}{$d_{b_3}$}
    \deadlineWrapped{12}{$d_{z_3}$}
    \deadlineWrapped{14}{$d_{a_2}$}
    \deadlineWrapped{16}{$d_{z_2}=K$}
    \WrappedSetupRight{27}%
    \draw[dashed,red!80!black,line width=0.8pt]
      (\WrappedXTmp,\WrappedYTmp)--(\WrappedXTmp,{\WrappedYTmp+\WrappedDeadlineHeight-0.03});
    \node[font=\scriptsize,text=red!80!black,anchor=south,inner sep=1pt]
      at (\WrappedXTmp,{\WrappedYTmp+\WrappedDeadlineHeight}) {$d_c=27$};

    \ETjobWrapped{0}{1}{$b_5$}
    \ETjobWrapped{1}{5}{$x_5$}
    \TTjobWrapped{6}{1}{$z_5$}
    \ETjobWrapped{7}{2}{$b_3$}
    \TTjobWrapped{11}{1}{$z_3$}
    \TTjobWrapped{13}{1}{$a_2$}
    \TTjobWrapped{15}{1}{$z_2$}
    \ETjobWrapped{16}{2}{$x_2$}
    \ETjobWrapped{18}{3}{$x_3$}
    \ETjobWrapped{21}{6}{$u$}
    \begin{scope}
      \tikzset{ettt wrapped ET/.append style={draw=red!80!black,line width=0.9pt}}
      \ETjobWrapped{27}{1}{$c$}
    \end{scope}

    \WrappedSetupRight{21}%
    \draw[red!80!black,line width=1.1pt]
      (\WrappedXTmp,{\WrappedYTmp+\WrappedETBottom})
      --(\WrappedXTmp,{\WrappedYTmp+\WrappedETBottom+\WrappedJobHeight});
    \draw[red!80!black,dashed,line width=0.9pt]
      (\WrappedXTmp,\WrappedYTmp)
      --(\WrappedXTmp,{\WrappedYTmp+\WrappedDeadlineHeight-0.03});
    \node[font=\scriptsize,text=red!80!black,anchor=south,inner sep=1pt]
      at (\WrappedXTmp,{\WrappedYTmp+\WrappedDeadlineHeight}) {$K+T$};

    \completionWrapped[anchor=north]{1}{$C_{b_5}$}
    \completionWrapped[anchor=north]{6}{$C_{x_5}$}
    \completionWrapped[anchor=north]{7}{$C_{z_5}$}
    \completionWrapped[anchor=north]{9}{$C_{b_3}$}
    \completionWrapped[anchor=north]{12}{$C_{z_3}$}
    \completionWrapped[anchor=north]{14}{$C_{a_2}$}
    \completionWrapped[anchor=north]{16}{$C_{z_2}$}
    \completionWrapped[anchor=north]{18}{$C_{x_2}$}
    \completionWrapped[anchor=north,text=red!80!black]{21}{$C_{x_3}=K+T$}
    \completionWrapped[anchor=north]{27}{$C_{u}$}
    \completionWrapped[anchor=north,text=red!80!black]{28}{$C_c$}
    \WrappedSetupRight{28}%
    \node[font=\scriptsize,text=red!80!black,anchor=north east,inner sep=1pt]
      at (\WrappedXTmp,{\WrappedYTmp-0.88}) {$C_c=28>d_c=27$};

    \lateDeadlinesWrapped{$d_{x_2}=34,\ d_{x_3}=35,\ d_{x_5}=36,\ d_u=37$}
  \end{etttschedulewrapped}%
}\par
\endgroup

    \caption{
$A'=\{2\}$ and scenario $\omega(\{3\})$, i.e., $p_{b_3}=2$ and $p_{b_5}=1$.}
    \label{fig:ettt-fixed-r-no-nonemptyA}
  \end{subfigure}\par
\end{figure}

\begin{figure}[H]
  \ContinuedFloat
  \caption{
All possible choices of $A'$ for the $\bss$ instance $A=\{2\}$, $B=\{3,5\}$, and $T=5$, i.e. $A'=\emptyset$ and $A'=\{2\}$. For both choices, there exists a scenario $\omega(B')$ in which the deferred jobs $x_i$, $i\in A'\protect\cupdot B'$, fill exactly $[K,K+T]=[16,21]$. This causes $L$ to start $u$ at $K+T$ before $c$ is released, giving $C_c=28>d_c=27$. Within each panel, both rows show consecutive portions of the same machine's timeline.}
\end{figure}
\end{proof}

\begin{lem}
    \label{lem:ettt_stwo_hard_fixed_r}
    $\ettt_L$ is $\stwo$-hard, even if $\underline{r_j} = \overline{r_j}$ for all jobs $j \in \ETs$.
\end{lem}

\begin{proof}
    As $\mc I' = f(\mc I)$ for any arbitrary non-trivial instance $\mc I$ of \bss{}, and $f$ is a polynomial-time computable function by its definition, the statement holds if
    $$\mc I \in \bss \iff \mc I' \in \ettt_L \enspace ,$$
    which is true by combination of \autoref{lem:ettt_stwo_hard_fixed_r_rightarrow} and \autoref{lem:ettt_stwo_hard_fixed_r_leftarrow}.
    Thus, the statement follows.
\end{proof}

\begin{thm}
    \label{thm:ettt_stwo_complete_fixed_r}
    $\ettt_L$ is $\stwo$-complete, even if $\underline{r_j} = \overline{r_j}$ for all jobs $j \in \ETs$.
\end{thm}
\begin{proof}
    A problem is $\stwo$-complete if it is both in $\stwo$ and $\stwo$-hard.
    The statement then follows directly by combination of \autoref{lem:ettt_in_stwo} and \autoref{lem:ettt_stwo_hard_fixed_r}.
\end{proof}

\end{compactschedulefigures}

\section{Conclusions}
\label{sec:conclusion}
We studied the computational complexity of $\ettt$, the problem of finding a schedule of time-triggered (TT) jobs on a single resource such that all event-triggered (ET) jobs, scheduled at runtime by a given scheduling policy, meet their deadlines in every scenario of their release and processing times.
For preemptive and for rigid policies, a given $\tt$ schedule can be verified in polynomial time, and the problem is strongly $\NP$-complete.
For list scheduling policies, the problem is $\stwo$-complete, already if only release times or only processing times are uncertain.
Hence, we can conclude that mainly the type of the policy, and not the uncertainty itself, determines the problem's concrete complexity status.

This work opens several directions for future work.
On the theoretical side, not only can the complexity analysis be extended to more general (e.g. dynamic) scheduling policies, but the question of parameterized complexity, i.e. under which parameters the problem becomes tractable for which scheduling policy types, is completely open.
On the algorithmic side, the open question is how to actually solve $\ettt$: for preemptive and rigid policies, the polynomial-time verification makes established methods for $\NP$-hard problems directly applicable.
However, for list scheduling policies, unless $\stwo=\NP$, not even a given $\tt$ schedule can be verified in polynomial time.
In general, $\stwo$-complete problems are still rarely addressed in operations research, even though they are of considerable interest from both a practical and an academic standpoint \citep{Woeginger21,GW25}.
Methods that alternate between proposing a $\tt$ schedule and searching for a scenario in which some deadline is missed, as known from bilevel and robust optimization, are a natural starting point for this direction.

\section*{Funding}
This work was co-funded by the European Union under the project ROBOPROX (reg. no. CZ.02.01.01/00/22\_008/0004590) and by the Grant Agency of the Czech Republic under the Project GACR 25-17904S.

\section*{Declaration of generative AI and AI-assisted technologies in the manuscript preparation process}
During the preparation of this work the authors used Claude (Anthropic), mainly the model Claude Opus 5.5, in order to edit the manuscript and to check the proofs, including drafting corrections to Lemmas~\ref{lem:char} and~\ref{lem:canonical_scenario}, which the authors verified and revised. After using this tool, the authors reviewed and edited the content as needed and take full responsibility for the content of the published article.

\end{document}